\documentclass[a4paper,11pt]{article}
\pdfoutput=1
\usepackage{jcappub} %
\usepackage{orcidlink} %
\usepackage[T1]{fontenc} %
\usepackage{xcolor} 
\usepackage[numbers]{natbib}      %
\usepackage[version=4]{mhchem} 
\usepackage{cleveref}
\crefname{figure}{Fig.}{Figs.}
\crefname{table}{Tab.}{Tabs.}
\crefname{equation}{eq.}{eqs.}
\creflabelformat{equation}{#2#1#3}
\usepackage{siunitx}  %
\DeclareSIUnit\ADC{ADC}
\DeclareSIUnit\tick{tick}

\usepackage{booktabs} %
\usepackage[nolist,nohyperlinks,printonlyused]{acronym}
\acrodefplural{APA}[APAs]{anode plane assemblies}
\acrodefplural{CPA}[CPAs]{cathode plane assemblies}
\usepackage{multirow}

\title{\boldmath Event reconstruction of low-energy neutrino interactions in \acs{DUNE}'s Far Detectors}

\collaboration{The DUNE Collaboration$^{*}$\note[*]{Corresponding authors: S.~Manthey Corchado and M.~Osbiston.}}

\emailAdd{sergio.manthey@proton.me}
\emailAdd{matthew.osbiston@hotmail.co.uk}


\abstract{The Deep Underground Neutrino Experiment (DUNE) will have unique capabilities to detect low-energy neutrinos in the \qtyrange{4}{70}{\mega\electronvolt} range from astrophysical sources such as core-collapse supernovae and the Sun, requiring dedicated reconstruction tools that can accurately estimate the energy of short particle tracks in the presence of radioactive backgrounds. This paper presents the first end-to-end reconstruction pipeline for low-energy neutrino interactions in the DUNE Phase I far detector modules: \emph{Horizontal-Drift} (HD) \& \emph{Vertical-Drift} (VD). We describe two complementary approaches: a near-threshold 3D-clustering method evaluated for \qtyrange{4}{30}{\mega\electronvolt} and optimized for the \qtyrange{4}{19}{\mega\electronvolt} solar neutrino range, and an adapted version of the Pandora multi-algorithm \emph{Time Projection Chamber} (TPC) pattern recognition framework tailored for supernova neutrino energies up to \SI{70}{\mega\electronvolt}. These methods address key challenges, including the abundant presence of radioactive backgrounds and the topological transition of electron interactions from point-like to track- and finally to shower-like signatures, with shower dominance emerging above the critical energy of \SI{30.5}{\mega\electronvolt}. We demonstrate high electron detection efficiency and incorporate \emph{Convolutional Neural Networks} for signal--background discrimination and vertex identification, as well as a \emph{Boosted Decision Tree} for two-dimensional cluster merging. We elaborate on the challenges of full 3D vertex reconstruction, which requires the matching of charge and light signals, and provide the projected vertex resolution of \SIrange{5}{7}{\milli\meter} as well as the drift coordinate-dependent \emph{TPC-PDS Matching} efficiency, defined as the fraction of events matched to a flash with a traceable signal contribution, averaging \num{66}\% for HD and \num{35}\% for VD. Finally, using the near-threshold \emph{Selected Energy} method (\qtyrange{4}{20}{\mega\electronvolt}) and the Pandora reconstruction assuming a perfect interaction time (\qtyrange{30}{70}{\mega\electronvolt}), we achieve neutrino energy resolutions of \SI{14}{\percent} and \SI{17}{\percent} for HD, and \SI{18}{\percent} and \SI{17}{\percent} for VD, respectively, demonstrating DUNE's capability to reconstruct low-energy neutrino interactions with high precision and enabling sensitive probes of astrophysical neutrino sources.}

\begin{document}
\maketitle
\flushbottom
\acresetall
\newpage
\section{Introduction}\label{sec:intro}

The \ac{DUNE} \cite{DUNE:2020lwj} is a future flagship neutrino experiment with a broad physics program including precision long-baseline neutrino oscillation measurements \cite{DUNE:2020jqi}, searches for \ac{BSM} particles \cite{DUNE:2020fgq}, and probing low-energy neutrino astrophysics \cite{DUNE:2020zfm}. The experiment will include four \ac{FD} modules in two phases at the \ac{SURF} with a 4300-meters-of-water-equivalent overburden, a neutrino beam built at \ac{FNAL}, and a suite of near detectors. Phase I of the experiment will construct two 17.5-kt \ac{LArTPC} detectors: \ac{HD} \cite{DUNE:2020txw} and \ac{VD} \cite{DUNE:2023nqi}; while Phase II will expand the physics scope with a third enhanced \ac{LArTPC} and a fourth module (denoted \textit{of opportunity}), both aiming to increase the sensitivity for low-energy searches \cite{DUNE:2025gyl}. With completion of the first module, \ac{DUNE} will be the first astrophysical neutrino experiment with millimetre-scale readout granularity (\SIrange{5}{7.5}{\milli\meter} wire and strip pitch), giving few-centimetre-long tracks of low-energy electrons a vertex resolution at the sub-centimetre level (\cref{sec:VERY_LOW_ENERGY}), and enough mass for high-count astrophysical neutrino sensitivity.  

\begin{figure}[ht!]
    \centering
    \includegraphics[width=0.49\linewidth]{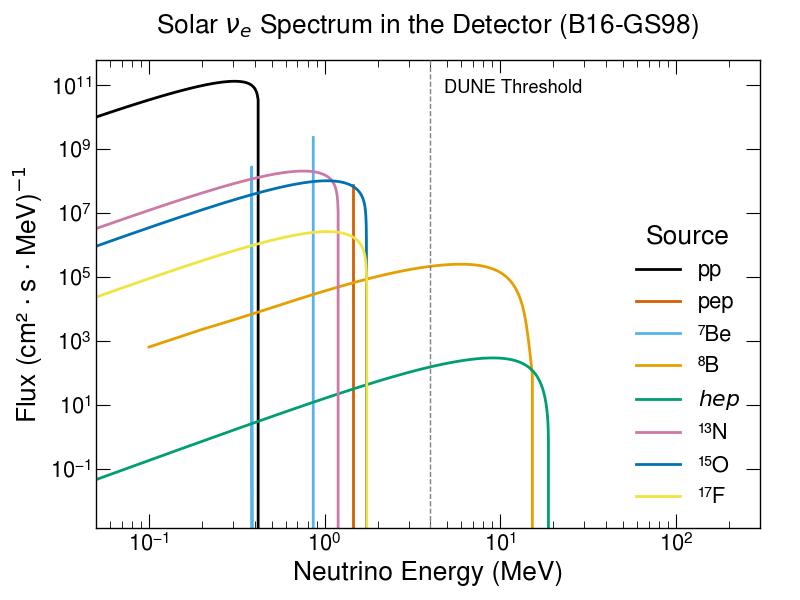}
    \includegraphics[width=0.49\linewidth]{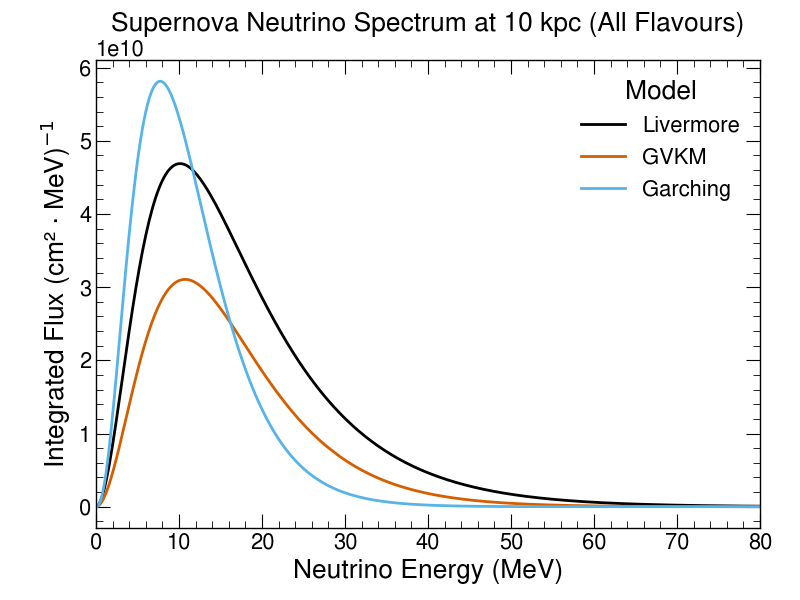}
    \caption[width=1\linewidth]{(Left) Solar $\nu_e$ flux in the detector (annual average, including matter effects in the Sun and the Earth), based on the B16 Standard Solar Model \cite{Vinyoles:2016fud} and computed with SNUfish~\cite{Manthey:2026snufish}. The dashed line marks the \SI{4}{\mega\electronvolt} \ac{DUNE} threshold assumed in this work. (Right) Time-integrated neutrino fluence spectra, summed over all flavours ($\nu_e + \bar{\nu}_e + \nu_x$, with $\nu_x = \nu_\mu + \nu_\tau + \bar{\nu}_\mu + \bar{\nu}_\tau$), as provided by SNOwGLoBES~\cite{snowglobes}, for different \ac{SN} neutrino models \cite{livermore-totani1998future,Gava:2009pj,Hudepohl:2009tyy}, for a core-collapse \ac{SN} at 10~kpc.\label{fig:SIGNAL}}
\end{figure}

\begin{figure}[ht!]
    \centering
    \includegraphics[width=0.7\linewidth]{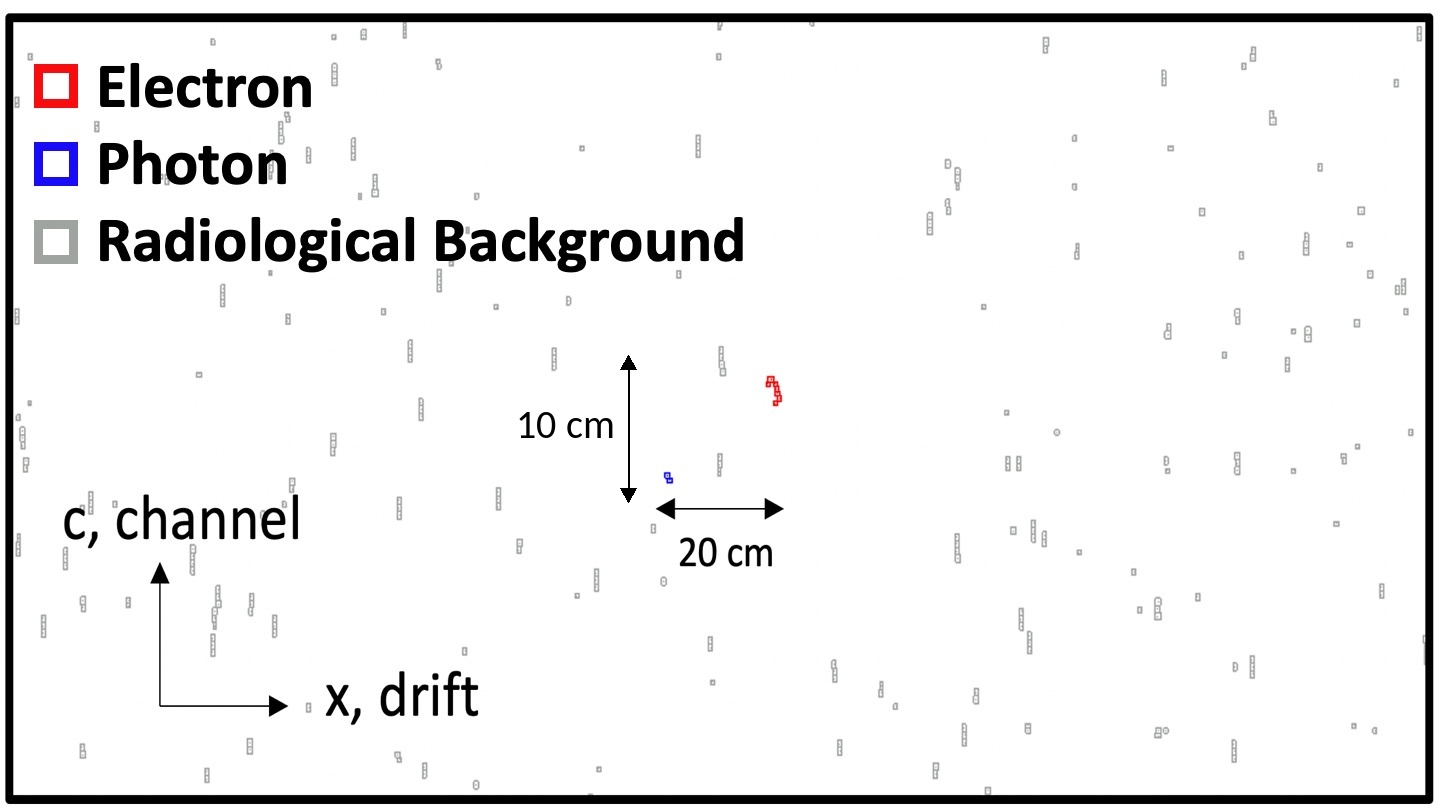}
    \caption[width=1\linewidth]{A 17.8 MeV simulated neutrino \ac{CC} interaction event display as detected by a \ac{LArTPC}. The reconstructed signals from the neutrino interaction are highlighted. Red represents electron charge deposition, and blue represents photon charge deposition, surrounded by grey radiological background charge deposition. The displayed size of the squares is proportional to the collected charge. The $x$ coordinate represents the drift direction, and the $y$ coordinate relates to the detector readout channel (\SI{5}{\milli\meter} pitch); note the different spatial scales of the two axes. The radiological activity shown is that of the simulated readout window over the displayed drift range of about \SI{2.3}{\meter}, i.e. about \SI{1.4}{\milli\second} of drift time. \label{fig:EVENT}}
\end{figure}

In this paper, we describe the first two end-to-end reconstruction pipelines for neutrinos at these energies and describe the expected performance of these pipelines for the two Phase I far detector modules. \ac{DUNE} is well positioned to study neutrino emission from two astrophysical sources: the Sun and a galactic core-collapse supernova (\ac{SN}) (see \cref{fig:SIGNAL}).  The Sun produces most of its energy through the $p-p$ fusion chain, which produces neutrinos through five nuclear interactions from which two produce neutrinos above the \ac{DUNE} threshold, defined in this work as the energy (about \SI{4}{\mega\electronvolt}) above which low-energy physics measurements are targeted, since below it the observed activity is completely dominated by radiological backgrounds (see \cref{sec:background}; it lies just above the first allowed transition of the $\nu_e$ \ac{CC} reaction on argon at about \SI{3.9}{\mega\electronvolt}, \cref{sec:low-e-scattering-lar}): $^{8}$B decay (extending to \SI{15}{\mega\electronvolt}) and $^3$He$-$p fusion (extending to \SI{19}{\mega\electronvolt}) \cite{Capozzi:2018dat,MantheyCorchado:2024nao}. A \ac{SNB} produces an enormous flux of neutrinos in the tens-of-MeV range. \ac{DUNE} expects to see several thousand electron-neutrino ($\nu_e$) charged-current interactions on argon ($\nu_e + {}^{40}\mathrm{Ar} \to e^- + {}^{40}\mathrm{K}^*$, \cref{sec:LOW_ENERGY_NEUTRINOS}) from a typical galactic \ac{SNB}, 10~kpc from Earth, assuming \SI{40}{\kilo\tonne} of fiducial volume~\cite{DUNE:2020zfm} and will have pointing capabilities to determine the direction of a stellar core collapse via its neutrino emission \cite{DUNE:2024ptd}. Argon detectors have long been recognised as excellent instruments to study these fluxes due to their large charged-current cross section~\cite{Raghavan:1986hv,Andringa:2023aax}, making them complementary to other multi-\unit{\kilo\tonne} scale water and scintillator detectors, which are primarily sensitive to electron antineutrinos ($\bar{\nu}_e$) through inverse beta decay on free protons ($\bar{\nu}_e + p \to e^+ + n$, IBD) and to all flavours through neutrino-electron elastic scattering. The corresponding $\bar{\nu}_e$ charged-current reaction on argon has a higher threshold and a much smaller cross section than the $\nu_e$ one (\cref{sec:LOW_ENERGY_NEUTRINOS}), so the argon signal is dominated by $\nu_e$. The dominant neutrino signal in this energy regime is the inelastic \ac{CC} signal channel. Interactions via \ac{ES} also occur at lower rates with a simpler topology, and \ac{NC} inelastic interactions can produce detectable de-excitation gammas of $\mathcal{O}$(\SI{10}{\mega\electronvolt}), but without a final-state lepton. Therefore, we focus on the distinctive topology of \ac{CC} interactions, which emit a final-state electron accompanied by de-excitation gammas (see~\cref{fig:EVENT}) or a neutron emitted by the $^{40}\mathrm{K}^*$ excited nucleus.

To account for this topology, both algorithms presented in this work identify an electron deposit and search for nearby activity from Compton electrons produced by the de-excitation products. The numerous \ac{LArTPC} detectors operated to date~\cite{ArgoNeuT:2012detector,MicroBooNE:2016pwy,SBND:2020scp,ICARUS:2023gpo,DUNE:2020cqd} have not had the exposure to observe these astrophysical fluxes (as a galactic \ac{SN} has not been observed since the technology was developed), and lower flux components of solar neutrino measurements have been limited by current experimental mass scales, $\mathcal{O}$(10) to $\mathcal{O}$(100) tonne, which have primarily measured \unit{\giga\electronvolt}-scale accelerator-produced neutrinos. Consequently, typical neutrino reconstruction algorithms used by these experiments, such as Pandora~\cite{Marshall:2015rfa,Thomson_2009,DUNE:2022wlc}, are trained and developed for neutrino energies above \SI{100}{\mega\electronvolt}. \unit{\mega\electronvolt}-scale (\textit{blip}) reconstruction has been developed in these experiments as a general capability, and applied to improve \unit{\giga\electronvolt}-scale neutrino reconstruction through the $<$\SI{3}{\mega\electronvolt} de-excitation and neutron activity surrounding neutrino interactions~\cite{ArgoNeuT:2018tvi}, to demonstrate detector calibration and particle identification~\cite{MicroBooNE:2023sxs,MicroBooNE:2024prh,LArIAT:2024capture,MicroBooNE:2026tl208}, and to search for new physics~\cite{ArgoNeuT:2019ckq,MicroBooNE:NOTE1134}. Neutrinos in the tens-of-MeV regime have been studied in the context of \acp{LArTPC} through solar and \ac{SN} sensitivity studies~\cite{Capozzi:2018dat,DUNE:2020zfm,DUNE:2024ptd}, studies of the $\nu_e$--Ar cross section in this regime~\cite{Hajjar:2026selfcal,Cheng:2026candles}, and studies and searches for muon decay-at-rest neutrinos at Fermilab \acp{LArTPC}~\cite{Grant:2015dar,BenevidesRodrigues:2022thesis}. This work is the first to project solar and \ac{SN} reconstruction performance with full low-energy reconstruction pipelines and a complete radiological background model.

The critical energy in argon for electromagnetic shower development is \SI{30.5}{\mega\electronvolt}~\cite{Bonivento:2024qpn}. Electrons transition from \ac{MIP} tracks to shower topologies at this energy. This motivates the development of two reconstruction streams: a cluster-based, \textit{near-threshold} energy reconstruction method (where \textit{threshold} refers to the \ac{DUNE} threshold defined above, a neutrino-energy threshold; it is distinct from the detection threshold of the reconstruction, the electron kinetic energy of about \SIrange{0.5}{1}{\mega\electronvolt} above which an electron forms a reconstructed cluster, discussed in \cref{sec:VERY_LOW_ENERGY}) targeted at solar neutrino energies ($E_\nu<$\SI{19}{\mega\electronvolt}) and an expansion of the Pandora algorithm which robustly identifies radiative energy losses associated with the electron that is expected at higher energies, relevant for \ac{SN} neutrinos. We describe \ac{DUNE}'s modelling of signal neutrinos and radiological backgrounds in \cref{sec:LOW_ENERGY_NEUTRINOS} and the detector simulation in \cref{sec:DETECTOR_RESPONSE}. The two reconstruction streams applied to \ac{DUNE}'s Phase I far detectors are detailed in \cref{sec:VERY_LOW_ENERGY} for the near-threshold and \cref{sec:PANDORA} for the Pandora methods. In \cref{sec:ENERGY_CALIBRATION}, we examine the complementary energy resolution results for both reconstructions. Finally, a summary of the reconstruction performance is shown in \cref{sec:SUMMARY}.

\section{Low-energy neutrinos and background model\label{sec:LOW_ENERGY_NEUTRINOS}}
To model and simulate the low-energy interactions in \ac{DUNE}'s far detectors, it is essential to first understand the properties of low-energy neutrino interactions in \ac{LAr}. The neutrino event generator \ac{MARLEY}~\cite{marley-base} is employed to emulate neutrino-nucleus scattering at these low energies. Additionally, it is crucial to account for radiological and external backgrounds, which are simulated using the Decay0~\cite{Decay0,Ponkratenko:2000um} event generator.

\subsection{Low-energy neutrino interactions in \acs{LAr}}\label{sec:low-e-scattering-lar}
Low-energy (\SI{<100}{\mega\electronvolt}) neutrino signals at \ac{DUNE} will be captured by the \ac{LArTPC} far detectors. At these energies, their interactions with the argon atom are classified in three channels: \acs{CC}, \acs{ES}, and \acs{NC}:

\begin{align}
    \text{CC}:&\quad \nu_e + \ce{^{40}Ar} \longrightarrow \ce{^{40}K^*} + e^-\,, \label{eq:CC}\\
    \text{CC}:&\quad \bar{\nu}_e + \ce{^{40}Ar} \longrightarrow \ce{^{40}Cl^*} + e^+\,, \label{eq:CC_bar}\\
    \text{ES}:&\quad \nu + e^- \longrightarrow \nu + e^-\,, \label{eq:ES}\\
    \text{NC}:&\quad \nu + \ce{^{40}Ar} \longrightarrow \nu + \ce{^{40}Ar^*}\,. \label{eq:NC}
\end{align}

The dominant \ac{CC} interaction on argon can occur in two sub-channels, for $\nu_e$ and $\bar{\nu}_e$ (\cref{eq:CC,eq:CC_bar}). The $\nu_\mu$ and $\nu_\tau$ flavours cannot participate in this charged-current interaction because neutrinos are not energetic enough to produce a $\mu$ lepton or $\tau$ lepton. These reactions have energy thresholds of \SI{1.504}{\mega\electronvolt} for $\nu_e$ and \SI{8.50}{\mega\electronvolt} for $\bar{\nu}_e$, owing to the mass difference between the $^{40}$Ar and the $^{40}$K or $^{40}$Cl ground states, as well as the energy required to produce an electron or positron: for $\nu_e$ the threshold is the atomic mass difference itself, while for $\bar{\nu}_e$ it is the $^{40}$Cl $\beta$-decay $Q$ value, \SI{7.48}{\mega\electronvolt}, plus $2m_e$. However, although the threshold for the $\nu_e$-CC reaction is $Q = \SI{1.504}{\mega\electronvolt}$, this corresponds to a highly suppressed transition, and the first allowed transition occurs at $Q \sim \SI{3.9}{\mega\electronvolt}$~\cite{nuclide-chart-a40}; likewise the $^{40}$Cl ground state is $2^-$, and the $\bar{\nu}_e$ cross section used here~\cite{VanDessel:2019atx} is negligible below about \SI{16}{\mega\electronvolt}.

In the \ac{ES} channel, all neutrino flavours can scatter elastically from atomic electrons in argon via neutral-current exchange, and electron neutrinos can additionally scatter via charged-current exchange (\cref{eq:ES}). This additional charged-current contribution makes the elastic-scattering cross section flavour-sensitive, providing a signature through the recoil electron that allows for flavour identification.

Finally, in the \ac{NC} channel, all neutrino flavours can scatter from an argon nucleus via neutral-current exchange, exciting the nucleus and often resulting in a gamma cascade. The \ac{NC} process is flavour-blind and does not correlate the observable energy with the neutrino energy, so it can provide an independent measurement of the total neutrino flux (\cref{eq:NC}). The most prominent excitation energy is approximately \SI{10}{\mega\electronvolt}, which is visible as a single gamma cascade in DUNE~\cite{PhysRevLett.57.1801,PhysRevC.73.054306,PhysRevC.100.034305,TORNOW2022137576,PhysRevD.108.043005}. However, there is significant theoretical uncertainty in the cross-section values~\cite{NAGU2020114888}, so this channel is not considered further in the reconstruction studies presented here, although it should still be accounted for in the background budget of any low-energy physics analysis.

\begin{figure}[ht!]
    \centering
    \includegraphics[width=0.65\linewidth]{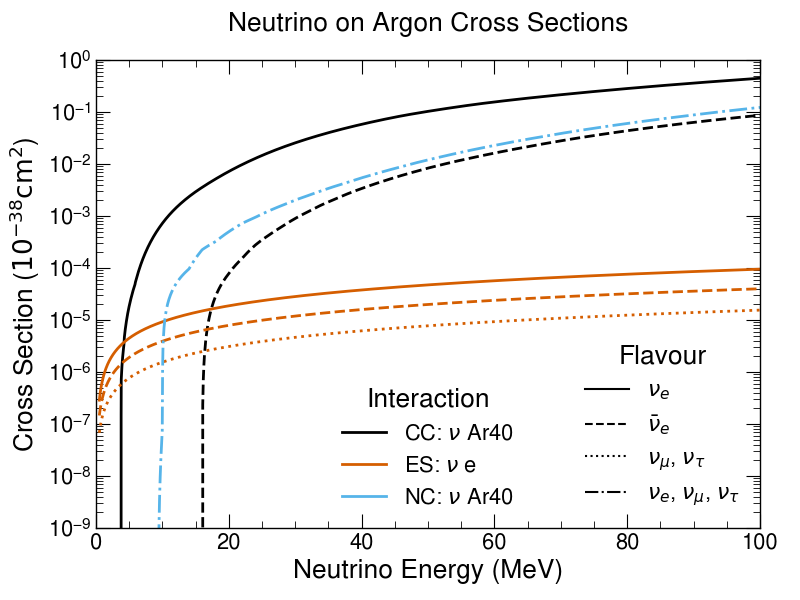}
    \caption[Cross sections for neutrino-argon interactions at low energies.]{Per-interaction cross sections for neutrinos on argon relevant at low energies. The $\nu_e$-CC and the ES cross sections are those of the MARLEY~\cite{marley-base} reactions used in the official \ac{DUNE} production (\texttt{ve40ArCC\_Bhattacharya2009} and \texttt{ES}, MARLEY~1.2.1), evaluated with MARLEY~2.0.0 in its version-1 configuration through SNUfish~\cite{Manthey:2026snufish}. The $\bar{\nu}_e$-CC cross section is the HF+CRPA calculation of Van Dessel et al.~\cite{VanDessel:2019atx}, with the free axial coupling $g_A = 1.27$. The NC cross section is the excitation of the measured $1^+$ levels of $^{40}$Ar between 9.3 and \SI{10.3}{\mega\electronvolt}~\cite{Tornow:2025ar40m1} in the allowed approximation, plus the HF+CRPA continuum of Ref.~\cite{VanDessel:2019atx}. At tree level the $\nu_\mu$ and $\nu_\tau$ ES cross sections are identical and are shown as one curve, and the flavour-blind NC cross section is common to all flavours.}
    \label{fig:cross-sections}
\end{figure}

The neutrino-argon cross sections are shown in \cref{fig:cross-sections}, showing that the $\nu_e$-CC channel dominates the low-energy signal by at least an order of magnitude throughout our energy range of interest. The currently large theoretical uncertainties on cross sections affect any measurement relying on this channel, and would have an impact on the supernova neutrino spectral parameter fitting \cite{DUNE:2023rtr}.

\subsection{Neutrino-nucleus scattering in \acs{MARLEY}}\label{sec:marley-generator}
\ac{MARLEY} is a Monte Carlo (MC) neutrino event generator built to simulate \unit{\mega\electronvolt} neutrino-nucleus interactions by appropriately describing the discrete structure of the nucleus and implementing a nuclear de-excitation engine. It provides an implementation for the $\nu_e$-\ac{CC} and -\ac{ES} interaction channels, and has become the standard tool for generating this type of event in liquid argon neutrino experiments, including \ac{DUNE}. This work makes use of the cross-section model implemented in \ac{MARLEY} 1.2.1~\cite{marley-base}. \ac{MARLEY} models neutrino-nucleus interactions as two separate, sequential processes: the neutrino-nucleus scattering and the nuclear de-excitation.

In the first process, the initial interaction between the neutrino and the nucleus produces an outgoing lepton and a final-state nucleus in an excited state. For neutrino \ac{CC} interactions, the relevant reaction is that of equation~\labelcref{eq:CC}. The computed cross section for this reaction is inclusive in the nuclear de-excitation products. In the second process, the final-state nucleus, produced in an excited state ($^{40}\mathrm{K}^*$), is sequentially de-excited, emitting a series of product particles (mostly gammas, but also protons, neutrons and heavier fragments) until the ground state is reached.

\subsection{Radiological backgrounds}\label{sec:background}
Across the neutrino energy range considered in this work, the relevant background processes are radiological in origin: the 4300-meters-of-water-equivalent overburden at \ac{SURF}~\cite{DUNE:2020lwj} suppresses cosmogenic and muon-induced spallation activity to a negligible level, so these are not considered further in this work. The DUNE background model has been progressively developed over the years to correctly reflect assay measurements and the evolving detector components~\cite{Westerdale:2024cossurf}. Beyond the decay of internal \ac{LAr} isotopes, the latest DUNE radiological model (version 3) accounts for the gammas and neutrons from inside and outside the cryostat. The main background contributions are classified into: liquid argon, detector component, and external backgrounds.

\begin{figure}[ht]
    \centering
    \includegraphics[width=.49\linewidth]{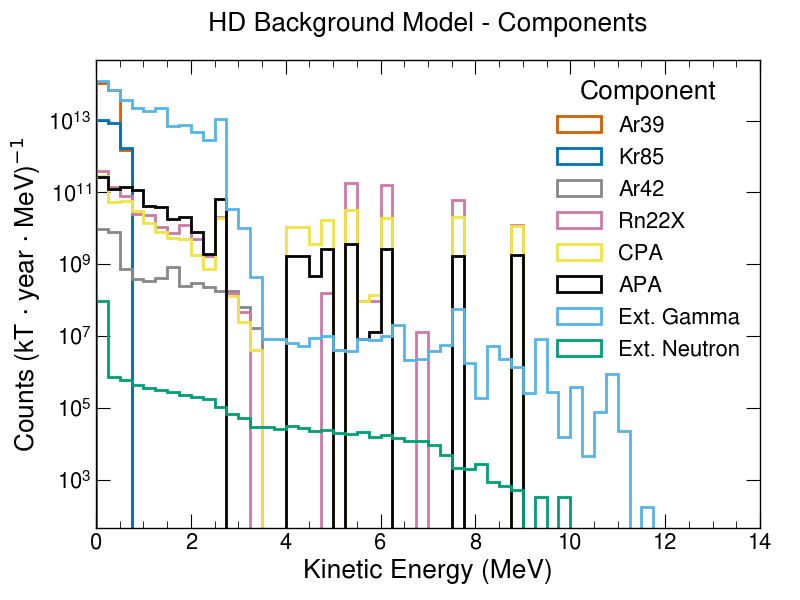}
    \includegraphics[width=.49\linewidth]{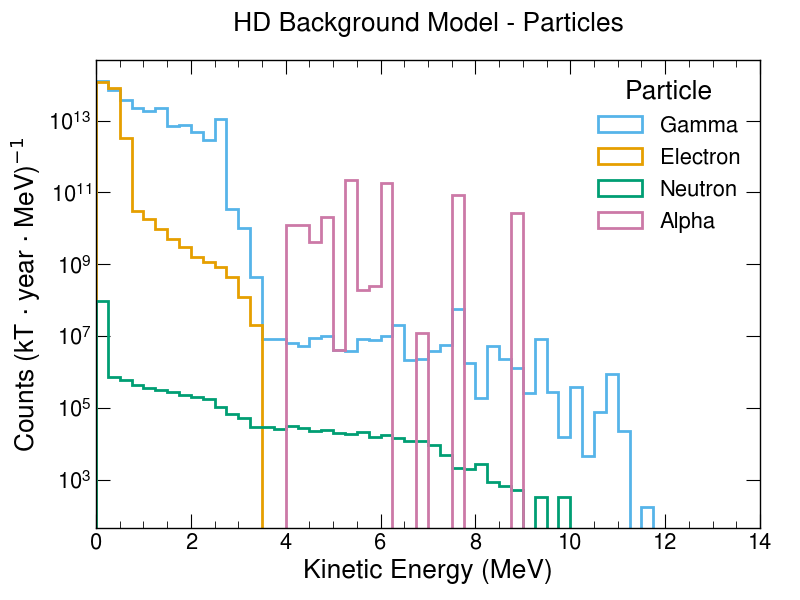}
  \caption{Simulated particle flux from \ac{DUNE}'s Background Model version 3. (Left) Split by background component. (Right) Split by particle type, where Gamma and Neutron denote the external gamma and neutron fluxes. These external fluxes are computed at the inner surfaces of the cryostat, where they are further propagated and combined with the rest of the intrinsic backgrounds. The narrow peaked structures visible in several components are physical, corresponding to characteristic gamma-ray lines from the underlying radioactive decay chains, rather than Monte Carlo statistical fluctuations.\label{fig:BACKGROUND_MODEL}}
\end{figure}

For the liquid argon backgrounds, the most prominent contribution comes from $^{39}\mathrm{Ar}$, which decays via $\beta^-$ radiation with an endpoint of \SI{0.565}{\mega\electronvolt} \cite{benetti2007measurement}. Other $\beta^-$ decaying radioactive contaminants are $^{85}\mathrm{Kr}$, $^{42}\mathrm{Ar}$ \cite{barabash2016concentration} and $^{212}\mathrm{Pb}$ from the $^{220}\mathrm{Rn}$ decay chain \cite{MicroBooNE:2023sxs}, with similar $\sim$\,$0.5\!-0.6$~MeV endpoints. Although $^{42}\mathrm{Ar}$ itself has a low endpoint, its progeny $^{42}\mathrm{K}$ $\beta^-$-decays with a much higher endpoint of \SI{3.5}{\mega\electronvolt}, making it the key background setting the \SI{4}{\mega\electronvolt} low-energy threshold. The $^{222}\mathrm{Rn}$ chain contains $\alpha$-decays with kinetic energies \SI{>5}{\mega\electronvolt}. While the original elements disperse freely through the argon volume, their daughters can be charged and drift through the volume towards the \ac{CPA}. This ion transport is simulated and included as an intrinsic argon activity on the \ac{CPA}; these re-deposited daughters are therefore counted with the liquid argon backgrounds, not with the detector components below.

The dominant contributors to the detector component backgrounds are the FR4 (fibreglass) that makes up both cathode and anode (\ac{APA} or \ac{CRP}) structures (in both detectors), the stainless-steel \ac{APA} support structures (in \ac{HD}), and the \ac{PD} units (in both detectors). High-purity-germanium assays of representative samples were used to determine the activities of these components; a detailed account of these measurements will be presented in a forthcoming dedicated DUNE background paper~\cite{DUNE:2026background}.

Backgrounds coming from outside the cryostat provide the third background category. The cavern housing the cryostat is excavated directly from the surrounding rock and lined with a layer of sprayed concrete (shotcrete) for structural stability. The dominant contribution comes from the external gammas produced by natural radioactivity from $^{238}\mathrm{U}$ and $^{232}\mathrm{Th}$ in the rock and shotcrete. A gamma flux of $9.2 \pm 0.2$\,$\gamma$~\unit{\per\centi\meter\squared\per\second} is included, assuming the shotcrete assay results coming from the final manufacturer. The flux is propagated from the cavern through the cryostat to the inner walls. Similarly, a neutron flux from the rock and shotcrete of $2.2\times10^{-6}$\,neutrons~\unit{\per\centi\meter\squared\per\second} is propagated to the interior of the cryostat based on the conservative assay results. Sub-dominant $\gamma$ fluxes from neutron capture in the rock and the cryostat, as well as gammas coming from radioactivity in the cryostat foam, are also included. Planned in-situ measurements of these fluxes will refine the conservative estimates adopted here. The kinetic energy of particles produced by the DUNE Radiological Model 3 is shown in \cref{fig:BACKGROUND_MODEL}, differentiated by source and particle. Going forward, when discussing reconstructed energy contributions, we classify them into: \emph{Signal}, correlated neutrino interaction activity (mainly de-excitation gammas but also other secondary products); \emph{Intrinsic Background}, irreducible \ac{LAr} and detector component contamination; and \emph{External Background}, the contribution from the cavern rock that manages to propagate to the active \ac{LAr} volume of the detector. The \ac{LAr} and detector component backgrounds are jointly referred to as \textit{intrinsic}, distinguishing them from the \textit{external} backgrounds, which could potentially be shielded in future detector upgrades.
\section{Detector response simulation\label{sec:DETECTOR_RESPONSE}}
Due to computing and processing limitations, reduced \textit{workspace} versions of the full detector geometries are used in simulations to study the low-energy reconstruction performance (see~\cref{fig:GEOMETRY}). These workspace geometries reproduce the local readout and drift structure of the full detector modules. Notice how the frame of reference is the same for the two geometries in terms of position with respect to the cryostat. This is chosen to define a common \emph{drift coordinate} which can be used to compare the reconstruction performance along the true drift direction of the two. Backgrounds per unit volume are expected to be the same as in the full-size geometry, since intrinsic (\ac{LAr} and detector-component) activity scales with volume; only the relative contribution of external backgrounds is emphasised by the smaller workspace volume, owing to its different surface-to-volume ratio. This does not, however, prevent the reconstruction performance reported here from being interpreted as compatible with the background conditions of the full-size geometry. This section first describes the \ac{HD} and \ac{VD} workspace geometries, before detailing the simulation and calibration chain applied to both.

\subsection{\acs{DUNE} far detector modules}
\begin{figure}[ht!]
    \centering
    \includegraphics[width=.49\linewidth]{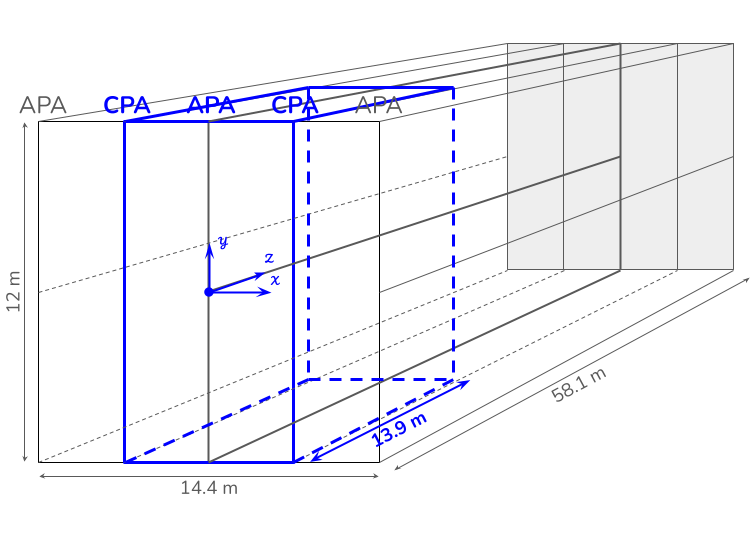}
    \includegraphics[width=.49\linewidth]{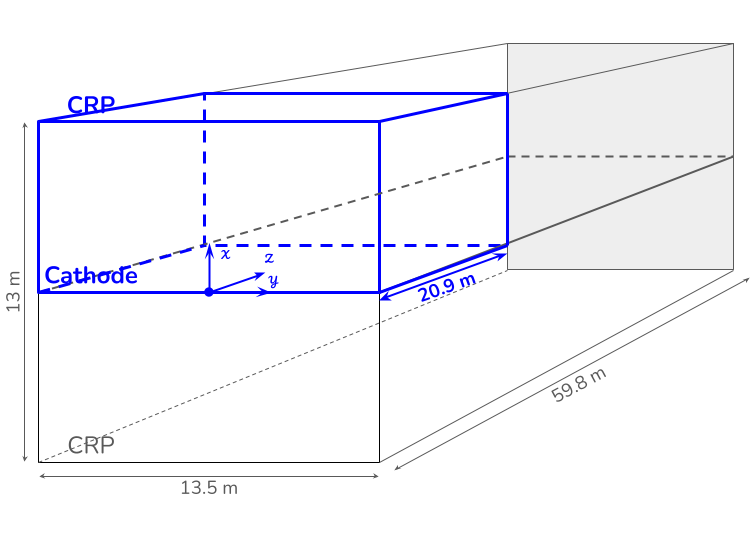}
    \caption{At-scale depiction of the \ac{HD} (Left) and \ac{VD} (Right) workspace geometries (blue) within the full \ac{FD} module (grey). \ac{HD} comprises two \SI{3.6}{\meter} horizontal drift volumes flanking a central \ac{PDS}-instrumented anode (APA) plane, with a cathode (CPA) plane bounding each of the two outer edges of the workspace volume. \ac{VD} comprises a single \SI{6.5}{\meter} vertical drift volume, with the light-opaque anode (CRP) plane at the top and the \ac{PDS}-instrumented cathode plane at the bottom, the \ac{PDS} also extending onto the surrounding membrane walls. The coordinate system used in each version is also shown in blue, with $x$ as the drift coordinate, $z$ as the long coordinate, and $y$ as the remaining coordinate.\label{fig:GEOMETRY}}
\end{figure}

The \ac{HD} workspace geometry consists of two \SI{3.6}{\meter}-long drift volumes with a horizontal drift direction, separated by a central instrumented \ac{APA} that is flanked by a pair of \acp{CPA} set to a drift potential of \SI{180}{\kilo\volt}, producing an electric field of \SI{500}{\volt\per\centi\meter} (see~\cref{fig:GEOMETRY}, left). The \ac{APA} is formed of multiple anode modules that are \SI{6}{\meter} tall and \SI{2.3}{\meter} wide. The \ac{APA} is six anode modules long and two anode modules tall, defining a \qtyproduct{7.2x12x13.9}{\meter} active volume. The APA is equipped with three planes of sense wires, all with a \SI{5}{\milli\metre} pitch and oriented at $\pm$\SI{35.7}{\degree} and \SI{0}{\degree} to the vertical. The two planes positioned closest to the drift volume observe the signal via induction as the drift electrons transition through the layers, with the rear \textit{collection} plane stopping and collecting the drifting electrons. This results in three semi-independent \textit{views} of a neutrino interaction that, combined with the drift-time information used to infer the drift coordinate, can be used to create 3D representations of charged particles in the detector. In the \ac{HD} module, the induction wires wrap around the \ac{APA} frame, so each induction channel reads wire segments on both faces of the \ac{APA}, and therefore both drift volumes, as well as several segments along the length of the \ac{APA}. This reduces the overall channel count, but an induction hit alone does not identify the drift volume or the wire segment it comes from. Each face has its own collection plane, read by separate channels, so the collection hits identify the drift volume, and the induction hits are assigned to it by matching them in time and position with the collection hits (disambiguation, \cref{sec:DETECTOR_RESPONSE}).

The \ac{VD} workspace geometry ultimately relies on the same detection principle as the \ac{HD} detector, but hosts some characteristic differences (see~\cref{fig:GEOMETRY}, right). The \ac{VD} geometry consists of a single \SI{6.5}{\meter} long vertical drift volume enclosed by a cathode and an instrumented anode with an electric field of \SI{450}{\volt\per\centi\meter}, which requires a higher cathode voltage of \SI{294}{\kilo\volt}. The \ac{VD} anode is formed of so-called \ac{CRP} modules, each consisting of three planes of perforated double-sided \ac{PCB} layers that are etched with readout strips. These strips serve an equivalent purpose to the sense wires on the \ac{HD}'s \acp{APA}. The perforations allow the drift electrons to travel between the planes, inducing a signal on the front two planes and ultimately reaching the collection strips at the back of the \ac{CRP}. The readout planes are oriented at $\pm$\SI{30}{\degree} and \SI{0}{\degree} relative to the horizontal axis, with strip pitches of \SI{7.5}{\milli\meter} for the induction planes and \SI{5}{\milli\meter} for the collection plane. The overall anode comprises 28 \ac{CRP} modules, defining an active volume of \qtyproduct{13.5x6.5x20.9}{\meter}.

Given the larger drift distance in \ac{VD}, Xe doping on the order of 10~ppm is foreseen because of the higher Rayleigh scattering length at \SI{175}{\nano\metre}, characteristic of Xe scintillation, than at \SI{127}{\nano\metre}, characteristic of Ar scintillation. In Xe-doped \ac{LAr} the energy of the long-lived argon triplet excimers is transferred to xenon, which emits at \SI{175}{\nano\metre}: the fast argon singlet component is kept, while the slow component is shifted in wavelength and its time structure is modified by the transfer time constants. Xe doping also recovers part of the light lost to quenching by nitrogen impurities, which at the ppm level shorten the triplet lifetime and reduce the light yield of pure \ac{LAr}; nitrogen quenching is not simulated in this work, which assumes the nominal argon purity. The \ac{PDS} for both modules, \ac{HD} and \ac{VD}, employs \ac{XA} devices~\cite{machado2018x}. In the case of \ac{HD}, they are placed on the \ac{APA} planes, in between the \ac{APA}'s wires. There are 10 bars per \ac{APA} and 4 \acp{XA} per bar with an optical acceptance window of \qtyproduct{50x12}{\centi\meter} each~\cite{alvarez2024measurement}. In the case of \ac{VD}, since \acp{CRP} are opaque to light, the \acp{PD} will be placed on the (high voltage) \ac{CPA} plane and on the module's cryostat membrane walls, outside the active volume. In the reduced geometry used in the simulation, there is a total of 112 \ac{CPA} and 72 membrane \acp{PD} of \qtyproduct{60x60}{\centi\meter} acceptance area~\cite{botogoske2026measurementxarapucasabsolutephoton}. This corresponds to an approximate photocathode coverage, relative to the instrumented surface, of \SI{1.4}{\percent} of the anode plane in \ac{HD} (40 \ac{XA} units of \qtyproduct{50x12}{\centi\meter} over a \qtyproduct{12x13.9}{\meter} anode face), and of \SI{14}{\percent} of the \ac{CPA} plane together with \SI{6}{\percent} of the membrane walls in \ac{VD} (112 and 72 \acp{PD} of \qtyproduct{60x60}{\centi\meter}, over a \qtyproduct{13.5x20.9}{\meter} \ac{CPA} plane and \SI{447.2}{\meter\squared} of membrane wall, respectively). The simulation assumes a photon detection efficiency of \SI{3}{\percent} for the \ac{HD} \acp{XA}, and \SI{2.7}{\percent} for the \ac{VD} ones (\SI{3}{\percent} reduced by the \SI{90}{\percent} optical transmission of the cathode and membrane meshes), consistent with the measured values~\cite{alvarez2024measurement,botogoske2026measurementxarapucasabsolutephoton}; combined with the coverages above, \ac{VD} collects more light per unit of deposited energy than \ac{HD}, but over a longer and more variable distance between the interaction and the \acp{PD}.

\subsection{Simulation framework}
The particle simulation and reconstruction chain for the two geometries largely follows the same process, utilising the \ac{LArSoft} toolkit~\cite{Church:2013hea}. Following the particle generation stage composed of the \ac{MARLEY} and Decay0 producers presented in \cref{sec:LOW_ENERGY_NEUTRINOS}, the GEANT4~\cite{GEANT4:2002zbu} propagation stage tracks the final-state particles, from both the neutrino interaction and the radiological background decays, through the detector geometry. This simulation accounts for energy loss, multiple scattering, secondary particle production, and other physical processes in the liquid argon volume and surrounding materials. The energy depositions are converted to ionisation charge and scintillation light yields following the \textit{Modified Box} recombination model~\cite{RAcciarri_2013}, as implemented within the LArQL model~\cite{Larql}. The two yields are then passed forward to their respective simulations.

The \ac{TPC} charge detector response is simulated using the Wirecell toolkit~\cite{Abratenko_2022}. The ionisation charges are transported to a fixed position in front of the first induction plane, after applying a statistical accounting of longitudinal and transverse diffusion of the drift electron cloud, and charge attenuation via attachment due to impurities in the liquid argon. The simulated wire or strip currents are then calculated for each readout plane, using pre-defined response functions that convolve the current with the expected response from the front-end electronics. This process incorporates \textit{2D signal effects}, which account for the long-range signal observed by a readout channel due to drifting electrons incident on neighbouring channels. White noise and thermal (Johnson--Nyquist) noise are also injected at this point~\cite{DUNE:2026hdelectronics}. The detector response procedure results in the characteristic bipolar and unipolar digitised waveforms of the induction and collection planes. The Wirecell toolkit also provides 2D signal processing routines to isolate the signal on the waveforms, remove noise and deconvolve the detector response of the \ac{TPC}. The final output is a set of sparsified, cleaned waveforms that approximate the original charge created by the drift electrons.

The signal-processed waveforms are then passed forward to the reconstruction routines. A peak finding algorithm fits Gaussian distributions to the signal waveforms, where each successful fit is formed into an object known as a \ac{TPC} \textit{hit}. The area under all of the \ac{TPC} hits is proportional to the energy deposited by the charged particles as they propagate through the liquid argon volume.  For the horizontal drift processing chain, a disambiguation routine is then applied to the induction plane hits to deduce which drift volume they originated from. This routine combines spatial and timing information of all hits in all planes simultaneously to maximise performance. The \ac{TPC} hits are then passed forward to the higher-level reconstruction routines.

The propagation of scintillation photons in liquid argon is not performed on a per-photon basis, as it would be too computationally demanding, given the high \ac{LAr} light-yield, which is about 24000 photons per MeV of deposited energy for a \ac{MIP}. Instead, the number of photons hitting a sensitive surface and their arrival time are evaluated at runtime using a semi-analytical model describing the photon propagation in \ac{LAr} (accounting for Rayleigh scattering, absorption by impurities, and reflection and absorption on surfaces), where the model parameters have been tuned based on simulated photon emissions. This {\it fast optical simulation} model is described in Ref.~\cite{semiana} and provides a proper dependency of the detection light-yield on the distance and offset angle between the origin of the photon and the centre of a \ac{PD}. In the Xe-doped \ac{VD} simulation the argon and xenon light are propagated separately, each with its own parameterisation, and the emission times of the xenon light follow the modified scintillation time structure of \ac{LAr} doped with \SI{10}{ppm} of Xe; the propagation time of the xenon light is not included.

Once the number of arriving photons as a function of time is obtained per \ac{PD} channel, the digitisation of the signal is performed. The generation of optical waveforms takes into account the expected \ac{PDE} of the \acp{XA} \cite{alvarez2024measurement,botogoske2026measurementxarapucasabsolutephoton}, the single \ac{PE} signal response, \ac{SiPM} crosstalk, dark count rate, and electronic noise \cite{Acerbi:2025lwy,Andreotti:2024blh}. Those waveforms go through a peak finding algorithm. In the \ac{VD} case, this is simply done by looking for peaks above a threshold (usually corresponding to 1.5 \acp{PE}) and assigning the number of \acp{PE} as the integral of the peak divided by the area corresponding to a single \ac{PE}. In the \ac{HD} case, however, the single \ac{PE} shape shows a sizeable undershoot which requires a deconvolution to be performed before obtaining the number of \acp{PE} in a given peak.  

\subsection{Charge readout calibration\label{sec:HIT_CALIBRATION}}

The \ac{TPC} hit charge can be corrected to account for the signal's vertex of interaction within the detector volume, as the free electron cloud diffuses and attenuates with a characteristic lifetime while it propagates through the drift coordinate. This results in a lower imprint on the \ac{TPC} readout depending on the signal projection distance.

Beginning at the hit level, we apply calibration steps to calculate an energy that accounts for detector drift voltage and physical processes:

\begin{itemize}
    \item \textbf{Recombination factor}. A constant factor (0.63) \cite{abi2020deep} is applied a priori to the integral fit of the readout waveform to account for the electrons that are re-absorbed by the ionised argon atoms, producing scintillation light and reducing the measured drifting charge. This value is related to the electric field strength that causes ionising electrons to drift towards the anode.
    \item \textbf{Plane Calibration}. A factor is applied to each readout plane (U, V and W) to correct for the difference in signal current between the induced and collected charge on the final readout waveform. This factor is applied in the hit reconstruction, upstream of the work presented here.
    \item \textbf{Electron lifetime}. A correction is calculated from the exponential decay of the collected-charge fraction as a function of the adjusted detector time and drift distance. The simulated electron lifetime is $\SI{10}{\milli\second}$, lower than the one measured in ProtoDUNE-SP~\cite{DUNE:2020cqd}; as a shorter lifetime results in a larger, more difficult to correct charge attenuation, this choice is expected to yield a conservative estimate of the energy resolution and reconstruction efficiency relative to the higher lifetimes achieved in operating detectors. The effect is larger in \ac{VD}: its maximum drift time of about \SI{4.3}{\milli\second}, against \SI{2.3}{\milli\second} in \ac{HD}, attenuates the charge from the far end of the drift by up to about \SI{35}{\percent}, against \SI{20}{\percent} in \ac{HD}, which enters the comparison between the two geometries through the lifetime correction and its dependence on the reconstructed drift time.%
\end{itemize}

Charge-corrected \ac{TPC} hits are obtained from this charge calibration procedure, with these hits becoming the starting point for both higher-level reconstruction routines. In the following sections, both reconstruction routines developed for low-energy neutrino analyses in \ac{DUNE} are presented.
   \section{Near-threshold event reconstruction}\label{sec:VERY_LOW_ENERGY}
\begin{figure}[ht!]
    \centering
    \includegraphics[width=0.99\linewidth]{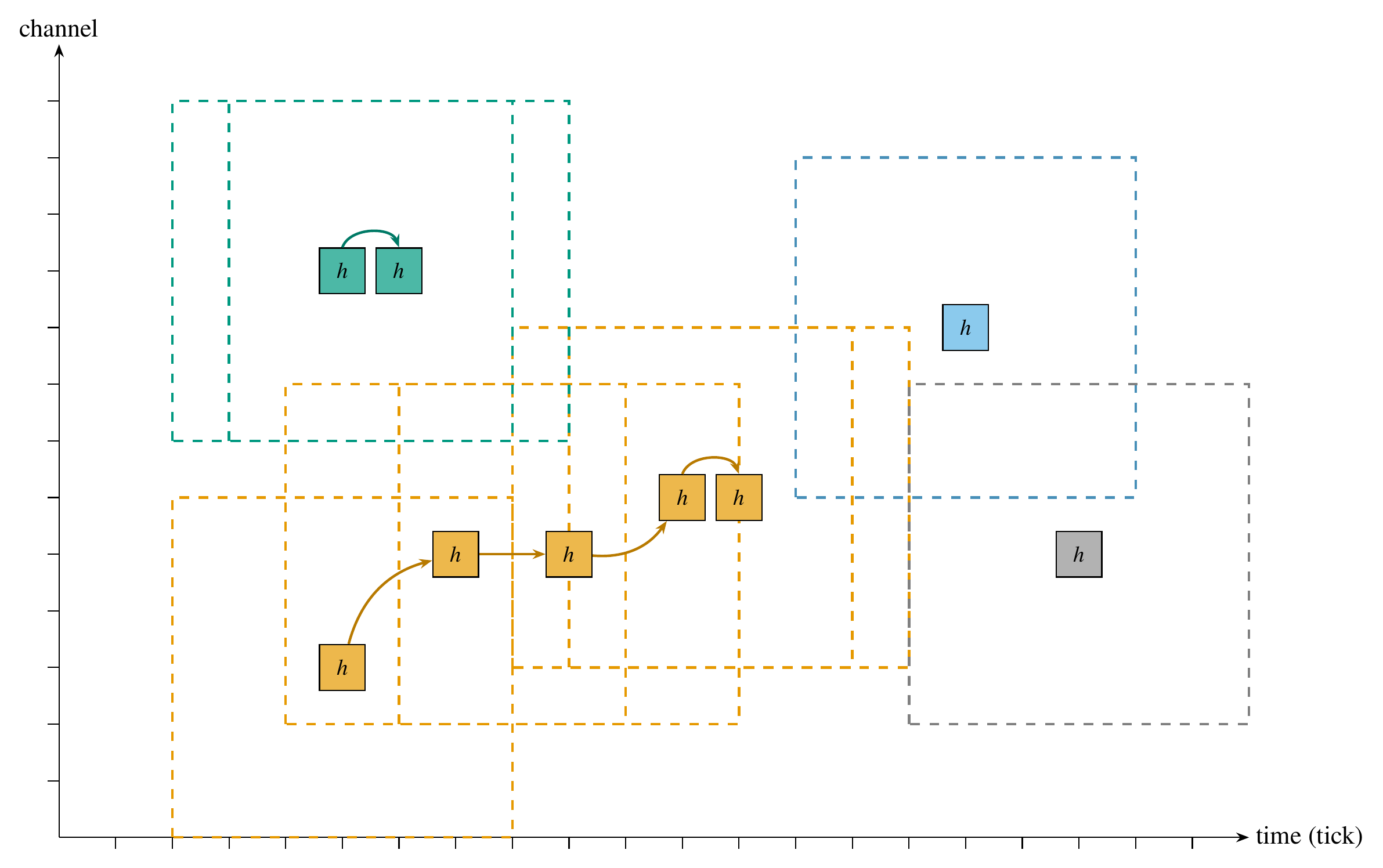}
    \caption{\ac{TPC} clustering scheme based on the successive scanning of time-ordered hits. Hits are represented as squares labelled $h$, and the dashed square around each hit is its \textit{adjacency} region. Hits of the same colour form one cluster; the blue and grey hits, with no other hit in their adjacency regions, form single-hit clusters. The arrows show how each cluster grows by chaining the hits found in the adjacency regions of the hits already clustered. For simplicity, reference distances in channel (ID) and time (ticks) are shown to be equivalent.\label{fig:TPC_CLUSTERING}}
\end{figure}

This section studies a simulated sample of \ac{CC} neutrino interactions with a uniform energy distribution between \SI{4}{\mega\electronvolt} and \SI{30}{\mega\electronvolt}, covering the lowest-energy neutrinos detectable by \ac{DUNE}, with vertices generated uniformly throughout the active volume. Beginning at the hit level, a grouping algorithm is applied independently on each \ac{TPC} readout plane, based on time and channel adjacency, to capture correlated ionisation hits into an isolated, 2D structure called a \textit{cluster} (see~\cref{fig:TPC_CLUSTERING}). At this stage, each cluster's information is reduced to a point-like object characterised by its number of hits, charge (summed over the charge of the individual hits) and a reconstructed vertex $\langle t, w\rangle$, where $t$ is the raw hit time (prior to any $t_0$-based drift-time correction, given in time ticks) and $w$ is the single local wire-pitch coordinate of that plane. \Cref{sec:EVENT_DEFINITION} details how the collection-plane cluster is subsequently combined with its matched induction-plane clusters into a 3D-cluster with vertex $\langle t, y, z\rangle$. This is the chosen object to estimate the neutrino's energy.

The premise for this near-threshold event reconstruction is that clusters capture the ionisation track of a charged particle, whether it originates from the main electron of the neutrino interaction, a de-excitation product, or background activity. The clustering parameters were selected via a scan over candidate values, and the pair found to maintain completeness while ensuring maximum purity correspond to 3 adjacent channels and \SI{12.5}{\micro\second} (both in \ac{HD} and \ac{VD}). With the full background model, the resulting clusters remain essentially free of background charge: their charge purity stays above \SI{99.8}{\percent} in \ac{HD} and \SI{99.5}{\percent} in \ac{VD} at all neutrino energies and drift distances. Their completeness, the fraction of the electron charge collected in the primary cluster, is \SIrange{94}{96}{\percent} in \ac{HD} and \SIrange{75}{89}{\percent} in \ac{VD}, rising with energy, and stays nearly constant along the drift, so pile-up with background activity accumulated over the drift does not degrade the clustering at the simulated rates. As already mentioned, this reconstruction strategy applies to neutrinos from the \ac{ES} and \ac{CC} interaction channels, as the primary target of the reconstruction in both cases is the main electron of the interactions. We focus here on the latter to understand the contribution of de-excitation gammas to the neutrino reconstruction and evaluate the channel with the highest topological complexity.

\begin{figure}[ht!]
    \centering
    \includegraphics[width=0.49\linewidth]{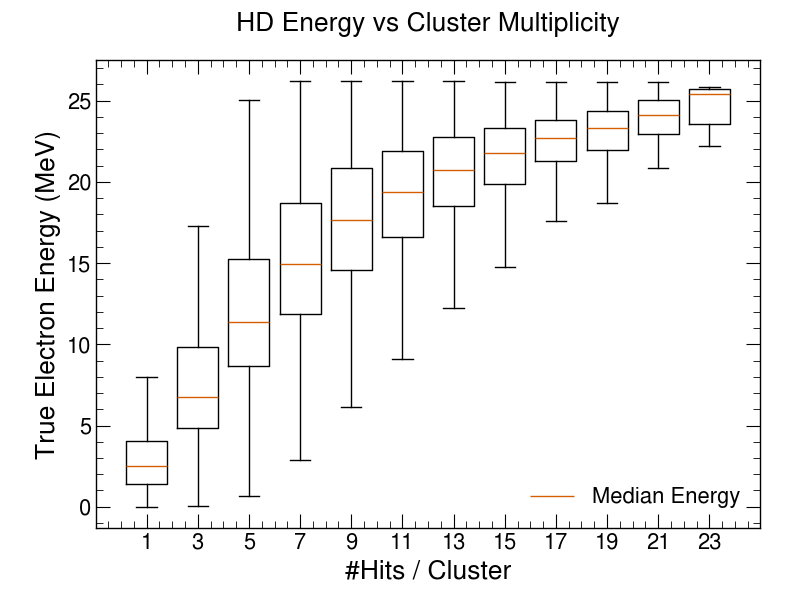}
    \hfill
    \includegraphics[width=0.49\linewidth]{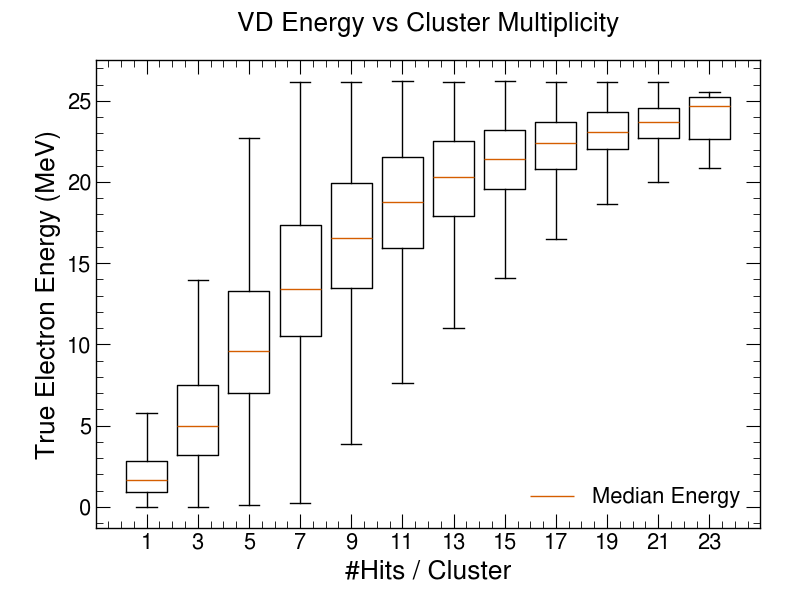}
    \caption[width=1\linewidth]{True electron energy as a function of collection-plane cluster hit multiplicity for HD (Left) and VD (Right), for the flat \qtyrange{4}{30}{\mega\electronvolt} \ac{CC} neutrino sample. The data are represented as a box plot, which visually illustrates the distribution's quartiles. Only showing odd-valued hit counts for clarity. The flattening of the median energy at the highest multiplicities is an artefact of the upper limit of the simulated sample (\SI{30}{\mega\electronvolt} neutrino energy, i.e. electron energies up to about \SI{26}{\mega\electronvolt}), which truncates the energy distribution of high-multiplicity clusters, rather than a saturation of the detector response.\label{fig:NHIT_ENERGY}}
\end{figure}

To assess how linearly the cluster hit multiplicity tracks the true electron energy, we start by analysing the \ac{CC}'s true electron energies as a function of the number of hits in the collection plane clusters. As shown in~\cref{fig:NHIT_ENERGY}, the median energy per multiplicity value grows monotonically and approximately linearly up to the \SI{19}{\mega\electronvolt} endpoint of the $^3$He$-$p flux (see~\cref{sec:intro}), so the multiplicity of a cluster is a good proxy to compute the electron’s energy. The spread observed at a given energy is influenced by the electron's emission angle relative to the wire planes, together with diffusion effects that broaden the collected charge over longer drift distances.

\subsection{Event definition}\label{sec:EVENT_DEFINITION}
Following the basic hit-clustering scheme on each \ac{TPC} plane, the workspace time and $z$ coordinates (following the detector-coordinate convention defined in \cref{fig:GEOMETRY}) are directly extracted from the collection plane. Additionally, a redundant induction-collection cluster plane-matching selected by the closest time takes into account the angular shift of the induction planes and the geometrical centre of the channels to compute the remaining $y$ coordinate. If this matching is successful, each collection plane cluster can be upgraded to a \textit{3D-cluster} with a workspace $\langle t, y, z\rangle$ vertex. This process is called cluster preselection: for each collection-plane cluster, a best-matching cluster is independently sought in each of the two induction planes, scanning over time-sorted candidates. A candidate induction cluster is accepted only if it satisfies the following selection criteria:
\begin{equation}
\left|t_{\mathrm{col}}-t_{\mathrm{ind}}\right| \leq \Delta t_{\max},\qquad
\frac{\left|N_{\mathrm{ind}}-N_{\mathrm{col}}\right|}{N_{\mathrm{col}}}\leq f_\text{N\!hit},\qquad
\frac{\left|Q_{\mathrm{ind}}-Q_{\mathrm{col}}\right|}{Q_{\mathrm{col}}}\leq f_{Q},
\end{equation}
where \(t_{\mathrm{col}}\) and \(t_{\mathrm{ind}}\) are the times, \(N_{\mathrm{col}}\) and \(N_{\mathrm{ind}}\) the hit multiplicities, and \(Q_{\mathrm{col}}\) and \(Q_{\mathrm{ind}}\) the total charges of the collection- and induction-plane cluster candidates, respectively, and \(\Delta t_{\max}\), \(f_\text{N\!hit}\) and \(f_{Q}\) are the corresponding maximum time-difference, fractional hit-count-difference and fractional charge-difference selection thresholds, with \(\Delta t_{\max} = 10.0~\mu\mathrm{s}\), \(f_\text{N\!hit} = 2.0\), and \(f_{Q} = 0.6\). The hit-multiplicity requirement is deliberately loose: the induction wires or strips are inclined with respect to the collection ones (with a larger pitch in \ac{VD}), and their bipolar signals are more easily split or missed by the hit finder, so the multiplicity of the same energy deposit can differ substantially between planes, particularly for the low-multiplicity clusters near threshold. This criterion therefore only rejects grossly mismatched candidates, while the selection relies primarily on the time and charge requirements. Among candidates passing this selection, the one whose time difference is closest to the target delay (the drift time between planes, which is zero after the signal processing aligns the planes in time) is chosen.

A match in only one of the two induction planes is sufficient to keep the collection cluster as a matched 3-plane object. Matches in the two induction planes provide a redundant and more precise estimate of the $y$ coordinate. If no match is found in either induction plane, the collection cluster is discarded. In the following, we will refer to these \textit{3D-clusters} simply as clusters.

\begin{figure}[ht!]
    \centering
    \includegraphics[width=0.49\linewidth]{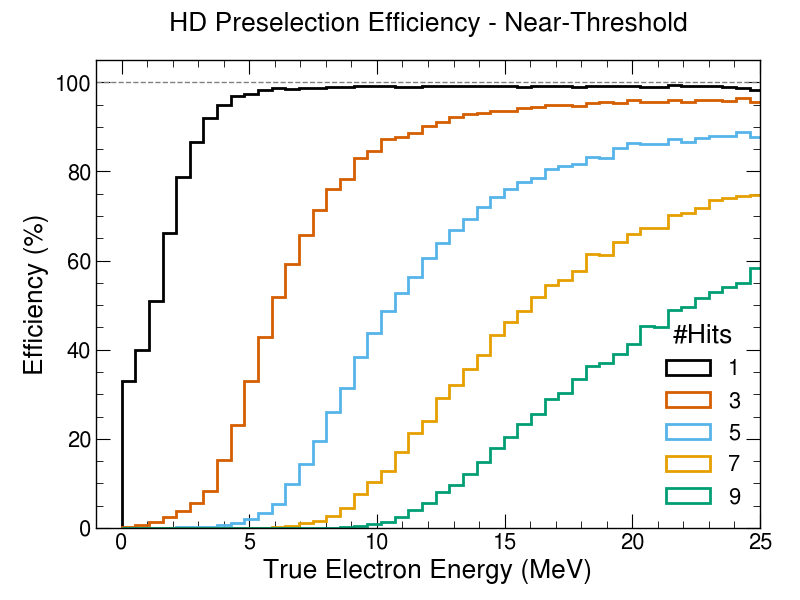}
    \includegraphics[width=0.49\linewidth]{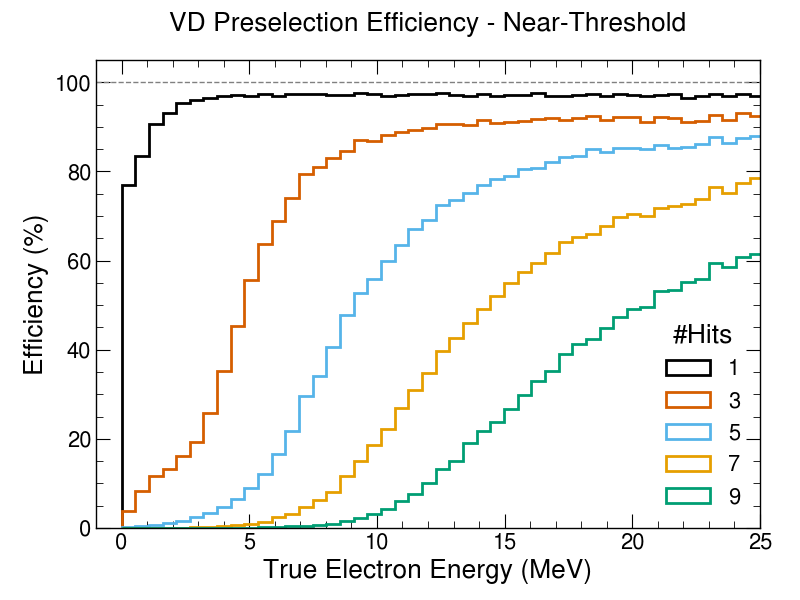}
    \caption{\ac{HD} (Left) and \ac{VD} (Right) detection efficiency for signal clustering parameters of 3 adjacent channels and \SI{12.5}{\micro\second}.\label{fig:DETECTION_EFFICIENCY}}
\end{figure}

\Cref{fig:DETECTION_EFFICIENCY} shows the resulting cluster preselection efficiency distributions as a function of the true electron energy for a multiplicity-threshold scan. Here, the preselection efficiency is defined as the probability of generating at least one reconstructed cluster with multiplicity larger than a specific threshold. Comparing between detector geometries, one notices a slight advantage of the \ac{VD} module caused by a lower threshold of the readout and simpler induction-collection plane matching. The efficiency rises from zero to its plateau over the first few \unit{\mega\electronvolt} of electron kinetic energy: this defines the detection threshold of the reconstruction, about \SI{1}{\mega\electronvolt} of electron energy in \ac{HD} and about \SI{0.5}{\mega\electronvolt} in \ac{VD}. Both lie well below the \SI{4}{\mega\electronvolt} \ac{DUNE} threshold of \cref{sec:intro}, which is a neutrino-energy threshold set by the radiological background rather than by the detector response, so that the reconstruction is fully efficient over the neutrino energies targeted by the analyses.

\begin{figure}[ht!]
    \centering
    \includegraphics[width=0.99\linewidth]{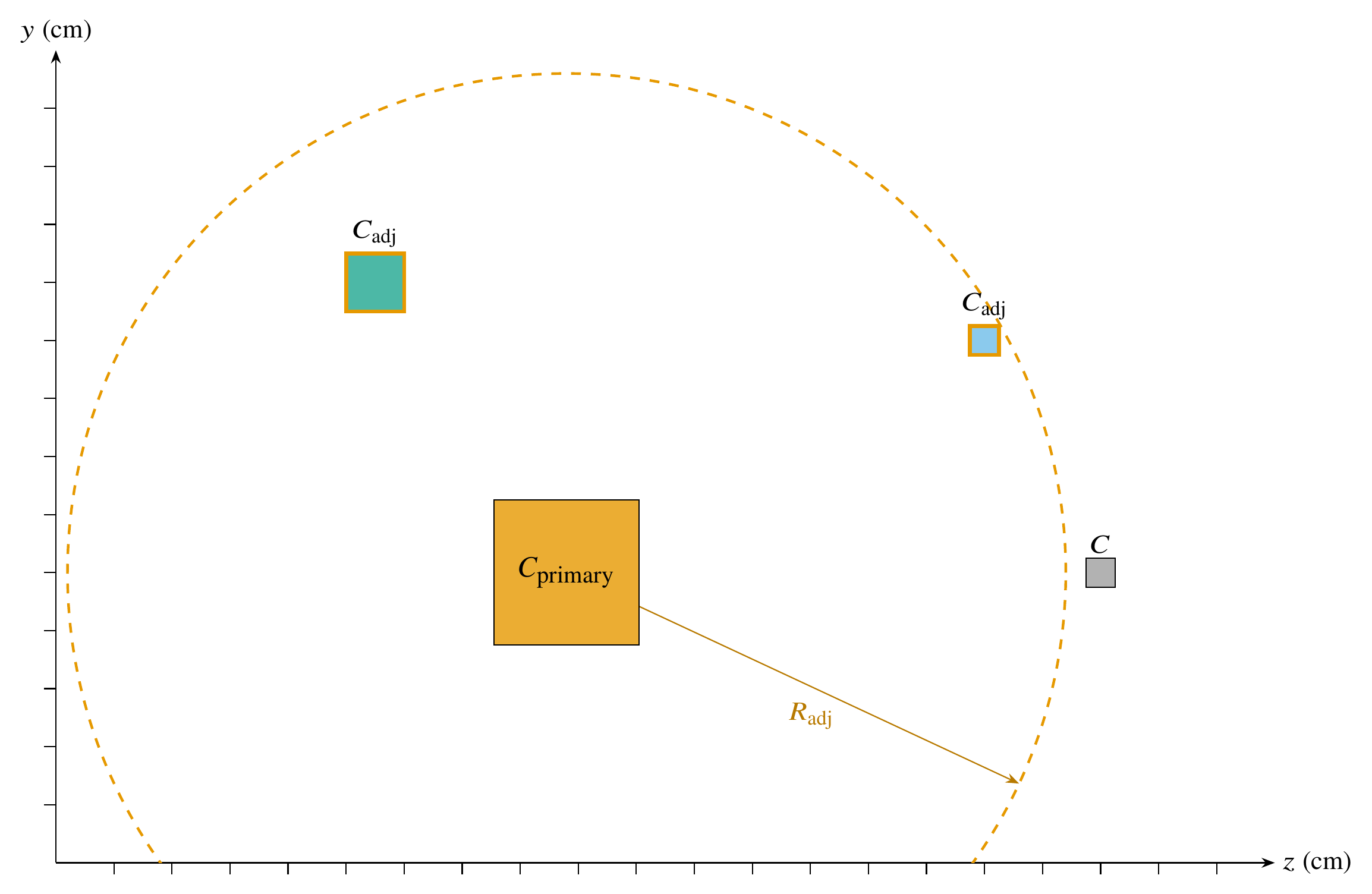}
    \caption{Schematic representation of the adjacent cluster finding algorithm. Clusters are represented by boxes whose size scales with their number of hits. The dashed circle represents the radial distance $R_{\text{adj}}$ used to find adjacent clusters around the primary cluster (not drawn to scale). Once found, these clusters (teal and blue, framed in orange) are grouped with the primary cluster (orange) to form a low-energy event. Clusters outside this radial distance (grey) are further scanned to form their own (or contribute to another) primary cluster.\label{fig:ADJ_CLUSTER_FINDING}}
\end{figure}

Continuing the reconstruction workflow (see \cref{fig:ADJ_CLUSTER_FINDING}), clusters are associated with others based on their relative charges and radial ($\Delta r = \sqrt{\Delta x^{2} + \Delta y^{2} +\Delta z^{2}}$) distance (where $\Delta x$ is computed from the clusters' $\Delta t$ by accounting for the known drift velocity). Clusters are divided into: \emph{primary}, defined with a charge bigger than any other cluster charge up to \SI{1}{\meter} radial distance; and \emph{adjacent}, defined with a charge smaller than that of a primary cluster, closer than \SI{1}{\meter} radial distance.

An adjacent cluster is not uniquely assigned to a single primary cluster. If it lies within \SI{1}{\meter} of more than one primary cluster, it is included in the low-energy event of each, so no ordering-dependent assignment arises when scanning for primary clusters. This distance-based grouping reflects the true spatial separation of the clusters only for energy deposits correlated closely in time (e.g. nuclear de-excitation gammas from a \ac{CC} neutrino interaction in \ac{LAr} following the emission of a main electron). In the case of uncorrelated background events occurring throughout the full detector volume, their distance along the drift coordinate with respect to other clusters cannot be truthfully determined, since their relative timing carries no information about their true relative position along the drift direction. From a reconstruction point of view, this leads to the presence of a constant background in the vicinity of any signal cluster. Background activity occurring at any point along the full drift length is, absent a true time reference, seen by the reconstruction as if it were uniformly spread across the drift coordinate.

In any low-energy neutrino analysis, it becomes important to identify adjacent clusters for any low-energy event, not only to distinguish background activity (e.g. neutron captures) from signal events, but also to identify the different interaction channels of the neutrino interaction (\ac{CC} events produce de-excitation gammas that are not present in \ac{ES} interactions). Consequently, the higher this background activity accumulated along the drift direction in any of the isolated drift volumes of \ac{DUNE}'s \acp{FD}, the harder it becomes to perform particle identification and interaction channel separation.

We define a low-energy event as the combination of a primary cluster together with its adjacent clusters and a list of clustered \ac{PDS} hits (or flashes) that are matching candidates for the drift coordinate reconstruction (see~\cref{sec:FLASH_MATCHING}).

Nothing forbids a single neutrino interaction from producing more than one low-energy event. Rarely, secondary gammas can scatter beyond \SI{1}{\meter} in \ac{LAr}, or a background-induced mismatch in the \ac{TPC} reconstruction could lead to hits appearing in uncorrelated regions of the detector. For this work, secondary low-energy events coming from a single neutrino interaction are identified using truth-level information and ignored, retaining only the most complete reconstructed object for each interaction. This is to ensure that the reconstruction performance is evaluated for the most complete reconstruction object in any interaction.
\subsection{Drift coordinate reconstruction}\label{sec:FLASH_MATCHING}
An additional reconstruction step that requires detailed explanation is the \ac{TPC}-\ac{PDS} matching process. This is the attempt to match the \ac{TPC}'s charge information (cluster) with its corresponding \ac{PDS}-collected light counterpart (flash) to compute the true drift time ($t_\text{drift}$) and its corresponding drift coordinate. Note that this step is not strictly required for the energy reconstruction, as the drift coordinate and its corresponding attenuation correction can be applied statistically to obtain a good average result. However, the matching is essential for reconstructing the signal position within the detector, which directly impacts background suppression via fiducialisation. This is particularly important for low-energy solar neutrino analyses, where the neutrino interaction rate is low, and the high-energy tails of the background spectra can leak into the signal's region of interest. The matching is also important for supernova neutrino analyses, where the time structure of the neutrino burst provides valuable information about the supernova dynamics.

\begin{figure}[ht]
    \centering
    \includegraphics[width=0.99\linewidth]{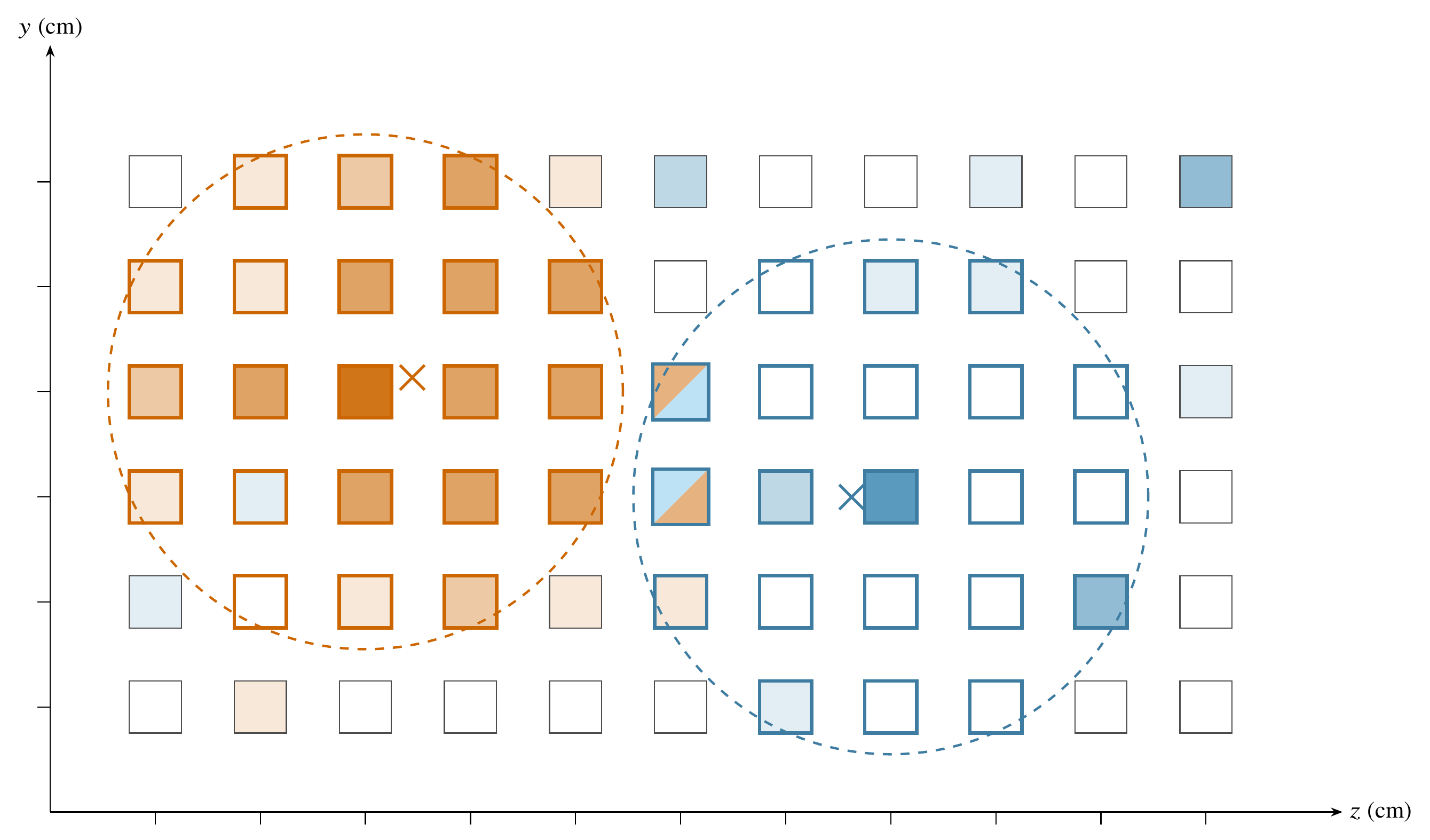}
    \caption[width=1\linewidth]{Scheme of the flash identification process. Optical channels are represented as squares, the darkness of their filling representing the number of \acp{PE} detected in each. The colour represents the origin of the detected charge: signal (orange) and background (blue); split-colour channels contain both. The dashed circles, centred on the brightest ophit of each flash, and the thick frames show the grouped ophits forming each flash. Only the spatial grouping is shown; the ophits must also fall within a time window around the brightest ophit. For each flash, a vertex $\langle t, y, z\rangle$ is formed from the average of each channel's coordinates, weighted by its number of \acp{PE} (represented with a cross).\label{fig:FLASH_FINDING}}
\end{figure}

The flash is formed from a collection of \ac{PDS} optical hits (or \textit{ophits}) by following a PDS-specific clustering algorithm (see \cref{fig:FLASH_FINDING}). This differs from the one for the \ac{TPC} in that an ophit is added to a flash if it satisfies both a time-coincidence and radial requirements. The candidate flash is formed by grouping ophits within a fixed time window before and after a primary ophit, and a fixed spatial radius around it. The primary ophit is defined as the ophit with the largest number of \acp{PE} in the group, and every contributing ophit must individually exceed a minimum \ac{PE} threshold. In the algorithm's default configuration, this corresponds to the interval from \SI{-0.16}{\micro\second} (\SI{-1}{\micro\second}) to \SI{0.32}{\micro\second} (\SI{1.6}{\micro\second}) around the primary \ac{HD} (\ac{VD}) ophit's time, and a \SI{3}{\meter} (\SI{6}{\meter}) spatial radius. Once a flash is formed, a flash \emph{vertex} is computed from the \ac{PE}-weighted average position of the \ac{PDS} signals. For any given \ac{TPC} cluster, the matching is performed by evaluating the distance between the \ac{TPC} and the \ac{PDS} vertices, as well as the time difference between the \ac{TPC} cluster and the \ac{PDS} flash. For any given \ac{TPC} cluster, the matching strategy follows these steps:

\begin{enumerate}
    \item\textbf{Time Difference Calculation}: Calculate the time difference between the \ac{TPC} cluster and the \ac{PDS} flash. This must be smaller than the maximum drift time of the electrons in the \ac{LAr} drift volume and is explicitly required to be non-negative.
    \item\textbf{Distance Calculation}: Compute the 2D distance, in the $y$-$z$ plane, between the \ac{TPC} cluster vertex and the projections of all \ac{PDS} flash positions onto the \ac{PDS} plane. In \ac{VD}, flashes on the membrane walls are also used: the cluster vertex is projected onto the membrane plane, and the distance along the drift direction, computed from the time difference, replaces the projected coordinate perpendicular to it. A \ac{PDS} flash is considered adjacent to a \ac{TPC} cluster if their combined projected distances over the selection radii are smaller than 1.
    \begin{equation}
    \dfrac{(\text{TPC}_y - \text{PDS}_y)^2}{\Delta y^2} + \dfrac{(\text{TPC}_z - \text{PDS}_z)^2}{\Delta z^2} < 1\,
    \end{equation}
    where \( y \) and \( z \) are the coordinates of the \ac{PDS} plane and the $\Delta y$ and $\Delta z$ parameters are the optimised matching distances in the two projected coordinates, respectively.
    \item\textbf{Candidate Selection}: The algorithm considers the following selection to prevent the matching of background clusters:
    \begin{itemize}
        \item A minimum number of hits in the \ac{PDS} flash (3 in \ac{HD}, 6 in \ac{VD}). Intended to avoid matches to single-ophit flash (more likely to originate from background) or accidental coincidence of ophits.
        \item A maximum and minimum total \acp{PE} for any given flash as a function of cluster charge and candidate drift time. These have been parametrised with simulation data of a pure neutrino signal to ensure a \num{99}~\% acceptance and improve background rejection.
    \end{itemize}
\item\textbf{Candidate Matching}: A light-map-based parametrisation has been implemented by evaluating the median number of \acp{PE} in the flash as a function of the cluster's charge and predicted drift distance. Hence, the algorithm picks out the flash candidate that minimises the following quantity:

\begin{equation}
    \chi = \frac{\text{abs}(\text{PE}_\text{flash} - \text{PE}_\text{expected})}{\text{PE}_\text{flash}^\alpha}\,,
\end{equation}

where \( \text{PE}_\text{flash} \) is the number of \acp{PE} in the flash, \( \text{PE}_\text{expected} \) is the expected number of \acp{PE} from the light-map parametrisation, and \( \alpha \) is a tunable parameter (by default set to 2) that controls the weight of the flash \ac{PE} count in the matching.
\item\textbf{Exception Handling}: If no adjacent \ac{PDS} flash is found within the matching criteria, the \ac{TPC} cluster is considered unmatched, and the corresponding drift coordinate is set to half of the maximum drift distance. This assignment is a choice made for this paper, so that the resolution loss of unmatched clusters is included in the reported metrics, rather than a general feature of the reconstruction: in a physics analysis, unmatched clusters can instead be rejected, as is done in the solar neutrino analysis, avoiding any impact on the estimated rate of random coincidences.
\end{enumerate}

\begin{figure}[ht!]
    \centering
    \includegraphics[width=.49\linewidth]{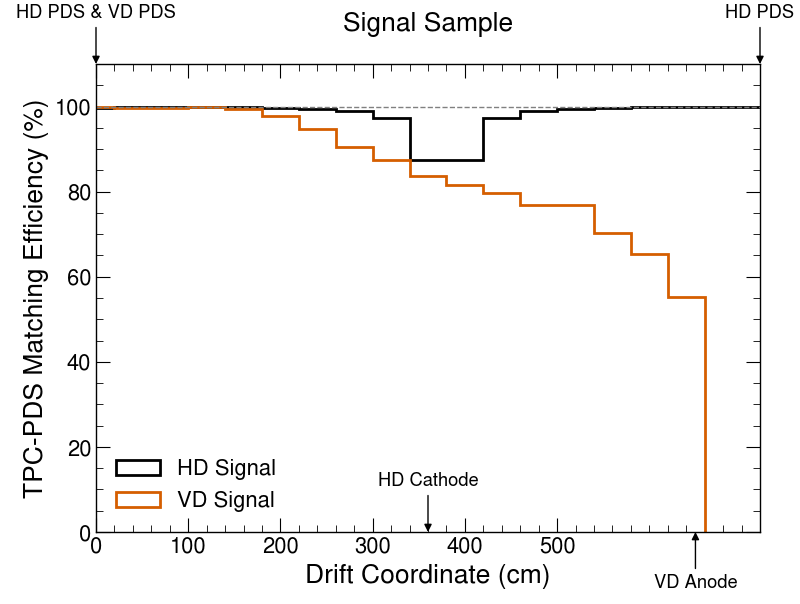}
    \includegraphics[width=.49\linewidth]{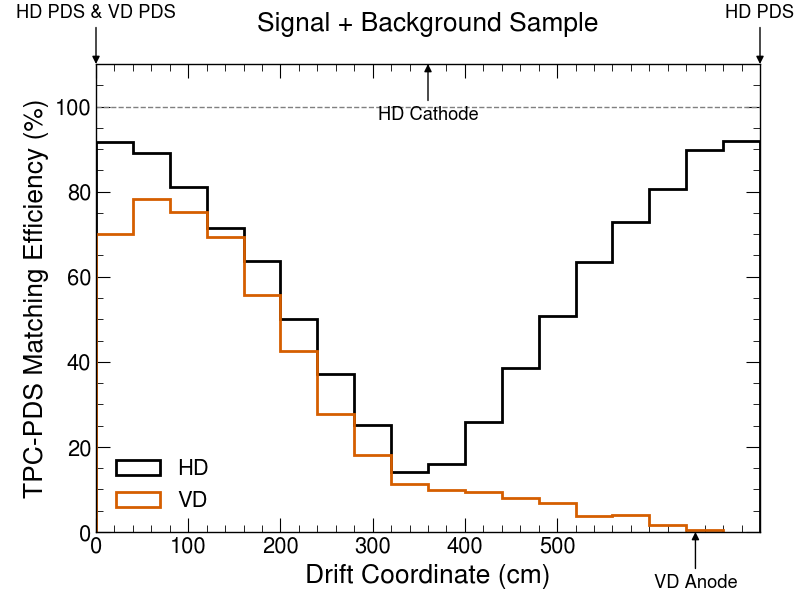}
    \caption[width=1\linewidth]{Flash-matching efficiencies as a function of distance to the \ac{PDS} plane for \num{10}-\unit{\mega\electronvolt} neutrinos, calculated from Signal (Left) and Signal $+$ Background (Right) samples.\label{fig:FLASH_MATCHING}}
\end{figure}

Following these steps, we are able to match the correct \ac{PDS} flash to a high fraction of primary \ac{TPC} clusters. \Cref{fig:FLASH_MATCHING} shows the flash-matching efficiency as a function of drift coordinate for both detector modules, evaluated on two separate simulated samples: a \textit{Signal} sample containing only the neutrino interaction activity, and a \textit{Signal~$+$~Background} sample in which the same signal is overlaid with the full radiological background model described in~\cref{sec:LOW_ENERGY_NEUTRINOS}. For \ac{HD}, whose workspace geometry (\cref{fig:GEOMETRY}) instruments only a single \ac{APA} with no neighbouring \ac{APA} modelled beyond either \ac{CPA}, the full \ac{APA}-\ac{CPA}-\ac{APA} range in \cref{fig:FLASH_MATCHING} combines half of the \textit{CentralAPA} and the \textit{LateralAPA} (mirrored about its drift coordinate) samples, the latter also including the side-entering external background on the \ac{APA}. \ac{VD}'s single drift cell, in contrast, is already fully spanned by one workspace sample. The evaluated efficiency is defined as the fraction of signal \ac{TPC} events matched to a \ac{PDS} flash with signal purity bigger than zero. Elaborating on this definition, we distinguish four cases:

\begin{itemize}
    \item\textbf{No Match}. \ac{TPC} clusters for which no \ac{PDS} flash passed the previously described matching process. 
    \item\textbf{Background}. \ac{TPC} clusters matched to \ac{PDS} flashes without any traceable signal activity contributing to their \ac{XA} signal.
    \item\textbf{Low-Purity}. \ac{TPC} clusters matched to \ac{PDS} flashes with traceable signal contribution that only accounts for up to 50\% of the \ac{XA} signal.
    \item\textbf{High-Purity}. \ac{TPC} clusters matched to \ac{PDS} flashes with traceable signal contribution that accounts for more than 50\% of the flashes' \ac{XA} signals. These matches are dominated by true signal light and provide the intrinsic resolution that can be achieved from this reconstruction process.
\end{itemize}

The reconstructed drift coordinate is computed from the time difference between the \ac{TPC} cluster and the matched \ac{PDS} flash, multiplied by the known electron drift velocity. The reconstructed drift coordinate is unbiased for high-purity matches, while low-purity matches are biased due to the presence of background light in the flash. For background matches, the difference in time between the true interaction time and the matched flash follows a flat distribution, as there exists no time correlation with the signal. Hence, the reconstructed drift coordinate is uniformly distributed along the full drift range, producing a bias in the reconstructed position and charge correction. And for unmatched clusters, as there is no handle to the truth interaction time, the reconstructed drift coordinate is set to half of the maximum drift distance and the charge is corrected accordingly. The matching performance is summarised in \cref{tab:MATCHING_COMPARISON}, which shows the fraction of the sample for each type of flash-matching case.

\begin{table}[ht!]
    \centering
    \begin{tabular}{lcccc}
\toprule
Configuration & \multicolumn{4}{c}{TPC-PDS Matching Fraction (\%)} \\
 & High-Purity & Low-Purity & Background & No-Match \\
\midrule
HD & 64.8 ± 0.2 & 0.80 ± 0.02 & 33.7 ± 0.1 & 0.65 ± 0.02 \\
VD & 5.43 ± 0.05 & 29.2 ± 0.1 & 62.2 ± 0.2 & 3.20 ± 0.04 \\
\bottomrule
\end{tabular}

    \caption[width=1\linewidth]{TPC-PDS matching comparison between geometries for the \qtyrange{4}{30}{\mega\electronvolt} neutrino sample, showing the sample fraction for each type of flash-matching case.\label{tab:MATCHING_COMPARISON}}
\end{table}

We can see that the \ac{HD} geometry has a better overall performance than the \ac{VD} geometry, which is expected due to the larger drift volume of the latter. Although the underlying background rate is comparable between the two geometries, \ac{VD}'s longer drift time means more background activity accumulates within the matching time window for any given cluster, which increases the probability of mismatching to the \ac{PDS} flashes and results in a lower overall matching efficiency.
\subsection{3D vertex resolution}
Having fully reconstructed all coordinates of the low-energy events, the vertex resolution is derived from the error distribution $\delta\alpha = \alpha^\text{reco} - \alpha^\text{true}$ between the true and reconstructed vertex positions, where $\alpha$ denotes any of the $x$, $y$, $z$ coordinates. The peak of each distribution is described with a double-Gaussian model, fitted to the individual errors within \SI{\pm 5}{\centi\meter} with an unbinned likelihood: a narrower \textit{core} component, capturing the resolution peak (about 20\% of the fitted events), and a broader \textit{tail} component (about \SI{1.6}{\centi\meter} wide), capturing the degraded-but-successfully-matched reconstructions around it. The fit is unbinned because the core is narrower than the \SI{0.5}{\centi\meter} bins of the figures, so that a binned fit cannot constrain its width for samples of a few thousand events; for such samples the uncertainty on the core width is taken from bootstrap resamplings. An additional low-rate \textit{background} component is also present, which is not captured by the double-Gaussian model and corresponds to events that present some sort of failure in the reconstruction process.

The $x$ coordinate requires a special treatment, as the reconstruction is more sensitive to background contamination, due to the aforementioned \ac{TPC}-\ac{PDS} matching process. The selected sample for the fit corresponds to the high-purity matching scenario defined above.

\begin{figure}[ht!]
    \centering
    \includegraphics[width=.49\linewidth]{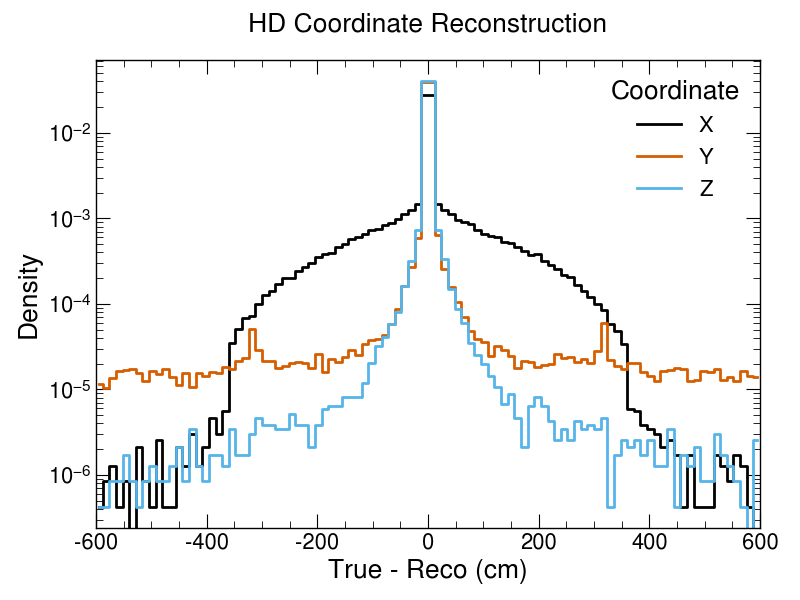}
    \includegraphics[width=.49\linewidth]{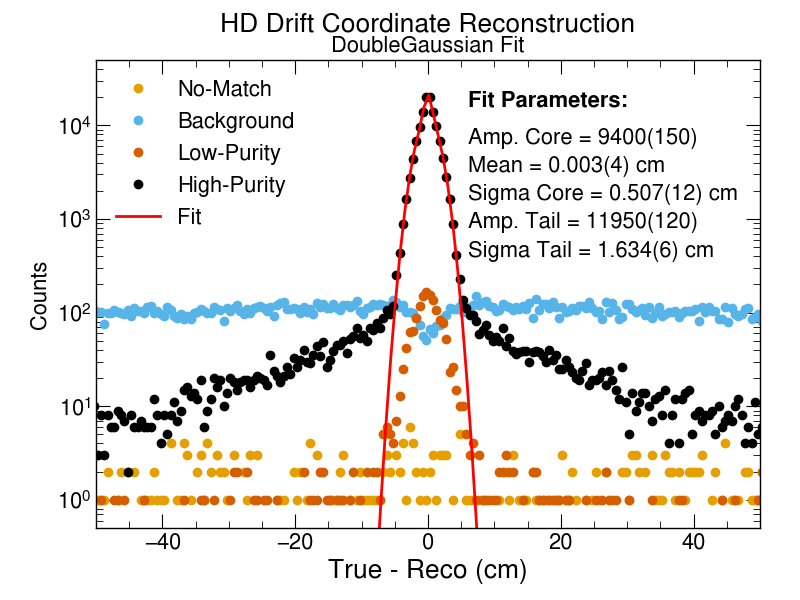}
    \caption{(Left) Coordinate error distribution for \qtyrange{4}{30}{\mega\electronvolt} neutrinos. (Right) Details of the $x$ coordinate error distribution divided into the \ac{TPC}-\ac{PDS} matching scenarios, together with the double-Gaussian fit (core and tail components) used to characterise the high-purity peak. For the x-coordinate resolution, only the narrower core component of this fit is used. \label{fig:VERTEX_RESOLUTION}}
\end{figure}

\begin{figure}[ht!]
    \centering
    \includegraphics[width=.49\linewidth]{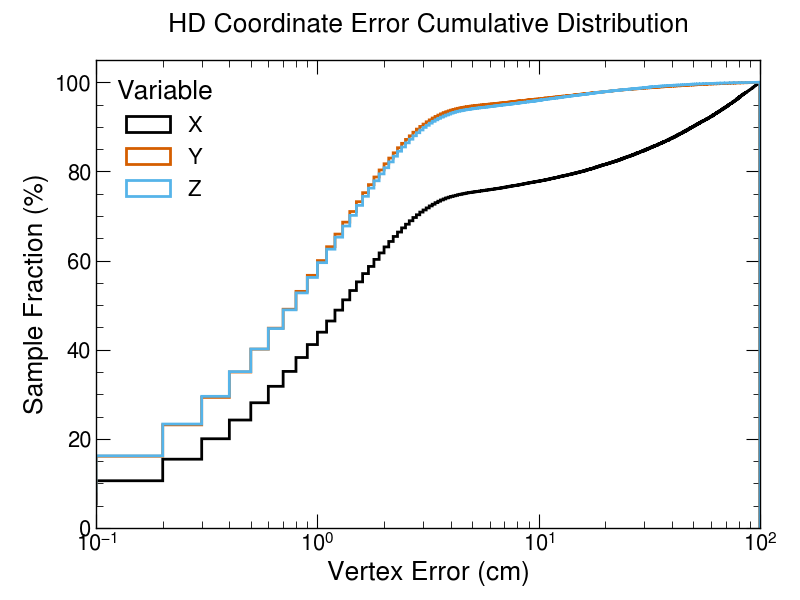}
    \includegraphics[width=.49\linewidth]{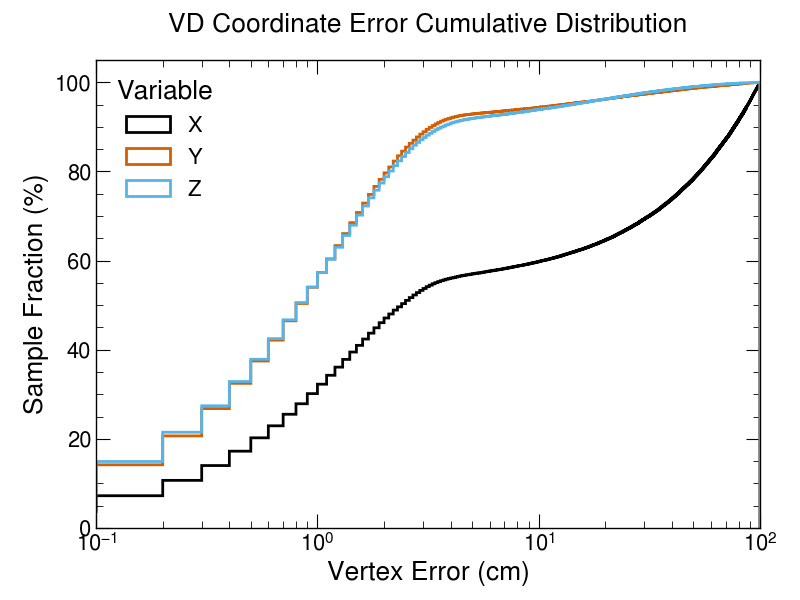}
    \caption[width=1\linewidth]{\ac{HD} (Left) and \ac{VD} (Right) cumulative distributions of the errors in the reconstructed vertex position from calibrated signal clusters from \qtyrange{4}{30}{\mega\electronvolt} neutrinos. Showing reconstructed coordinates $x$, $y$ and $z$.\label{fig:SIGNAL_VERTEX_ERROR}}
\end{figure}

As an example, the \ac{HD} cluster data is represented in \cref{fig:VERTEX_RESOLUTION} (Left) showing the error distributions on a logarithmic scale, together with the zoomed-in double-Gaussian fit of the $x$ coordinate across the different flash-matching samples (Right). The same double-Gaussian fit is applied to the $y$ and $z$ coordinates without flash-matching sample distinction; in all cases, only the standard deviation of the narrower core component is reported as the resolution in \cref{tab:VERTEX_RESOLUTION_COMPARISON}. We define the resolution as the standard deviation of the core component, centred around zero. The tail component's larger width reflects the same broadening of the reconstruction seen beyond a few centimetres from the true vertex, discussed further alongside \cref{fig:SIGNAL_VERTEX_ERROR}.

\begin{table}[ht!]
    \centering
    \begin{tabular}{lcccccc}
\toprule
Configuration & \multicolumn{3}{c}{Core $\sigma$} & \multicolumn{3}{c}{Tail $\sigma$} \\
 & X (cm) & Y (cm) & Z (cm) & X (cm) & Y (cm) & Z (cm) \\
\midrule
HD & 0.507(12) & 0.560(12) & 0.529(12) & 1.634(6) & 1.658(7) & 1.651(6) \\
VD & 0.53(4) & 0.52(6) & 0.66(4) & 1.55(2) & 1.56(2) & 1.70(3) \\
\bottomrule
\end{tabular}

    \caption[width=1\linewidth]{Vertex resolution comparison between geometries for the \qtyrange{4}{30}{\mega\electronvolt} neutrino sample. Resolution is measured as the standard deviation of the core component of the double-Gaussian fit of the error distribution; the width of its broader tail component is given alongside.\label{tab:VERTEX_RESOLUTION_COMPARISON}}
\end{table}

From this computation, we obtain a vertex resolution that is of comparable magnitude across all coordinates and geometries (\SIrange{5}{7}{\milli\meter}; the \ac{VD} values carry statistical uncertainties of up to \SI{0.6}{\milli\meter} from the smaller high-purity sample). Repeating the fit for fixed true neutrino energies shows that the resolution grows with energy, from \SI{0.3}{\centi\meter} at \SI{6}{\mega\electronvolt} to \SI{0.6}{\centi\meter} at \SI{10}{\mega\electronvolt} and \SI{1.5}{\centi\meter} at \SI{20}{\mega\electronvolt}, following the electron track length, so that the narrow core of the full sample is carried by the lower-energy events. Notice that the resolution computed in this manner is representative of the full sample if the reconstructed values are normally distributed around the truth. This is not the case for vertex reconstruction algorithms in a \ac{LArTPC}, where failures in the \ac{TPC} induction-collection plane or in the flash-matching algorithms can result in arbitrary values. To have a better understanding of the reconstruction potential, we can compute the cumulative distributions of the errors in the reconstructed vertex position (\cref{fig:SIGNAL_VERTEX_ERROR}). These distributions can be read as the fraction of the sample that is reconstructed within a certain tolerance.

We see how, for both detectors, the distributions change in trend above \SI{3}{\centi\meter}. Instead of the core distribution's fall-off continuing, a broader, shallower component takes over and dominates the tail. This coincides with the average track size of electrons in the energy range considered. Using this trend change as a reference point, we read that 90\% (88\%) and 71\% (54\%) of the \ac{HD} (\ac{VD}) events are correctly reconstructed within \SI{3}{\centi\meter} of the true $y$/$z$ and $x$ coordinates, respectively. The fact that this trend change appears for all coordinates and both detectors suggests a common underlying cause rather than a geometry-specific detector resolution artifact.

\subsection{3D vertex reconstruction efficiency}

Further analysing the previously defined vertex reconstruction, one notices that the most affected is the drift coordinate. To formally characterise this, one can define the \emph{reconstruction efficiency} as a simple 1D metric: the fraction of events with a reconstructed vertex position that lie within 3 resolution widths of the true interaction vertex of the neutrino, where the width is the core standard deviation of the fit of \cref{fig:VERTEX_RESOLUTION} repeated at the same true neutrino energy (\SI{0.6}{\centi\meter} at \SI{10}{\mega\electronvolt}). As a figure of merit, \cref{tab:VERTEX_RECONSTRUCTION_COMPARISON} shows the reconstruction efficiencies for \SI{10}{\mega\electronvolt} neutrinos, computed over the full simulated sample by averaging over the spatial bins. 

\begin{table}[ht!]
    \centering
    \begin{tabular}{lccc}
\toprule
Configuration & \multicolumn{3}{c}{Vertex Reconstruction Efficiency} \\
 & X (\%) & Y (\%) & Z (\%) \\
\midrule
HD & 53.7 ± 0.6 & 93.1 ± 0.8 & 94.2 ± 0.8 \\
VD & 27.3 ± 0.4 & 86.8 ± 0.8 & 91.8 ± 0.8 \\
\bottomrule
\end{tabular}

    \caption{Comparison of the vertex reconstruction efficiency for \SI{10}{\mega\electronvolt} neutrinos. Percentage of sample found within 3 resolution widths.\label{tab:VERTEX_RECONSTRUCTION_COMPARISON}}
\end{table}

\begin{figure}[ht!]
    \centering
    \includegraphics[width=.49\linewidth]{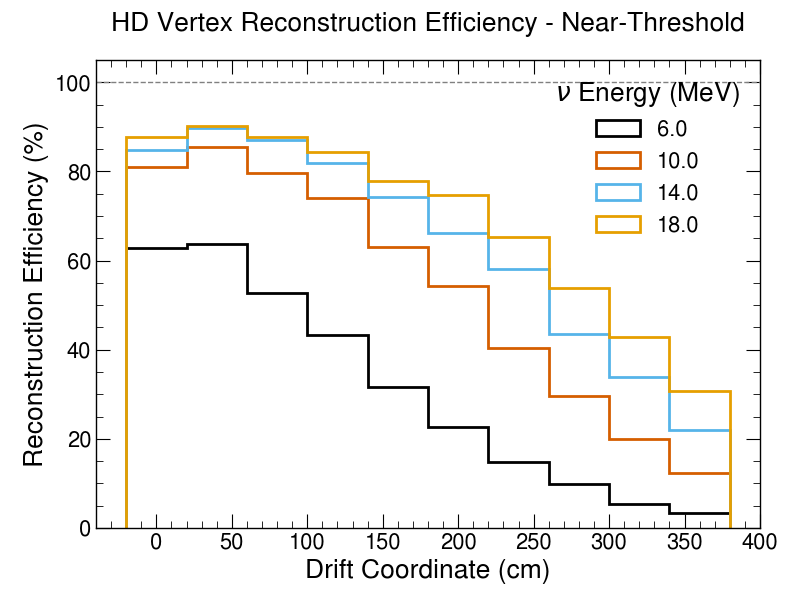}
    \includegraphics[width=.49\linewidth]{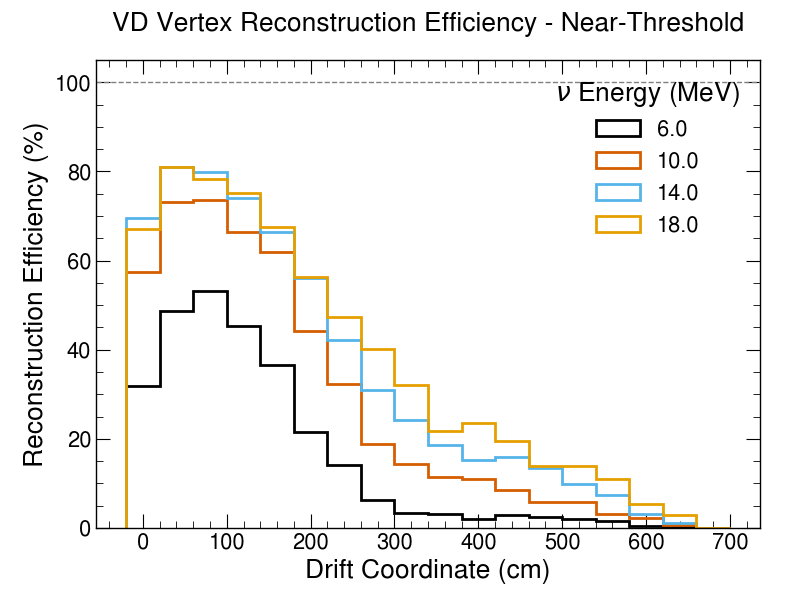}
    \caption[width=1\linewidth]{\ac{HD} (Left) and \ac{VD} (Right) vertex reconstruction efficiency distributions.\label{fig:SIGNAL_VERTEX_RECONSTRUCTION}}
\end{figure}

Expanding this metric into a more general form, the \emph{3D reconstruction efficiency} requires the vertex to be reconstructed within a tolerance $r_n$ of the true vertex position, where $r_n$ is defined as a function of the true neutrino energy and the true drift distance. The efficiency is then computed as

\begin{equation}
\epsilon = \frac{N_{\text{reco}}\left(|r - r_{\text{true}}| < r_{n}\right)}{N_{\text{total}}}
\end{equation}

\noindent where \(N_{\text{reco}}\) is the number of reconstructed events within the tolerance $r_n$, $|r - r_{\text{true}}|=\sqrt{{\delta_x}^2+{\delta_y}^2+{\delta_z}^2}$ is the 3D distance to the true interaction vertex, and \(N_{\text{total}}\) is the total number of reconstructed events. Both \(N_{\text{reco}}\) and \(N_{\text{total}}\) are evaluated for the same true energy and within the same true-drift-distance bin. The tolerance ($r_n$) is defined as $n$ times the radial resolution of the high-purity-matched sample ($r_\text{hp}$, see~\cref{sec:FLASH_MATCHING}), taken as the empirical \SI{68.27}{\percent} quantile of its 3D radial error distribution,

\begin{equation}
r_{n} = n\cdot\mathrm{quantile}\!\left(r_{\text{hp}},\, \mathrm{erf}(1/\sqrt{2})\right)\,,
\end{equation}

\noindent with $n=3$ used throughout this section, consistent with the 3 resolution widths used above. The scale is taken from the actual, non-Gaussian radial error distribution rather than from an assumed one, but is anchored on its core: a high-coverage quantile would instead fall in the sparsely populated tail of drift-time mis-assignments and fluctuate strongly between energies. As a result, $r_3$ grows smoothly with energy, from about \SI{1.7}{\centi\meter} at \SI{6}{\mega\electronvolt} to about \SI{13}{\centi\meter} at \SI{30}{\mega\electronvolt} for both \ac{HD} and \ac{VD}. \Cref{fig:SIGNAL_VERTEX_RECONSTRUCTION} shows the vertex reconstruction efficiency for several fixed true neutrino energies, binned as a function of the true drift distance. The strongest efficiency dependence is the distance to the \ac{PDS} plane (following the convention already established for \cref{sec:FLASH_MATCHING}).

In order to reduce the impact of background events originating from the detector materials and the surrounding environment, a fiducial volume is typically selected for the reconstructed neutrino events in low-energy analyses. This is based on the reconstructed position of the primary \ac{TPC} cluster associated with the neutrino interaction. The fiducial volume is defined as a region within the detector that is at least a given distance away from any external detector boundary. This distance can be chosen in any analysis to optimise the signal-to-background ratio. To quantify how the use of a fiducial volume affects the quality of reconstruction, we define a \emph{fiducial efficiency} as the fraction of the neutrino signal events with both true and reconstructed vertex position that lies within the fiducial volume, relative to the total number of simulated signal events within that volume. As a reference, we evaluate this fiducial efficiency within a \SI{100}{\centi\meter} fiducial cut for the \SI{10}{\mega\electronvolt} neutrino sample. Results are shown in \cref{tab:FIDUCIALIZATION_COMPARISON_10MEV} together with the evaluation of the efficiency for the cases where the cut was applied separately for individual coordinates.

\begin{table}[ht!]
    \centering
    \begin{tabular}{lcccc}
\toprule
Configuration & \multicolumn{4}{c}{Fiducial Reconstruction Efficiency} \\
 & X (\%) & Y (\%) & Z (\%) & Combined XYZ (\%) \\
\midrule
HD & $85.1^{+0.3}_{-0.4}$ & $99.66^{+0.05}_{-0.06}$ & $100.00^{+0.00}_{-0.01}$ & $87.2^{+0.4}_{-0.4}$ \\
VD & $94.3^{+0.2}_{-0.2}$ & $98.7^{+0.1}_{-0.1}$ & $99.39^{+0.07}_{-0.08}$ & $97.0^{+0.2}_{-0.2}$ \\
\bottomrule
\end{tabular}

    \caption[width=1\linewidth]{Average vertex reconstruction efficiency within a \SI{100}{\centi\meter}-cut fiducial volume for \SI{10}{\mega\electronvolt} neutrinos. For the $x$-coordinate the distance is taken from the boundary furthest from the \ac{PDS} plane, that is, the \ac{CPA} in \ac{HD} and the \ac{CRP} in \ac{VD}.\label{tab:FIDUCIALIZATION_COMPARISON_10MEV}}
\end{table}

Reconstructed events remain almost fully contained with respect to the $y$ and $z$ coordinate cuts (efficiency of \SI{98}{\percent}-\SI{100}{\percent} in both detector configurations). The cut along the $x$ coordinate is measured from the boundary furthest from the \ac{PDS} plane and is yielding lower efficiency in both cases, when applied on the coordinate only and when combined.

The dominant driver is degraded flash-matching (\cref{sec:FLASH_MATCHING}), where background matches have $x$ reconstructed uniformly over the full drift range. This gives a $\sim$~1/4 (\SI{100}{\centi\meter}/\SI{360}{\centi\meter} fiducial cut in \ac{HD}) or $\sim$~1/6 (\SI{100}{\centi\meter}/\SI{650}{\centi\meter} fiducial cut in \ac{VD}) chance of landing in the boundary buffer. The background optical hits in \textit{Low-Purity} matches broaden the resolution in $x$ with a limited effect on the possible shift in the reconstructed drift position (they can only be associated with the same flash as the signal hits if they are within a specific time window given by the reconstruction algorithm).

By construction, this metric also credits clusters that land inside the fiducial volume by chance: unmatched clusters default to the drift-volume centre, and uniformly distributed background matches typically fall within the fiducial volume. Requiring a matched flash with non-zero signal purity isolates clusters with genuinely reconstructed drift: \ac{HD}'s $x$ (3D) efficiency drops from \SI{85}{\percent} (\SI{87}{\percent}) to \SI{72}{\percent} (\SI{77}{\percent}), while \ac{VD}'s falls sharply from \SI{94}{\percent} (\SI{97}{\percent}) to \SI{34}{\percent} (\SI{34}{\percent}). Removing accidental matches reveals the module asymmetry (computed by taking the ratio of the two efficiencies): \SI{84}{\percent} of \ac{HD}'s sample remains contained versus only \SI{36}{\percent} in \ac{VD}, reflecting their differing matching profiles (\cref{fig:FLASH_MATCHING}). To characterise this, we define a complementary metric, the \emph{in-migration fraction}, as

\begin{equation}
f_\text{in} = \frac{N(\text{true outside FV},\ \text{reco inside FV})}{N(\text{reco inside FV})}\,,
\end{equation}

\noindent which measures the fraction of reconstructed events misreconstructed into the fiducial volume. \Cref{tab:FIDUCIALIZATION_INMIGRATION_10MEV} shows in-migration fractions for individual coordinate cuts and the combined 3D case. In both modules, in-migration is dominated by the drift coordinate: $y$ and $z$ stay at or below about \SI{1}{\percent}, while $x$ reaches \SI{15.3}{\percent} (\ac{HD}) and \SI{14.0}{\percent} (\ac{VD}), setting the combined 3D values at \SI{14.0}{\percent} and \SI{15.5}{\percent}. Thus, \SI{14}{\percent}-\SI{16}{\percent} of reconstructed fiducial events originate outside the fiducial volume, almost entirely due to misreconstructed drift. The comparison favours \ac{HD}, as its excluded volume represents a larger fraction of the total (\SI{28}{\percent} vs. \SI{15}{\percent} in \ac{VD}: since the in-migration is dominated by the drift coordinate, this is the \SI{100}{\centi\meter} buffer over the \SI{360}{\centi\meter} and \SI{650}{\centi\meter} drift lengths, i.e. the exact values of the $\sim$~1/4 and $\sim$~1/6 fractions quoted above). Since the excluded region concentrates detector and environmental activity, this quantity fundamentally limits the background rejection achievable through fiducialisation alone.

\begin{table}[ht!]
    \centering
    \begin{tabular}{lcccc}
\toprule
Configuration & \multicolumn{4}{c}{In-Migration Fraction} \\
 & X (\%) & Y (\%) & Z (\%) & Combined XYZ (\%) \\
\midrule
HD & 15.3 ± 0.3 & 0.29 ± 0.05 & 0.09 ± 0.03 & 14.0 ± 0.4 \\
VD & 14.0 ± 0.3 & 1.10 ± 0.09 & 0.04 ± 0.02 & 15.5 ± 0.3 \\
\bottomrule
\end{tabular}

    \caption[width=1\linewidth]{Fraction of the reconstructed fiducial sample whose true vertex lies outside the fiducial volume, for a \SI{100}{\centi\meter}-cut fiducial volume and \SI{10}{\mega\electronvolt} neutrinos.\label{tab:FIDUCIALIZATION_INMIGRATION_10MEV}}
\end{table}

\section{Low-energy event reconstruction with Pandora}\label{sec:PANDORA}
Pandora is a software framework that is used to develop reconstruction routines that are subsequently tuned, for a variety of collider and neutrino detectors \cite{marshall2013pandoraparticleflowalgorithm}, but mainly at the \unit{\giga\electronvolt} scale. Due to new challenges in reaching the \unit{\mega\electronvolt} scale, a bespoke Pandora reconstruction routine is necessary. One such challenge, the abundance of radiological background, makes it necessary to develop a method to tag and remove unrelated energy deposits.

Pandora seamlessly incorporates a mixture of hand-engineered algorithms that use pattern recognition and machine-learning approaches, whilst making use of detector physics information. Three bespoke algorithms have been made for low energies due to unique challenges at the \unit{\mega\electronvolt} scale. Key elements include a \ac{CNN} for signal/background rejection and vertex finding, and a \ac{BDT} for cluster merging in 2D coordinates. Unlike the near-threshold reconstruction of \cref{sec:VERY_LOW_ENERGY}, the current low-energy Pandora routine uses \ac{TPC} information only and takes the interaction time $t_0$, and with it the drift coordinate, from the simulation truth: all Pandora results of this paper, including the vertex resolution and efficiency and the energy resolution of \cref{sec:ENERGY_CALIBRATION}, therefore assume a perfectly known $t_0$, and are upper bounds on the performance achievable once the charge--light matching is included. This multi-algorithm approach enables a piece-wise construction of event structure, with each algorithm incremental, targeting a specific topology or physical process. As an example, reconstructing disconnected energy depositions is critical for supernova neutrino interactions, whose energy region of interest extends beyond the \SI{30.5}{\mega\electronvolt} critical energy for shower development in argon; this motivated the development of a \ac{BDT} for merging correlated clusters in 2D.

\subsection{Low-energy Pandora reconstruction for DUNE FD}
For each readout plane, a vector $(x, c, q)$ denotes each hit, where $x$ represents the drift distance, which uses truth information to find the true time of deposition rather than reconstruction, $c$ the readout channel width and $q$ a scalar quantity related to the amount of charge deposited on the readout. These hits form fine-grained images in 2D. \cref{fig:EVENT} shows a simulated \SI{17.8}{\mega\electronvolt} neutrino interaction in a single 2D readout (U view, induction plane), including charge deposition related to radiological background. 

The typical Pandora workflow includes 2D cluster merging and splitting, vertex finding and matching of clusters across induction and collection readout planes to construct 3D clusters and their associated 3D hits, concluding with a particle hierarchy, and track and shower characterisation. The vertex becomes a key anchor in reconstruction as cluster matching has reduced thresholds in the vicinity of a vertex, allowing Pandora to reconstruct neutrino interactions that reach lower energies. Analysis uses Pandora's output particles and reconstructed object associations to perform particle identification and provides particle kinematics.

This low-energy Pandora routine was developed and tuned using the workspace geometries described in \cref{sec:DETECTOR_RESPONSE}, with simulated charged-current neutrino interactions with energies \qtyrange{4}{70}{\mega\electronvolt}.  Event topologies have a strong relation to energy scale, and as Pandora's adaptable workflow can be optimised to reconstruct specific interaction features, it is particularly crucial near the critical energy where electron depositions transition between tracks and fully developed showers at \SI{30.5}{\mega\electronvolt}. Low-energy neutrino interactions at \qtyrange{4}{70}{\mega\electronvolt} scale are short electron tracks followed by isolated hits or clusters from de-excitation photons, as can be seen in \cref{fig:EVENT}. Electron bremsstrahlung activity is also present in some interactions. Rejection of simulated radiological background becomes a key goal at the \unit{\mega\electronvolt} scale, contrasting with \unit{\giga\electronvolt} neutrino interactions, where energy depositions are much brighter and easy to identify. Neutrino interaction topologies above \SI{25}{\mega\electronvolt} vary, as neutron emission from the de-excitation of $^{40}\mathrm{K}^*$ becomes increasingly likely above this energy, adding neutron-related charge deposition to the interaction topology. Neutron reconstruction is beyond the scope of this paper, as their relatively long mean-free-path spatially separates their observable downstream photons, their detectable signature, from the primary neutrino activity.

To quantify the quality of reconstructed particles, three main validation metrics are used: purity, completeness and efficiency. In the context of Pandora, purity is defined as the number of hits included in the reconstruction that are associated with the correct true particle divided by the total number of hits within the reconstructed particle, making it a measure of the fraction of \textit{correctly} included hits. Completeness is defined as the total number of hits included within the reconstructed particle associated with the correct true particle divided by the total number of hits in the correct true particle, making it a measure of how \textit{whole} the reconstructed particle is. Efficiency is a measure that folds in these two key metrics, completeness and purity, using set bounds for each. 50\% purity and 50\% completeness are required as a minimum, but we note the bulk of reconstructed particles usually have a purity and completeness above 80\%.

\subsection{Signal/radiological background hit-level tagging \acs{CNN}}
Neutrino interactions with energy \qtyrange{4}{70}{\mega\electronvolt} leave modest charge deposition in the presence of a notable radiological background. We wish to exclude these background charge depositions from the reconstructed signal particles.

\begin{figure*}[ht]
\centering
\includegraphics[width=\linewidth]{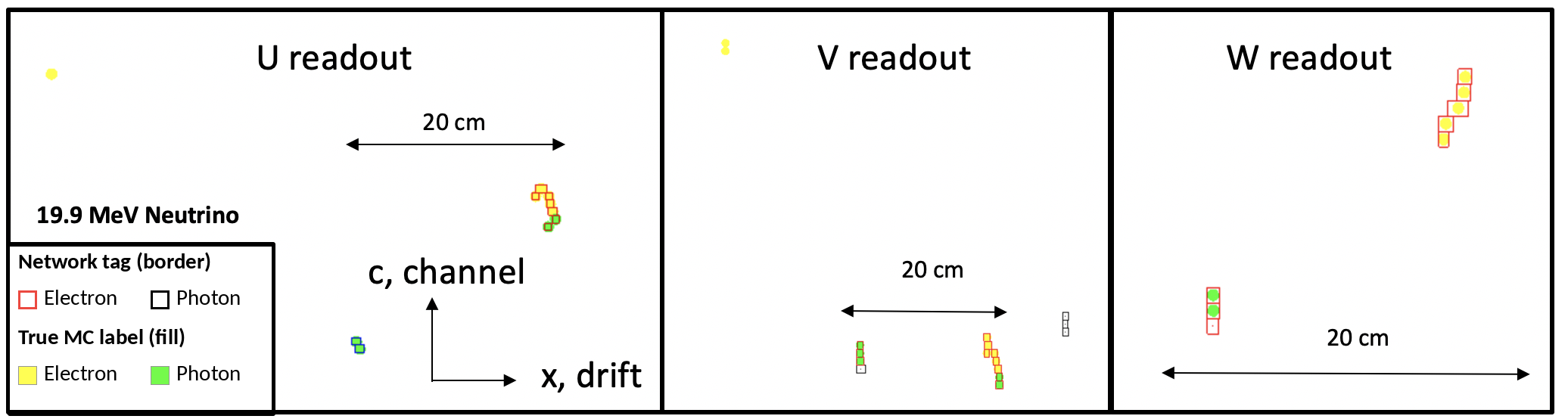}
\caption{Event displays showing the U, V and W readouts from a simulated 19.9 MeV neutrino interaction in the vertical drift workspace geometry. The key shows network tagging results and truth information for both the electron and the de-excitation photons.}
\label{Signal Event Display}
\end{figure*}

A convolutional neural network, specifically a U-Net for semantic segmentation, was adapted from the Pandora vertex finding network \cite{Abud_2025} to tag signal and radiological background at hit-level to dispose of undesired energy deposition from the radiological background when reconstructing signal neutrino interactions. We use two sets of networks to classify pixels, with hits provided to the networks in the form of pixel maps: the first set identifies a region of interest with a dense collection of signal hits within the large readout window, translating between the detector hit coordinates and 256 square many-hit-to-one-pixel images, and the second set performs a high-resolution pass, analysing 128 square one-hit-to-one-pixel maps whilst also distinguishing between electron and photon deposition; the results presented refer to the second pass output. The algorithm uses an individual network for each readout, U, V and W, corresponding to the two induction readouts and collection readout, with three classes for the first pass (null, background, signal) and four classes for the second pass (null, background, photon, electron). \cref{Signal Event Display} shows these class tags in a three-readout-plane event display. Network-tagged electrons are bordered with red, and network-tagged photons are bordered with black. True information is represented with filled colour, with true electrons in yellow and true photons in green. The networks were trained on 40,000 events and validated on 10,000 events, with this training stabilising on the datasets over twenty epochs. The training uses a cross-entropy loss function with the Adam optimiser \cite{Abud_2025}.

The algorithm correctly tags 95~\% of electron hits and 68~\% of photon hits as signal, and naturally, 5~\% of true electron hits and 32~\% of true photon hits are tagged as background. Also,  2~\% of true background hits are tagged as photon hits and 1\% of true background hits as electron hits. For reconstruction purposes, all hits tagged as either an electron or photon deposition are regarded as \textit{signal} hits and used to form reconstructed objects. 

\subsection{Vertex reconstruction using CNNs}
The vertex is a key component of the reconstruction as it acts as an anchor point, improving particle purity and completeness thanks to lower clustering thresholds in the vertex vicinity. Smaller topologies with orders of magnitude fewer hits compared to \unit{\giga\electronvolt} interactions require hit-level vertex finding rather than cluster-level, replacing the previous \unit{\giga\electronvolt}-scale cluster-level \acsp{BDT} with hit-level \acsp{CNN}. It is noted here that the drift coordinate is taken from the truth information, as the current Pandora software kit uses TPC information only.

\begin{figure*}[ht!]
\centering
\includegraphics[width=.49\linewidth]{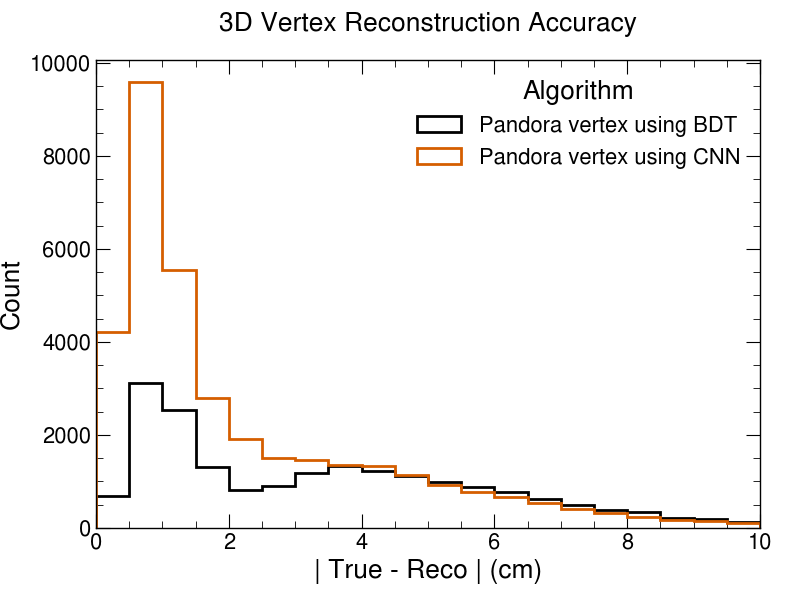}
\includegraphics[width=.49\linewidth]{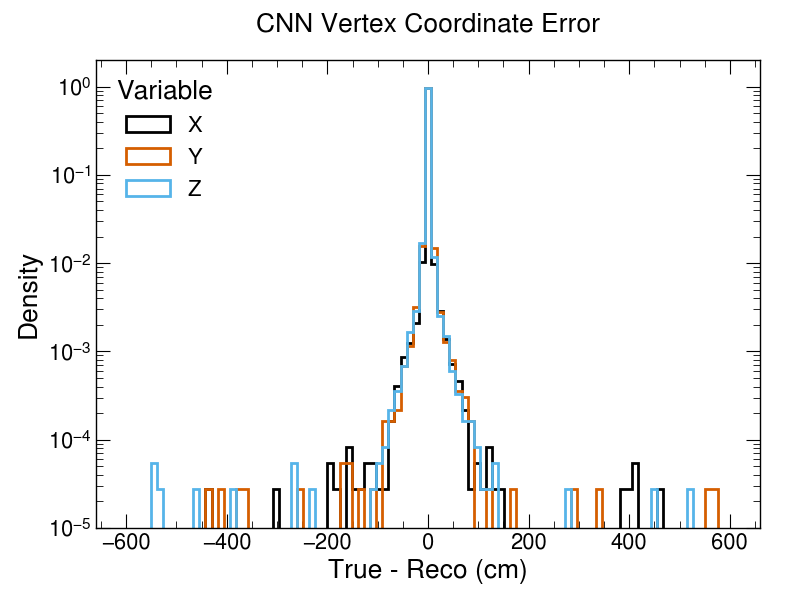}
\caption{(Left) Distribution of 3D vertex accuracy, black representing the BDT algorithm and orange representing the CNN algorithm. (Right) Distribution of vertex accuracy for each coordinate for the CNN algorithm. For a set of 35,000 $\nu_e$ CC interactions with neutrino energies in the \qtyrange{4}{30}{\mega\electronvolt} range, in the \ac{VD} workspace geometry.}
\label{DLVertexing Plot}
\end{figure*}

A hit-level vertex reconstruction approach enables vertex finding down to neutrino energies of \SI{4}{\mega\electronvolt}, with vertex reconstruction regularly within less than 3 cm of the true position, an improvement over the previous BDT-based approach. The vertex can be identified with positional info from the photons and multiple Coulomb scattering. The network structure is described in~\cite{Abud_2025}, whilst only having ten distance-threshold classes rather than nineteen. Similar to the signal tagging \ac{CNN}, two sets of networks are used, firstly a region-of-interest finding set and secondly an individual hit/pixel classification set, and were likewise trained on 40,000 events and validated on 10,000 events, with this training stabilising on the datasets over twenty epochs. The training uses a cross-entropy loss function with the Adam optimiser \cite{Abud_2025}.

\cref{DLVertexing Plot}(Left) shows the 3D reconstructed vertex accuracy, defined as the 3D distance between the reconstructed and true vertex positions; as this is an unsigned magnitude rather than a per-coordinate residual, its distribution is not expected to peak at zero, but at a radius set by the combination of the resolution in each of the three coordinates. The \ac{CNN} (\ac{BDT}) approach more accurately reconstructs vertices with 70(47)$\%$ within 3 cm of the true vertex. Additionally, the \ac{CNN} approach more efficiently reconstructs vertices compared to the \ac{BDT}, with the \ac{CNN} (\ac{BDT}) reconstructing vertices in 91.4\% (37.1\%) of events.   It is noted that due to \acs{BDT} training on accelerator-beam samples, the reconstructed vertices are biased upstream, often reconstructing the vertex at the wrong end of the electron track. This highlights another benefit of a hit-level \ac{CNN} approach with dedicated low-energy training: it addresses the fundamental difficulty of differentiating between the start-point and end-point of a track, which is necessary for supernova pointing. \cref{DLVertexing Plot}(Right) shows the breakdown of vertex accuracy for each coordinate.

\begin{figure*}[ht!]
\centering
\includegraphics[width=.85\linewidth]{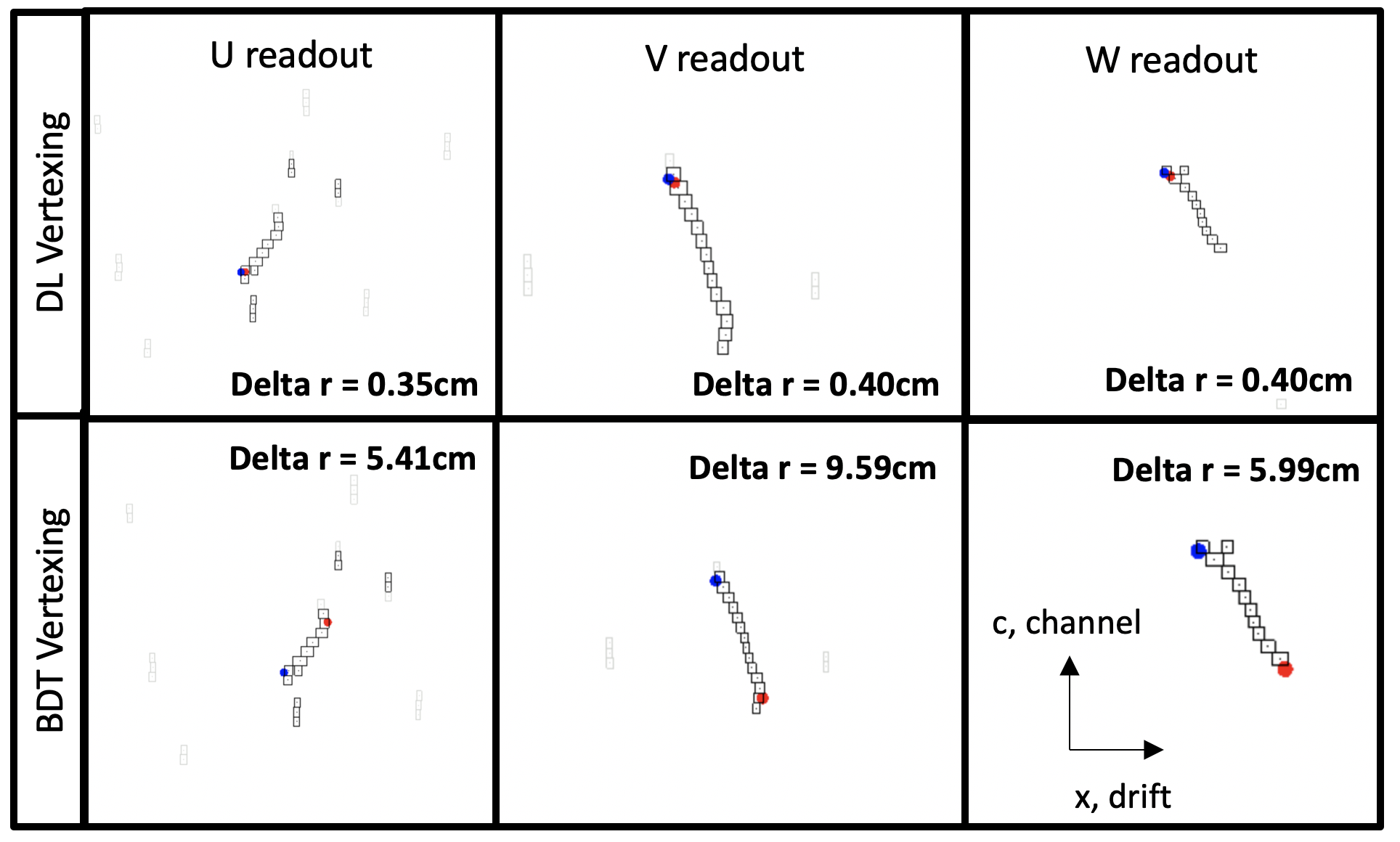}
\caption{Event displays showing a 30.9 MeV neutrino interaction producing a 25.3 MeV electron as seen in the U, V and W readouts. Event displays show the location of the reconstructed vertex in red and the true vertex in blue, for both \ac{BDT} and \ac{CNN} algorithms. The distance between true and reconstructed vertices is stated.}
\label{DLVertexing Event Display}
\end{figure*}

\cref{DLVertexing Event Display} shows event displays with improved performance from the \ac{CNN} approach compared to the \ac{BDT} approach. It supports the evidence in \cref{DLVertexing Plot}, showing an example event with \ac{BDT} and \ac{CNN} vertex reconstruction, revealing the common head/tail ambiguity.

\begin{figure*}[ht!]
\centering
\includegraphics[width=.49\linewidth]{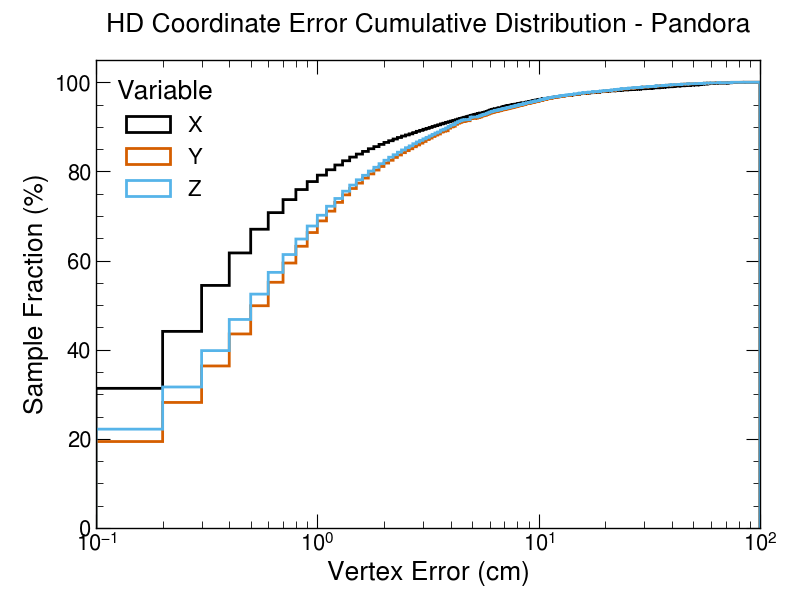}
\includegraphics[width=.49\linewidth]{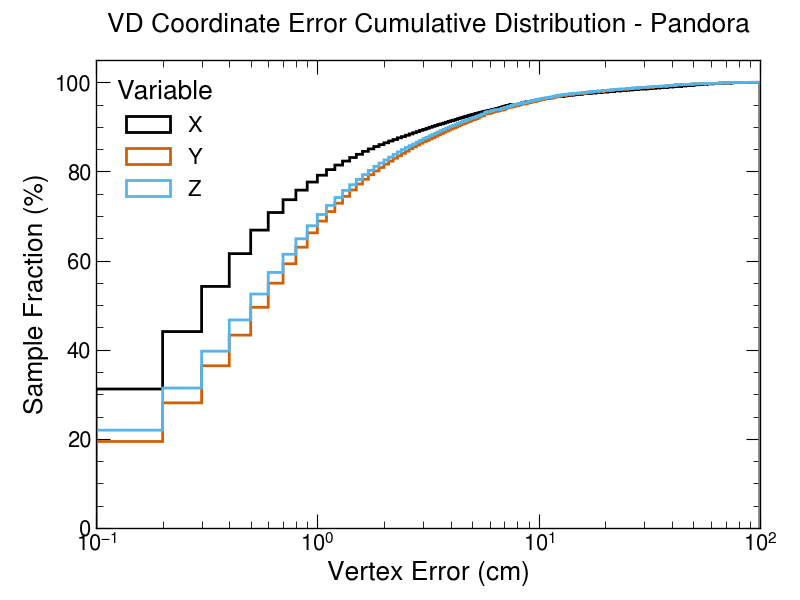}
\caption{HD (Left) and VD (Right) cumulative distributions of the errors in the reconstructed vertex position for reconstructed electrons. Showing reconstructed coordinates $x$, $y$ and $z$.}
\label{fig:Pandora Vertex reco against true 2D}
\end{figure*}

The full performance of the vertex finding \acp{CNN} is shown in \cref{fig:Pandora Vertex reco against true 2D}, where we see less than 1 cm error in the vertex reconstruction in 80\% of events for the $x$ (drift) coordinate and 67\% for the $y$ and $z$ coordinates. It is noted that the $x$ coordinate reconstruction benefits from having access to the true neutrino interaction time, $t_0$, which reduces the error compared to using TPC-PDS matching. Yet, the network must infer the $x$ coordinate meaning there is still some error, with 38\% of reconstructed vertices further than a reference distance of 0.5 cm. Furthermore, the spread in the drift direction is impacted both by hit-finding as well as CNN inference. As vertex reconstruction improvements will lead to overall electron reconstruction improvements, this is a crucial result that plays a key part in producing an efficient reconstruction, thanks to clustering algorithms that rely on an accurately reconstructed vertex.

\subsection{Two-dimensional clustering using a BDT}
\begin{figure*}[ht]
\centering
\includegraphics[width=.85\linewidth]{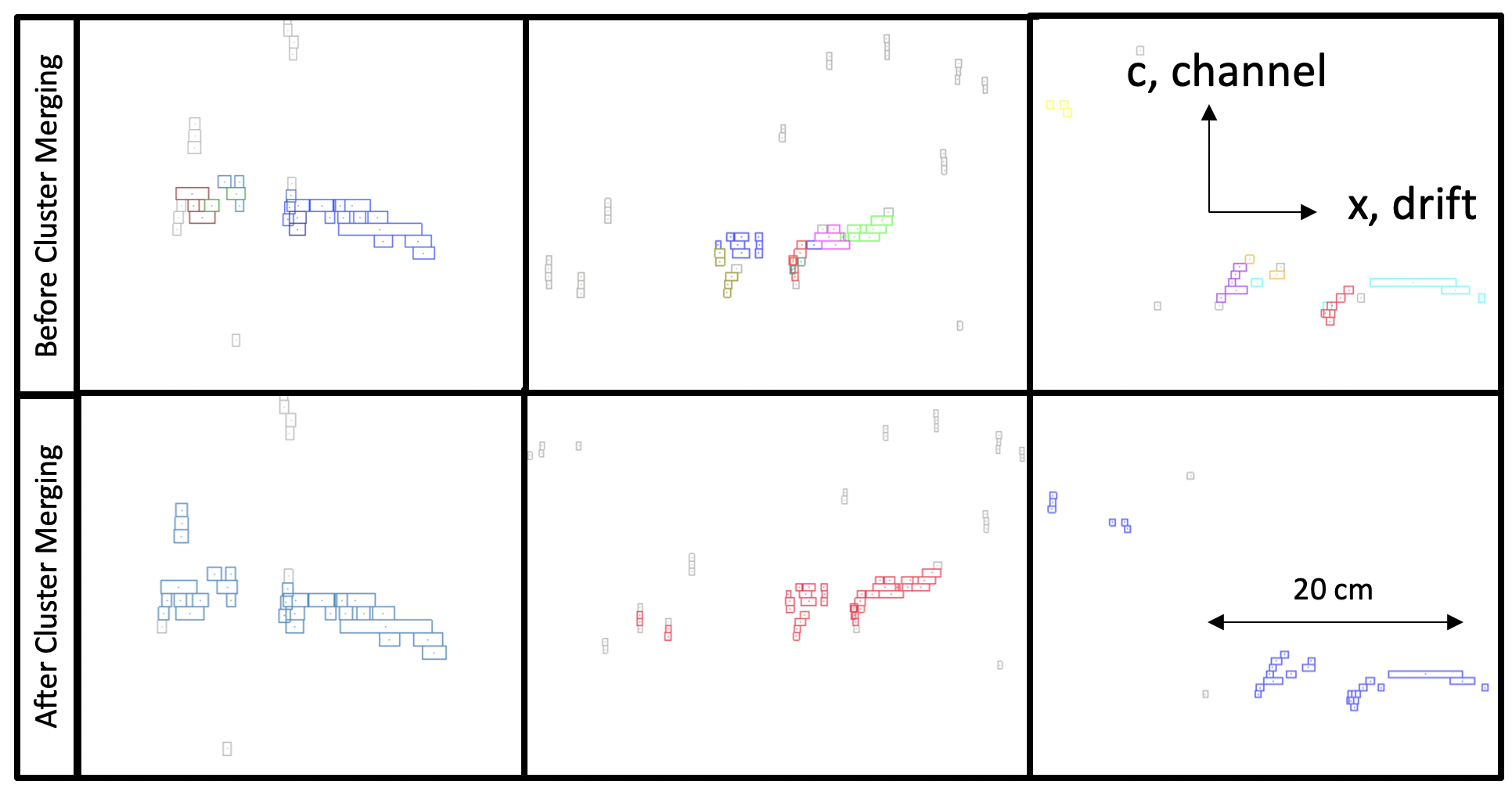}
\caption{Event displays showing the clusters in the U, V and W readouts before and after the two implementations of the two-dimensional cluster merging algorithm.}
\label{2D Clustering Event Display}
\end{figure*}

The first stage of two-dimensional reconstruction within Pandora, the \textit{proto-cluster} algorithm, is designed for \unit{\giga\electronvolt} scale interactions, and typically leaves low-energy tracks split into multiple small clusters. Additionally, as there can be radiative, off-track energy deposition that must be associated with the electron track, which also remains separate, this necessitates new algorithm development. The Pandora low-energy reconstruction routine addresses this with the addition of an algorithm that merges together these fragments, with logic driven by distance and angle parameters passed into a \ac{BDT}. A set of event displays shows this effect in \cref{2D Clustering Event Display}.

\begin{figure*}[ht!]
\centering
\includegraphics[width=.44\textwidth]{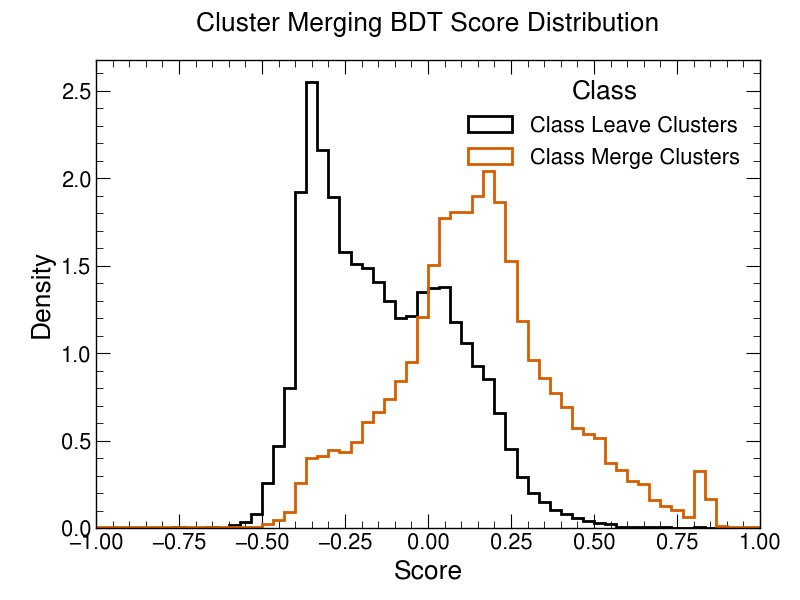}
\includegraphics[width=.54\textwidth]{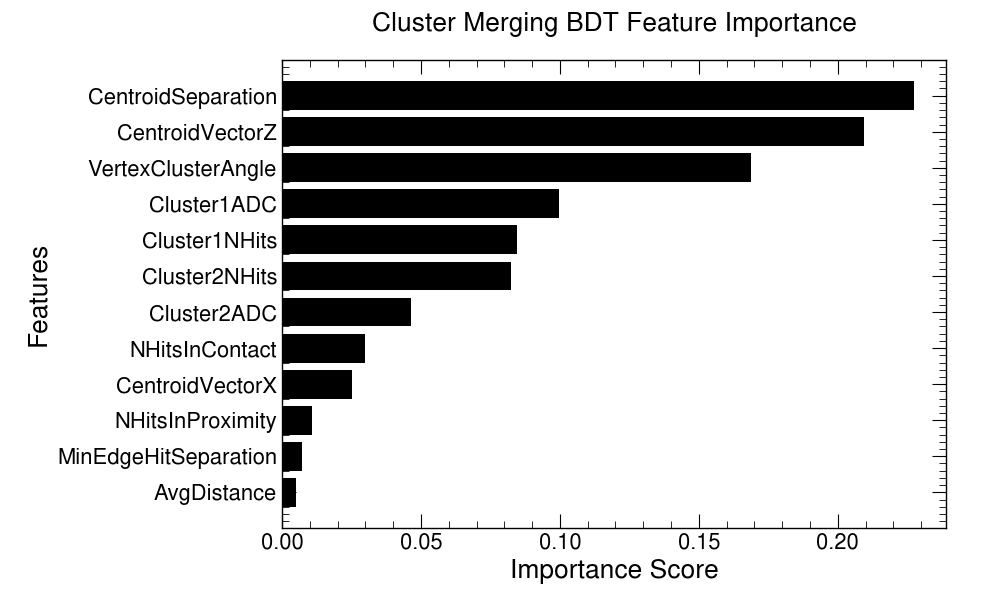}
\caption{(Left) Distribution of cluster pair scores. (Right) Importance score of the twelve \ac{BDT} parameters.}
\label{2D BDT and Scores}
\end{figure*}

Low-energy topologies mostly resemble blip-like structures, requiring proximity and angle parameters to re-cluster in two-dimensions; this is different from the \unit{\giga\electronvolt} scale, which focuses on long tracks or large shower-like structures. This new clustering algorithm for low energies uses simple cluster-to-cluster comparisons and physics-motivated parameters. The \ac{BDT} is trained on 12 parameters over 600,000 cluster pairs. Some of these parameters are partially correlated by construction (e.g. \textit{CentroidVectorZ} is the $z$ component of the separation measured by \textit{CentroidSeparation}); this does not bias the \ac{BDT} classification, but the importance of correlated parameters is shared between them. The \ac{BDT} cut score is optimised for electron and photon clusters properties, with electron clusters being closer in proximity and more aligned, and photon clusters being more dispersed and smaller in size. This optimisation was performed using an efficiency figure-of-merit procedure. The implementation of the \ac{BDT} is via two algorithm iterations. The first iteration uses a \ac{BDT} score of -0.05 (on a score scale from $-1$ to $1$, \cref{2D BDT and Scores}), making the algorithm slightly more `greedy' when making clustering decisions. This iteration applies a cluster multiplicity selection of one to three hits, focusing on smaller clusters often related to photon energy deposition. The second iteration of the \ac{BDT} also uses a score of -0.05 to make clustering decisions, applying a cluster multiplicity selection of four hits or more, aiming to focus on clusters related to electron energy deposition. The exact \ac{BDT} cut is important due to a large overlap in signal and background cluster pairs as seen in \cref{2D BDT and Scores} (Left). This plot shows two subsets of the sample; it shows scores for pair-wise cluster comparisons for unrelated cluster, i.e. belonging to different MC particles (where the cluster MC particle is assigned to be the MC particle of the majority (>50\%) of hits), and clusters from the same MC particle. Training dedicated \acp{BDT} specifically for photon and electron charge deposition was explored, but was found to be less performant. The parameter importance scores are highlighted in \cref{2D BDT and Scores} (Right). The importance score of a parameter is its impurity-based importance: the total decrease in node impurity (Gini index) achieved by the splits on that parameter, averaged over the boosted trees with their boosting weights and normalised so that the scores of all twelve parameters sum to one. 

\textbf{Top three parameters:}
\begin{enumerate}
    \item  \textit{CentroidSeparation} - distance between the centre of the two compared clusters.
    \item \textit{CentroidVectorZ} - magnitude of separation in the $z$ direction of the centre of each cluster.
    \item \textit{VertexClusterAngle} - Angle between the position vector of cluster one and cluster two, with the origin of position vectors at the vertex
\end{enumerate}

As \textit{CentroidSeparation} was motivated by the aim of merging many fragmented clusters together to form the electron stub whilst leaving sparse photon clusters that have a separation of 15 cm on average, the distance between cluster centroids proves to separate the two populations.
As the two-dimensional seed clustering algorithm has a $z$-bias, being more effective at connecting hits along the wire direction than across the drift coordinate, tracks in the z direction are well formed, whilst tracks in the drift direction are very easily fragmented. Therefore, this motivates the \textit{CentroidVectorZ} variable as populations with the smallest or no $z$ component are likely to be transverse tracks that need merging together.
Similarly, motivated by merging many fragmented clusters together to form the electron stub, \textit{VertexClusterAngle} is useful to identify clusters that are largely co-linear to form the electron track, and so using this feature can help to create a single electron cluster.

\subsection{Electron reconstruction efficiency}
\begin{figure*}[ht]
    \centering
    \includegraphics[width=0.6\linewidth]{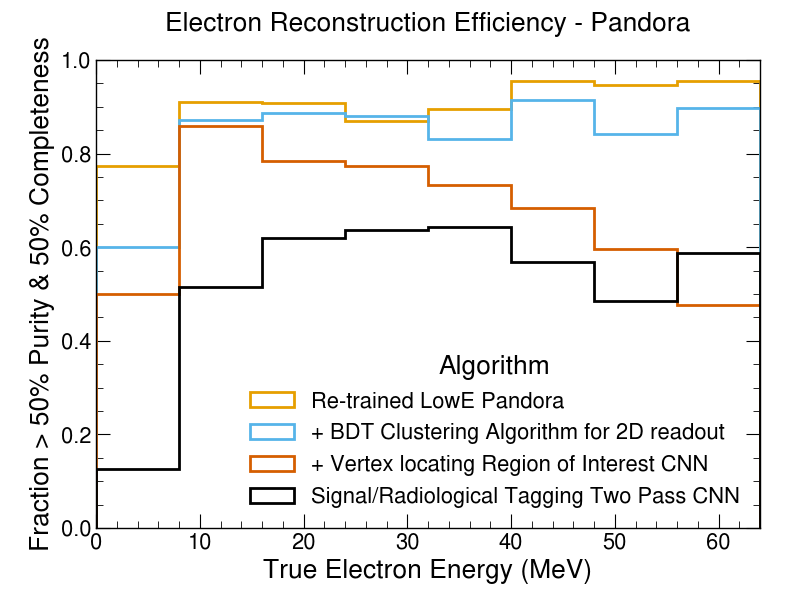}
    \caption{Electron reconstruction efficiency, using the purity/completeness-based definition given in \cref{sec:PANDORA}, for a sample of 50,000 signal neutrino events with radiological background with neutrino energies from \qtyrange{4}{70}{\mega\electronvolt} using the VD workspace geometry. \label{fig:PANDORA_ELECTRON_ENERGY}}
\end{figure*}

Following the optimisation of these new algorithms for low energies, specifically the hit-level signal-tagging CNNs, vertex reconstruction CNNs and two-dimensional clustering \ac{BDT}, alongside further simplification of the reconstruction routine with the removal of unproductive \unit{\giga\electronvolt} scale algorithms, the Pandora low-energy reconstruction routine demonstrates positive step-wise improvements, as shown in \cref{fig:PANDORA_ELECTRON_ENERGY}. This plot shows the electron reconstruction efficiency for a sample of 50,000 signal neutrino events with radiological background with neutrino energies from \qtyrange{4}{70}{\mega\electronvolt} using the VD workspace geometry. The reconstruction performance increases with algorithm additions within the low-energy reconstruction routine. 

Pandora reconstruction routines designed for \unit{\giga\electronvolt}-scale interactions, such as those used for accelerator-beam-neutrino reconstruction, are less able to reconstruct \unit{\mega\electronvolt}-scale signal particles in the presence of radiological background due to the computation confusion of diffuse and sparse radiological background hits, so the baseline performance shown within \cref{fig:PANDORA_ELECTRON_ENERGY}  begins with the reconstruction performance following the addition of the hit-level signal-tagging CNN algorithm. Then, the addition of the vertex reconstruction CNN algorithm yields an additional 30\% to 40\% efficiency in the \qtyrange{4}{25}{\mega\electronvolt} region, showing the benefits of a hit-level CNN that has wider access to particle interaction context, overcoming the challenge provided by less distinctive topologies; performance not possible with the cluster-level BDT algorithm. Furthermore, since many key algorithms are activated in the vicinity of the vertex, these improvements to the vertex reconstruction correspond to improvements in particle purity and completeness and therefore overall reconstruction efficiency. The addition of the two-dimensional cluster merging BDT algorithm yields higher completeness of reconstructed electrons, merging initially fragmented clusters. It is particularly prevalent at the \SI{30.5}{\mega\electronvolt} critical energy where electron topologies appear more shower-like. This algorithm addition sees an additional efficiency of 20\% to 35\% in the \qtyrange{30}{70}{\mega\electronvolt} region. Training the CNN and BDT algorithms with a larger sample of simulated events, together with minor parameter optimisation, provides a further 5\% to 15\% efficiency increase across the whole energy range; this is the ultimate Pandora low-energy reconstruction routine performance. Overall, there is a much improved flat efficiency of $\sim90$\% across the \qtyrange{4}{70}{\mega\electronvolt} range, yielding at least twice the reconstruction performance, against an average efficiency of $\sim45$\%, compared to the baseline Pandora workflow once background is removed using the CNN algorithm, and a stark contrast to the poor performance of an unsuitable \unit{\giga\electronvolt}-scale Pandora reconstruction routine at this energy scale. This marks a crucial advancement for low-energy physics at \ac{DUNE} considering the value of each individual supernova neutrino interaction, allowing us to maximise our probe of the rarity of underlying supernova physics.

\section{Neutrino energy resolution\label{sec:ENERGY_CALIBRATION}}

In~\cref{sec:VERY_LOW_ENERGY,sec:PANDORA}, we present two different reconstruction approaches for low-energy neutrino interactions at \ac{DUNE}. The first introduces a basic clustering scheme based on time and channel adjacency. The latter explains the Pandora multi-algorithm approach, which uses more sophisticated machine-learning techniques to reject energy deposition from radiological backgrounds and identify the signal ones. The two reconstructions share the hit-level charge calibration of \cref{sec:HIT_CALIBRATION} and the structure of the energy calculation: the calibrated charge of the primary electron object (the primary cluster, or the reconstructed Pandora electron) is converted into an electron energy with a linear calibration (\cref{eq:ELECTRON_CALIBRATION}), and a neutrino energy is then obtained by adding an estimate of the energy of the secondary particles. They differ in the objects whose charge is summed, in the drift time used for the lifetime correction (flash-matched for the near-threshold reconstruction, true for Pandora), and in the secondary-particle term: the reconstructed adjacent clusters for the near-threshold reconstruction (\cref{sec:GAMMA_CALIBRATION}) and a constant de-excitation offset for Pandora.

\subsection{Electron energy calibration}
Leading from the hit-level corrections, one can compute an energy value with the corrected charge that constitutes an estimate of the energy of the electron produced in the $\nu_e$ \ac{CC} interaction. Subsequently, a physics-motivated calibration is applied to this reconstructed electron energy ($E_\text{reco}$), obtained from a linear fit between the reconstructed and true electron energy distributions, performed separately for each primary-cluster hit multiplicity. In general terms, we expect to find linear effects that can be corrected with a multiplicative factor and clustering deficits that can be compensated with a constant offset, as represented with equation~\labelcref{eq:ELECTRON_CALIBRATION}. We decide to apply the most generic form of this linear correction:

\begin{equation}
E^\text{reco}_{e} = a \cdot E^\text{true}_{e} + b\,.\label{eq:ELECTRON_CALIBRATION}
\end{equation}

Where $E^\text{reco}_{e}$ and $E^\text{true}_{e}$ are the reconstructed and true electron energies, and $a$ and $b$ are the linear and offset calibration factors.

\begin{figure}[ht!]
    \centering
    \includegraphics[width=.49\linewidth]{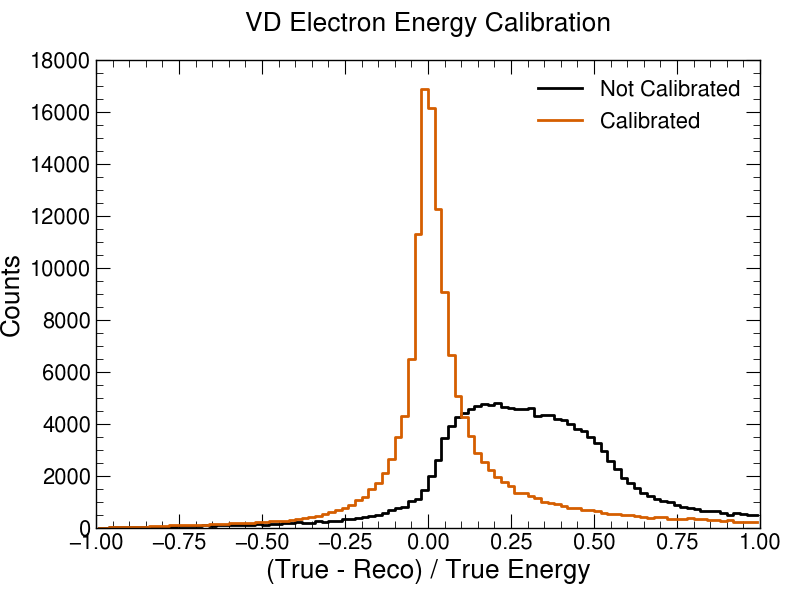} 
    \includegraphics[width=.49\linewidth]{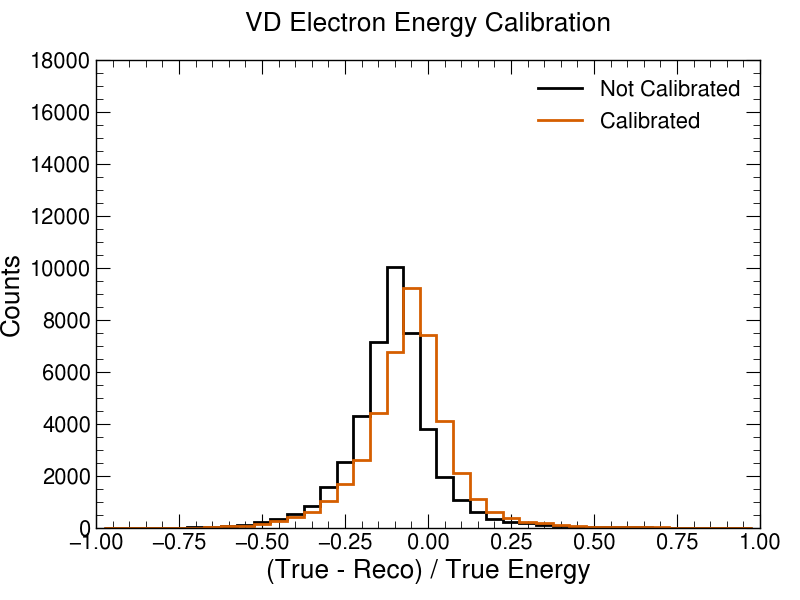}
    \caption[width=\linewidth]{Electron energy calibration for near-threshold (Left) and Pandora (Right) reconstruction routines, shown as the distribution of the relative difference between true and reconstructed electron energies before and after calibration. The Pandora energies use the true drift time for the lifetime correction, while the near-threshold ones use the flash-matched drift time, so the uncalibrated distributions are not directly comparable.}
    \label{fig:ELECTRON_CALIBRATION}
\end{figure}

We can see the effect of this general approach exemplified in \cref{fig:ELECTRON_CALIBRATION} for the \ac{VD} workspace geometry. For the case of the  Pandora multi-algorithm reconstruction, the offsetting effects of clustering deficits are neglected ($b\equiv0$) under the assumption of improved topological pattern recognition.
\subsection{Electron energy resolution}

With a complete picture of the calibration process, we can proceed with reconstructing the energy of the signal electrons. As a figure of merit for the process, we can compute the energy resolution from the calibrated energy of the main electron. To provide an ideal estimate of the intrinsic energy resolution, this first requires: 

\begin{itemize}
    \item \textbf{Ideal Clustering}. All the hits associated with the electron are clustered together, and no hits from other particles are included. This is done using truth information to select the energy deposits corresponding to the same primary particle.
    \item \textbf{Drift Correction}. To assess the impact of drift-position knowledge on the energy resolution, three scenarios are considered: true drift correction (\textit{True}), reconstructed (\textit{Reco}) drift correction (using flash-matching), and no (\textit{None}) drift correction (using the average drift time for the detector). The ideal, intrinsic energy resolution presented below uses the \textit{True} scenario, which eliminates any errors that might arise from inaccuracies in the drift reconstruction.
    \item \textbf{Cluster Multiplicity}. A minimum of 3 hits is required to form a cluster. This reduces noise by selecting a sample with higher completeness, ensuring that only significant energy depositions are considered.
\end{itemize}

\begin{figure}[ht!]
    \centering
    \includegraphics[width=.49\linewidth]{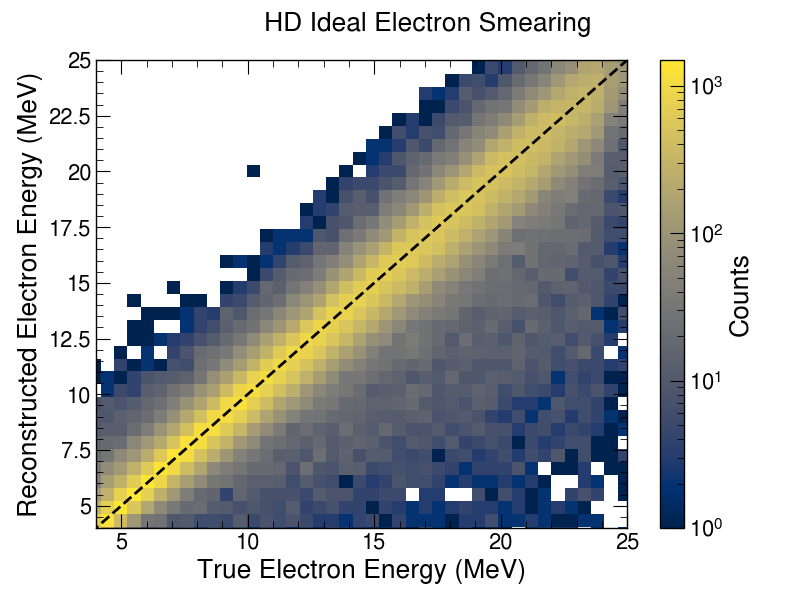}
    \includegraphics[width=.49\linewidth]{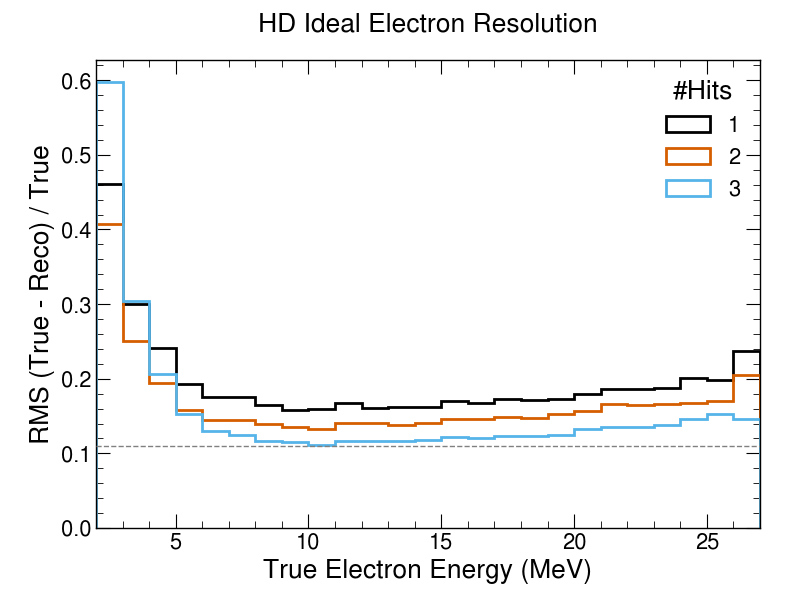}
    \caption[width=1\linewidth]{Energy resolution from calibrated charge with ideal clustering and true drift correction. (Left) Heatmap of the reconstructed energies, with a hit threshold of 3. (Right) Per-bin resolution of the data, scanning the minimum hit-multiplicity threshold from 1 to 3; the dashed line marks the minimum resolution of \SI{11}{\percent}.\label{fig:ELECTRON_RMS}}
\end{figure}

The electron energy resolution is calculated from an idealised clustering using ad hoc calorimetry. The energy resolution is computed as the \ac{RMS} of the relative error of the reconstructed variable versus the truth. The results are shown in \cref{fig:ELECTRON_RMS} (Right), scanning the minimum hit-multiplicity threshold from 1 to 3: increasing this threshold improves clustering completeness, lowering the resolution towards a minimum of \SI{11}{\percent}. This is an idealised reconstruction benchmark rather than a detector-response limit: the truth-based clustering removes the losses of the clustering algorithm and the contamination from other particles, while the charge response of the detector (recombination, hit threshold, drift attenuation and noise) is fully simulated, so the value is the best resolution the calorimetric reconstruction can reach with this detector response. The flash-matched (\textit{Reco}) drift correction degrades it only slightly, from \SI{12.2}{\percent} to \SI{12.3}{\percent} in \ac{HD} and from \SI{14.4}{\percent} to \SI{16.1}{\percent} in \ac{VD} on average over \qtyrange{5}{20}{\mega\electronvolt}, while the average drift time (\textit{None}) gives \SI{14.5}{\percent} and \SI{19.3}{\percent}, respectively, the larger loss in \ac{VD} reflecting its longer drift; the \textit{Reco} scenario is the one used for the neutrino energy resolution of \cref{sec:ENERGY_CALIBRATION}. The corresponding detection threshold, below which no cluster is reconstructed, can be read from \cref{fig:DETECTION_EFFICIENCY}.

\subsection{\acs{CC} de-excitation gammas}\label{sec:GAMMA_CALIBRATION}
Having calibrated the main signal electron of the \ac{CC} interaction, the missing step before attempting a neutrino energy reconstruction is the consideration of secondary particles. These are typically multiple photons from the de-excitation of $^{40}\mathrm{K}^*$ and, above the required thresholds, neutrons and protons. Due to the similarities in deposition and topology of these signals with the radiological and external backgrounds, it presents an exceptional reconstruction challenge to identify them and reconstruct the missing energy. Instead of focusing on the adjacent cluster reconstruction on a particle-by-particle basis, an alternative approach is taken in this paper. The energy distribution from secondary production and background activity is explored in relation to a primary event candidate by selecting adjacent clusters up to \SI{100}{\centi\metre} in distance. To better understand the expected distributions, we evaluate the difference between the true neutrino and true electron energy, which corresponds to the energy carried by secondary particles and background activity within the selected radius, and we separate the contributions into the Signal, Intrinsic Background and External Background categories defined in \cref{sec:background}.

\begin{table}[ht!]
    \centering
    \begin{tabular}{lccc}
\toprule
Configuration & \multicolumn{3}{c}{Adjacent Clusters per Primary Cluster} \\
 & Signal & Intrinsic & External \\
\midrule
HD & 0.951 ± 0.002 & 0.235 ± 0.001 & 0.1734 ± 0.0010 \\
VD & 0.995 ± 0.002 & 2.379 ± 0.004 & 3.435 ± 0.005 \\
\bottomrule
\end{tabular}

    \caption{Average number of adjacent clusters per primary signal cluster up to \SI{100}{\centi\meter} vertex distance in the neutrino energy range of \qtyrange{4}{30}{\mega\electronvolt}. The adjacent clusters are divided into signal (originating from the neutrino interaction), intrinsic and external (corresponding to the origin of the different background sources).\label{tab:ADJCLUSTERNUM_RADIAL_100}}
\end{table}

In \cref{tab:ADJCLUSTERNUM_RADIAL_100} we present the comparison of signal (originating from the $\nu_e$ interaction) and background (divided into intrinsic and external) clusters. We highlight the signal-to-background identification challenge of the \ac{VD} geometry, where even at a distance of just \SI{100}{\centi\meter}, the amount of background clusters is close to six times higher than the signal ones. This is caused by \ac{VD}'s lower detection threshold and its longer drift distance. Plotting these distributions per primary signal cluster shows the unaccounted signal energy as well as the background contamination that smears the access to this contribution. We note that signal neutron activity, which is unlikely to appear in the proximity of the main electron, becomes more prominent above neutrino energies of \SI{25}{\mega\electronvolt}, making it more of a concern for supernova neutrino energy scales, and less so for solar neutrino scales, where the energy range is less than \SI{20}{\mega\electronvolt}.

\begin{figure}[ht!]
    \centering
     \includegraphics[width=.49\linewidth]{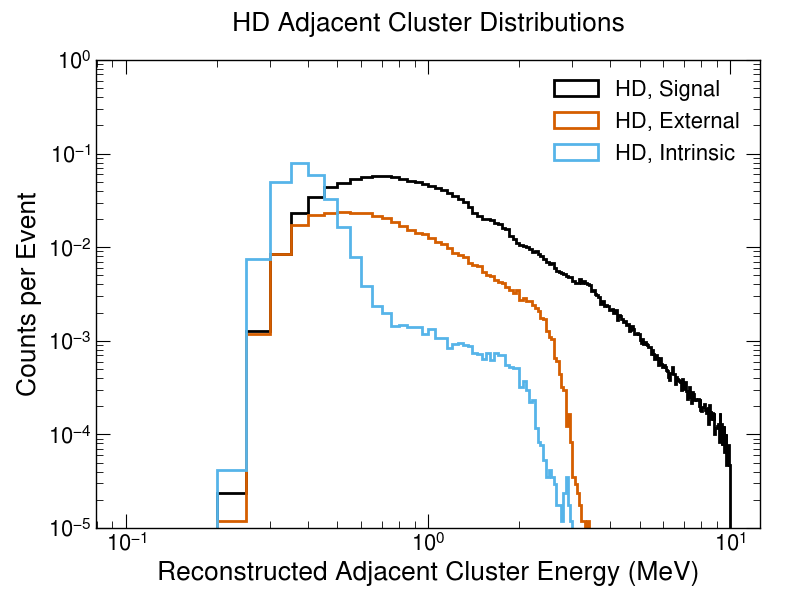}
     \includegraphics[width=.49\linewidth]{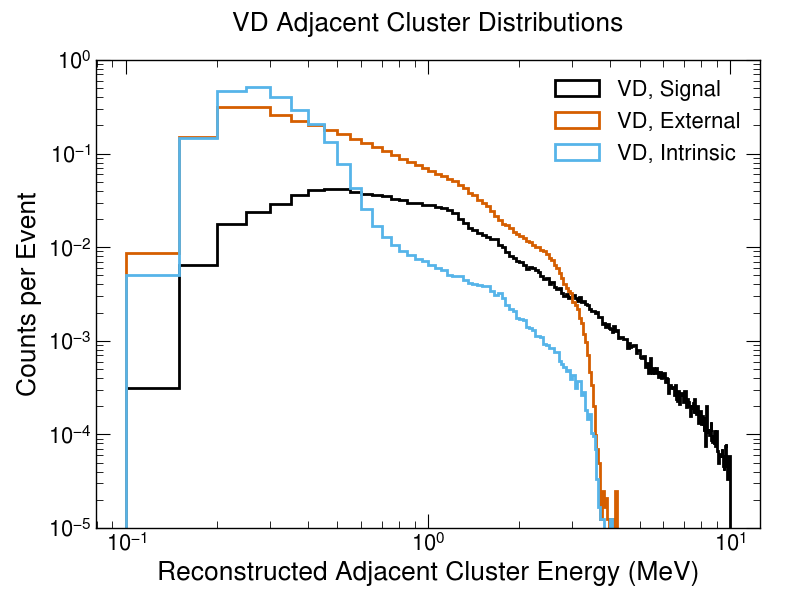}
     \caption[width=1\linewidth]{\ac{HD} (Left) and \ac{VD} (Right) per-primary signal cluster reconstructed adjacent cluster energies. Adjacent clusters are collected for this analysis up to a vertex distance of \SI{100}{\centi\meter}. The adjacent cluster distributions are divided into Signal, Intrinsic and External as explained in this section.\label{fig:ADJCL_CHARGE}}
\end{figure}

Nonetheless, in order to complete the subsequent task of reconstructing the neutrino energy, these adjacent clusters need to be calibrated in an attempt to obtain the remaining information of the \ac{CC} interaction. We choose the most general approach of a flat charge-to-energy conversion using the average electron-lifetime correction of \cref{sec:HIT_CALIBRATION}, where the $t_0$ required for this computation is inherited from the main electron candidate. The resulting adjacent cluster energy distribution, normalised to the number of events and comparing the two geometries is shown in \cref{fig:ADJCL_CHARGE}. From this comparison, one concludes that the \ac{VD} shows a lower reconstruction threshold ($\sim50$~\%) but increased background activity $\sim\mathcal{O}(1)$ compared to the \ac{HD} geometry.

\subsection{Low-energy neutrino reconstruction}
Having reconstructed the primary signal electron energy and position, as well as the adjacent clusters, the remaining step in low-energy neutrino reconstruction is to compute and calibrate the neutrino energy.

\subsubsection{Near-threshold neutrino energy reconstruction}
The main signal electron energy is used to compute the total neutrino energy, which is a combination of the former and information extracted from the reconstructed energies of the adjacent clusters (up to \SI{100}{\centi\meter}). In the assumption of adjacent clusters being induced by de-excitation gammas from the \ac{CC} interaction, the total neutrino energy can be computed as:

\begin{equation}
    E^\text{reco}_{\nu} = a \cdot \left(E_{e}^{\text{reco}} + \sum_i E_{\text{adj, i}}^{\text{reco}}\right) + b\,.\label{eq:NEUTRINO_CALIBRATION}
\end{equation}

\begin{figure}[ht!]
    \centering
    \includegraphics[width=.49\linewidth]{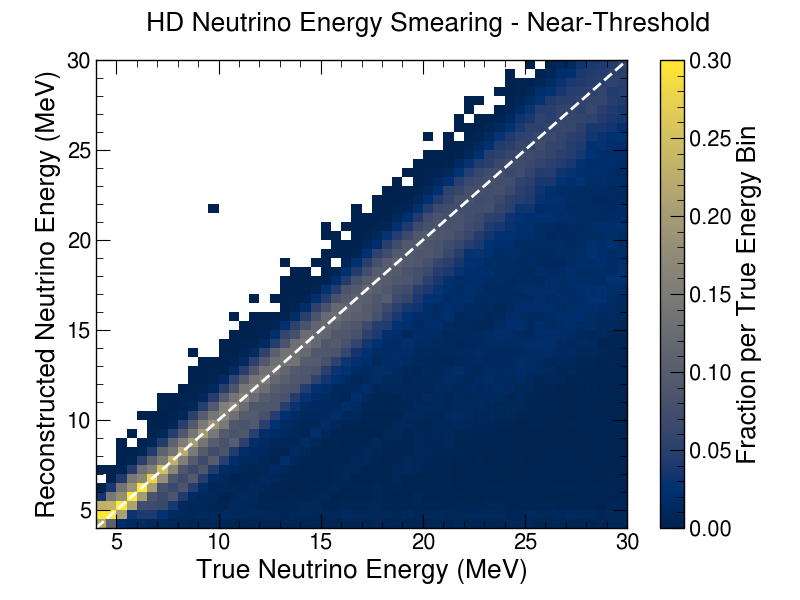}
    \includegraphics[width=.49\linewidth]{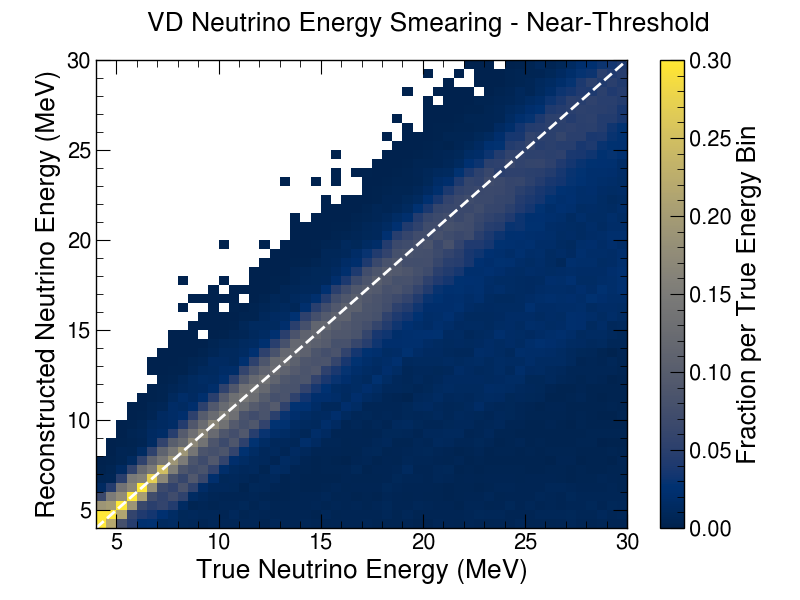}
    \caption[width=1\linewidth]{\ac{HD} (Left) and \ac{VD} (Right) neutrino energy smearing for the calibrated \emph{Selected Energy} neutrino reconstruction method from the near-threshold algorithm clusters. Each true-energy column is normalised to unity, with the same \SI{0.5}{\mega\electronvolt} binning and colour scale as \cref{fig:PANDORA_RECO_VS_TRUE_2D}.\label{fig:NEUTRINO_ENERGY_SMEARING}}
\end{figure}

Where $E_{\nu}^{\text{reco}}$, $E_{e}^{\text{reco}}$ and $E_{\text{adj, i}}^{\text{reco}}$ are the reconstructed neutrino, electron and adjacent cluster reconstructed energies; $a$ and $b$ being the calibration parameters. This strategy is the first and most obvious approach for neutrino energy reconstruction; in the following, we will call it the \emph{Total Energy}. However, this computation does not account for the presence of background, which can significantly affect the reconstructed neutrino energy. Alternatively, we present the \emph{Selected Energy} method to improve the energy resolution and mitigate the effects of background contamination. This algorithm relies on the selection of the adjacent clusters based on their charge and distance to the primary: only adjacent clusters $i$ satisfying either $d_{\text{adj},i} < d_\text{cut}$ or $Q_{\text{adj},i} > Q_\text{cut}$ are retained in the sum $\sum_i E_{\text{adj},i}^{\text{reco}}$ of equation~\labelcref{eq:NEUTRINO_CALIBRATION}. This retains the adjacent clusters close to the primary vertex or with a high charge, which are dominated by the de-excitation photons of the interaction, while dropping the more distant, low-charge clusters that are predominantly radiological background. The charge ($Q_\text{cut}$) and distance ($d_\text{cut}$) thresholds are tuned separately for each detector configuration, scanning over a predefined range of values, to maximise the charge-weighted significance $\sum Q_S/\sqrt{\sum Q_B}$ of the retained adjacent clusters, where $Q_S$ ($Q_B$) is the charge of the adjacent clusters produced (not produced) by the \ac{CC} interaction. \Cref{fig:NEUTRINO_ENERGY_SMEARING} shows the final energy estimate obtained from the \emph{Selected Energy} method.

Applying the \emph{Total Energy} reconstruction algorithm, we can see that the energy resolution is better in the \ac{HD} configurations, which is expected since it has a lower background rate and smaller drift volume, causing therefore less diffusion.%

\begin{table}[ht!]
    \centering
    \begin{tabular}{lcc}
\toprule
Configuration & \multicolumn{2}{c}{Neutrino Energy Resolution} \\
 & Total Energy & Selected Energy \\
\midrule
HD & 0.141 ± 0.006 & 0.138 ± 0.006 \\
VD & 0.31 ± 0.01 & 0.183 ± 0.006 \\
\bottomrule
\end{tabular}

    \caption[width=1.\linewidth]{Average neutrino energy resolution over \qtyrange{4}{20}{\mega\electronvolt} compared between geometries, applying the \emph{Total Energy} and \emph{Selected Energy} reconstruction algorithms.}
    \label{tab:SELECTEDENERGY_RESOLUTION_COMPARISON}
\end{table}

With the \emph{Selected Energy} reconstruction algorithm, we can mitigate this difference relative to the \ac{VD} configuration with background, which has a lower \ac{TPC} threshold and can achieve higher resolution for the primary and adjacent signal clusters. The results are summarised in~\cref{tab:SELECTEDENERGY_RESOLUTION_COMPARISON}. We can see that the final energy resolution is similar between the \ac{HD} and \ac{VD} geometries (14\% and 18\%, respectively), with a slight advantage for the former. The \ac{VD} geometry has a worse energy resolution due to the higher background rate and limited drift correction capabilities that rely on the TPC-PDS matching. The \emph{Selected Energy} selection keeps about half of the de-excitation gamma energy, \SI{55}{\percent} (\SI{50}{\percent}) in \ac{HD} (\ac{VD}) averaged over \qtyrange{4}{20}{\mega\electronvolt}, with an energy-weighted purity of \SI{93}{\percent} (\SI{63}{\percent}). Splitting the resolution into its sources, a sample of free electrons without nuclear de-excitation, reconstructed with the same primary and adjacent clusters and calibrated on its own events so that no average energy offset enters the \ac{RMS}, reaches \SI{11}{\percent} in both geometries with the true $t_0$ and \SI{11}{\percent} (\SI{14}{\percent}) with the flash-matched $t_0$, the $t_0$ contribution being negligible in \ac{HD} and about \SI{7}{\percent} in quadrature in \ac{VD}; the gamma clustering adds about \SI{8}{\percent} (\SI{12}{\percent}) in quadrature and is the dominant source of smearing beyond the electron itself. All configurations degrade quickly in resolution above \SI{20}{\mega\electronvolt} (\cref{fig:COMPLEMENTARY_1D_RESOLUTION_NTH}) for which an improved clustering strategy is required.

\subsubsection{Pandora neutrino energy reconstruction}
Whilst the former approach works well, a slightly different calibration is used alongside the Pandora reconstruction routine. The main signal electron energy is still used to compute the total neutrino energy; however, rather than using any photon information, a constant correction to the electron energy is used based on the binding energy and average photon energy. The challenges of photon reconstruction are discussed in~\cref{sec:GAMMA_CALIBRATION}. Examining the de-excitation photon energy distribution, a single constant correction of \SI{4.4}{\mega\electronvolt}, obtained from the mean of the true photon energy distribution, accounts for the three main peaks seen in the true photon energy distribution. This constant is added to the electron energy when there is a successfully reconstructed electron in an event. A more sophisticated approach, using a \ac{CNN} trained on the value of the photon energy correction, could provide a successful solution, but this is left to future work. Hence, the calculation follows the same process as in equation~\labelcref{eq:NEUTRINO_CALIBRATION} where $b = $ \SI{4.4}{\mega\electronvolt} and $\sum_i E_{\text{adj, i}}^{\text{reco}} = 0$.

\begin{figure*}[ht!]
\centering
\includegraphics[width=.49\linewidth]{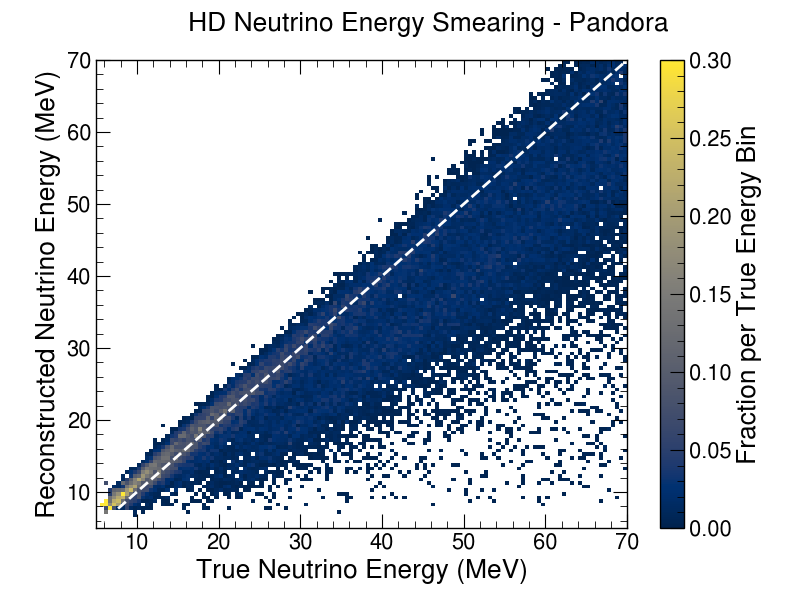}
\includegraphics[width=.49\linewidth]{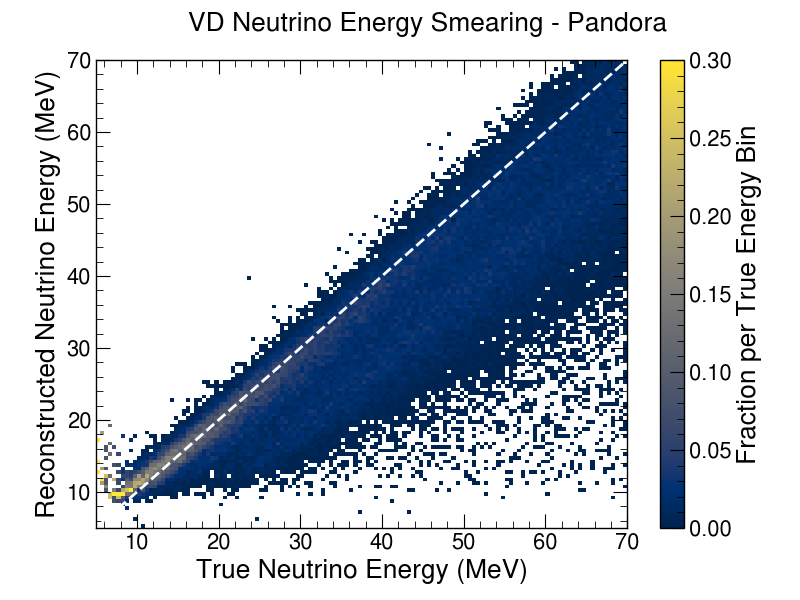}
\caption{\ac{HD} (Left) and \ac{VD} (Right) neutrino energy smearing for the calibrated Pandora reconstruction routine. Each true-energy column is normalised to unity, with the same \SI{0.5}{\mega\electronvolt} binning and colour scale as \cref{fig:NEUTRINO_ENERGY_SMEARING}.}
\label{fig:PANDORA_RECO_VS_TRUE_2D}
\end{figure*}

\Cref{fig:PANDORA_RECO_VS_TRUE_2D} shows the resulting smearing matrices. Note the second population of events arising above true neutrino energies of \SI{25}{\mega\electronvolt}, which can be accounted for by neutron activity. 
\subsection{Neutrino energy resolution}
\begin{figure}[ht!]
    \centering
    \includegraphics[width=0.6\linewidth]{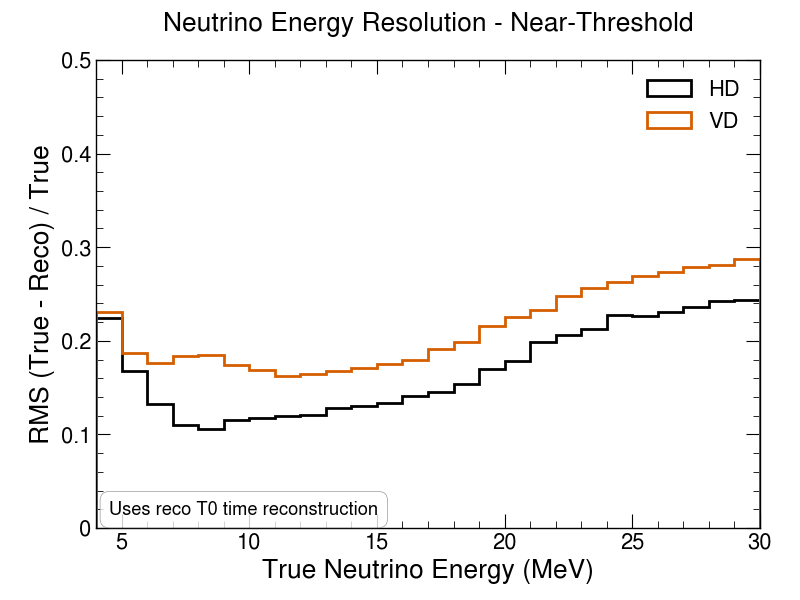}
    \caption{Reconstructed neutrino energy resolution as a function of true neutrino energy for the near-threshold algorithm.\label{fig:COMPLEMENTARY_1D_RESOLUTION_NTH}}
\end{figure}

\Cref{fig:COMPLEMENTARY_1D_RESOLUTION_NTH} shows the neutrino energy resolution for the near-threshold reconstruction, which is most effective in the \qtyrange{6}{15}{\mega\electronvolt} range, reaching a neutrino energy resolution of 11 to 14\% in \ac{HD} and 16 to 19\% in \ac{VD}. This result is useful for the aim of the reconstruction, to be used in the context of a solar analysis, where this energy range is most appropriate. 

\begin{figure}[ht!]
    \centering
    \includegraphics[width=0.49\linewidth]{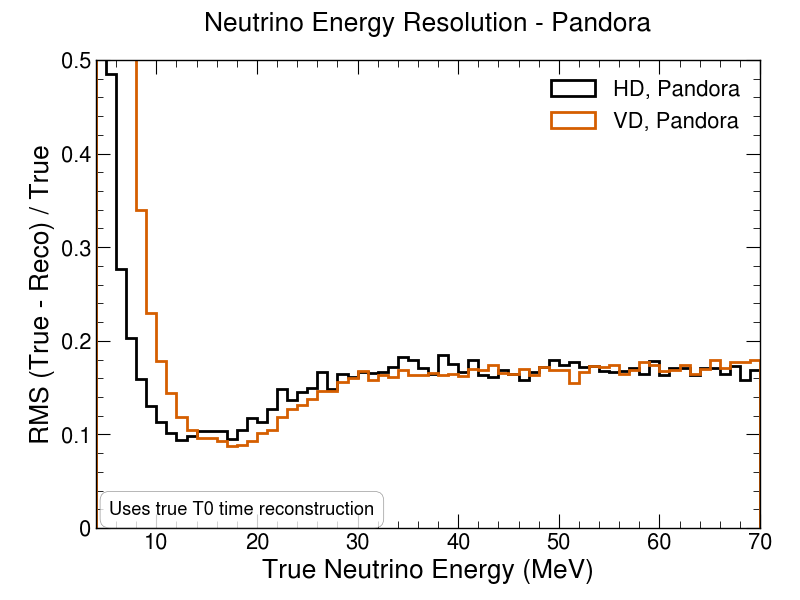}
    \includegraphics[width=0.49\linewidth]{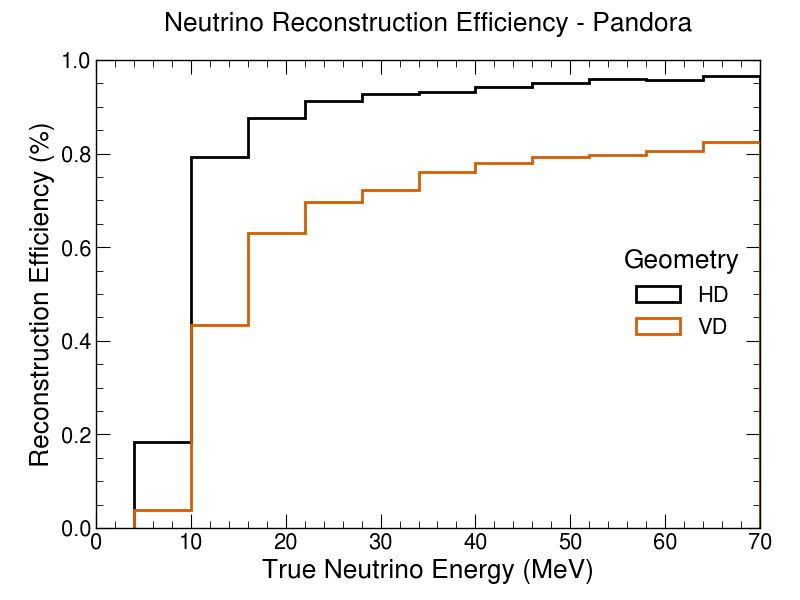}
    \caption{(Left) Reconstructed neutrino energy resolution as a function of true neutrino energy for the Pandora algorithm. (Right) Reconstructed neutrino energy efficiency as a function of true neutrino energy for the Pandora reconstruction. A perfect interaction time, $t_0$, is assumed in this energy resolution estimation. \label{fig:COMPLEMENTARY_1D_RESOLUTION_PANDORA}}
\end{figure}

The neutrino energy resolution for the Pandora pattern-recognition reconstruction is shown in \Cref{fig:COMPLEMENTARY_1D_RESOLUTION_PANDORA}. This reconstruction routine is most effective in the 10-70 MeV range, which is the range of interest for supernova studies. We reach a resolution of about 10\% for both geometries in the \qtyrange{10}{20}{\mega\electronvolt} range, with VD worse below \SI{12}{\mega\electronvolt}, converging to a common stable value of 17\% for both geometries in the \qtyrange{30}{70}{\mega\electronvolt} range. It is worth noting that in this case, a perfect interaction time, $t_0$, is used in this energy resolution estimation. Whilst the VD workspace has a higher density of radiological backgrounds compared to the HD workspace, since the signal selection is biased towards being more strict on selection, this means that signal hits are fractionally more likely to be rejected in HD, reducing the energy resolution, which is further impacted by the neutrino energy calculation; using the reconstructed electron energy and a constant calibration for the de-excitation photons.
Additionally, whilst the energy resolution for quality reconstruction is similar in both HD and VD, we note the better reconstruction efficiency of HD, as shown in \Cref{fig:COMPLEMENTARY_1D_RESOLUTION_PANDORA} (Right), which demonstrates a 15\% to 45\% difference in the fraction of reconstructed events as a function of energy between HD and VD, with HD reaching a stable average reconstruction efficiency of 92\% between 20 and 70 MeV, whilst VD reaches 78\% in the same energy range. Furthermore, in the 10 to 17 MeV energy bin, HD has a reconstruction efficiency of 80\% compared to VD having a reconstruction efficiency of 44\%

This resolution could be further improved if neutron activity within events could be successfully identified and their energies accounted for. We observe a worsening resolution in the range above \SI{25}{\mega\electronvolt}, with the majority of events missing energy due to neutron emission. The fraction of energy lost decreases as a smaller fraction of the total energy, since the neutron contribution is largely constant across the energy range, whereas increasing topological complexity yields an overall flat resolution. A second effect is the radiative energy loss of the electron, which grows with its energy and moves part of the electron energy out of the primary cluster. The two effects can be separated in the near-threshold reconstruction: for free electrons of \qtyrange{20}{30}{\mega\electronvolt} without nuclear de-excitation, each energy estimator calibrated on its own events so that no average energy offset enters the \ac{RMS}, the resolution of the primary cluster alone is \SI{25}{\percent} in both geometries, and it improves to \SI{14}{\percent} (\ac{HD}) and \SI{16}{\percent} (\ac{VD}) when the adjacent clusters, which collect most of the radiated energy, are added. The \SI{9}{\percent} of \ac{CC} events that emit a neutron reach a resolution of \SI{38}{\percent} (\SI{40}{\percent}) above \SI{12}{\mega\electronvolt}, against \SI{16}{\percent} (\SI{20}{\percent}) for the events without one. The missing neutron energy therefore dominates the degradation once the adjacent clusters recover the radiated energy.
\section{Summary}\label{sec:SUMMARY}
\ac{DUNE} is uniquely capable of detecting low-energy neutrinos in the \qtyrange{4}{70}{\mega\electronvolt} range from astrophysical sources such as core-collapse supernovae and the Sun. This necessitates bespoke reconstruction tools and machine-learning approaches that advance our ability to accurately estimate the energy of short particle stubs whilst rejecting the confusion topologies from abundant radioactive backgrounds. Two complementary approaches provide targeted reconstruction for both solar and supernova analyses, which have overlapping energy regions-of-interest, sub-\SI{20}{\mega\electronvolt} and 10 to \SI{70}{\mega\electronvolt} respectively. The solar-targeting near-threshold reconstruction performs impressively, using spatially and temporally adjacent hits to identify the primary electron cluster produced in the $\nu_e$ CC interaction, whilst nearby clusters that represent secondary energy deposits are associated using proximity-based logic. This approach minimises \ac{DUNE}'s detection threshold and can be used as a simple trigger algorithm for low-energy events. The supernova-targeting bespoke Pandora low-energy reconstruction routine is well adapted to extend reconstruction capabilities to the \SI{70}{\mega\electronvolt} scale. This dedicated workflow leverages machine-learning techniques, including convolutional neural networks for signal–background hit classification and vertex reconstruction, to maximise performance, without demanding orders of magnitude more computing time in the presence of significant background activity.\\

This work showcases \ac{DUNE}'s first end-to-end low-energy workflow, which is capable of reconstructing more than \num{90}~\% of electrons from \ac{CC} neutrino signals with electron energies above \SI{4}{\mega\electronvolt}. This is vital for astrophysical signal rates where each neutrino interaction is crucial. Overall, the Pandora routine, which uses \ac{TPC} information only but takes the interaction time from the simulation truth, reconstructs a vertex in around \num{90}~\% of the events with neutrino energies above \SI{10}{\mega\electronvolt}. For the near-threshold reconstruction, the vertex resolution, defined as the width of the core component of a double-Gaussian fit to the vertex error distribution, is \SIrange{5}{7}{\milli\meter}, with a broader component of about \SI{1.6}{\centi\meter} (\cref{tab:VERTEX_RESOLUTION_COMPARISON}). Including the tails, \SI{90}{\percent} (\SI{88}{\percent}) of the \ac{HD} (\ac{VD}) events are reconstructed within \SI{3}{\centi\meter} of the true $y$ and $z$ coordinates, and \SI{71}{\percent} (\SI{54}{\percent}) in $x$. For a correctly reconstructed sample, the resolution is therefore limited by the topology of the event. Separately, the $x$-coordinate reconstruction additionally requires \ac{TPC}-\ac{PDS} flash-matching: the \ac{HD} (\ac{VD}) module achieves an average flash-matching efficiency, defined as the fraction of events matched to a flash with a traceable signal contribution, of \num{66}\% (\num{35}\%), reaching its minimum value at furthest distance from the \ac{PDS} plane. This flash-matching efficiency is distinct from the $x$-coordinate vertex reconstruction efficiency itself, which is comparatively lower at \num{54}\% (\num{27}\%) for \ac{HD} (\ac{VD}), since it additionally requires the reconstructed position to fall within the vertex-resolution tolerance. Whilst matching per drift distance is comparable in both \ac{HD} and \ac{VD}, since matching decreases with increased distance from the \ac{PDS} plane, \ac{VD} geometry has even worse matching due to its increased drift distance. This has strong implications for background fiducialisation since efficiency is lowest at the detector boundary, resulting in a poor ability to reject background events in \ac{VD}. This work shows great improvements in previously unavailable techniques of low-energy \ac{TPC}-\ac{PDS} matching and provides a pathway for future reconstruction upgrades.\\

Combining the results obtained with both workflows, whilst noting that the near-threshold reconstruction obtains the interaction time from the \ac{TPC}-\ac{PDS} matching while Pandora takes it from the simulation truth, we evaluate the \ac{HD} neutrino energy resolution to start at \num{22}~\% (\SI{4}{\mega\electronvolt}), with a best value of \num{11}~\% (\SI{8}{\mega\electronvolt}), rising back and reaching a stable \num{17}~\% above \SI{30}{\mega\electronvolt} in true neutrino energy. The \ac{VD} geometry starts with a worse energy resolution of about \num{23}~\% (\SI{4}{\mega\electronvolt}), decreases to about \num{16}~\% between \qtyrange{10}{16}{\mega\electronvolt} (averaging \num{18}~\% over \qtyrange{4}{20}{\mega\electronvolt}) and reaches its stable value of \num{17}~\% above \SI{30}{\mega\electronvolt}. Overall, due to the higher background rate and limited drift correction capabilities, the neutrino energy resolution is slightly worse for \ac{VD}, whilst additionally having a lower reconstruction efficiency, being 14\% lower at 78\% compared to HD having a reconstruction efficiency of 92\%.

The near-threshold algorithm fully incorporates \ac{PDS} flash reconstruction and \ac{TPC}-\ac{PDS} matching, whereas the current Pandora low-energy routine relies on \ac{TPC} information alone and uses the true interaction time in its vertex and energy reconstruction, as noted in \cref{sec:PANDORA}. Extending Pandora's low-energy workflow to incorporate the \ac{TPC}-\ac{PDS} matching developed for the near-threshold algorithm is a natural next step; charge--light matching is currently under development within Pandora and is left to future work, alongside further developments in low-energy reconstruction that may come from new algorithms. The reconstruction metrics presented in this paper are based on the best estimates of the background and noise levels, and on the best models of the detector geometry, available at the time the studies were performed; they are expected to evolve as these models are revised and updated. The detector simulation and response modelled in this work are being validated in the context of CERN's ProtoDUNE run and will be fully proven once \ac{DUNE}'s Phase I far detectors are operational.
\newpage

\begin{acronym}[noitemsep]
    \acro{2D}{2-dimensional}
    \acro{3D}{3-dimensional}
    \acro{ADC}{analogue-to-digital converter}
    \acro{APA}{anode plane assembly}
    \acro{BDT}{boosted decision tree}
    \acro{BSM}{beyond the Standard Model}
    \acro{CC}{charged-current}
    \acro{CNN}{convolutional neural network}
    \acro{CPA}{cathode plane assembly}
    \acro{CRP}{charge-readout plane}
    \acro{DUNE}{Deep Underground Neutrino Experiment}
    \acro{ES}{elastic scattering}
    \acro{FD}{far detector}
    \acro{FNAL}{Fermi National Accelerator Laboratory}
    \acro{HD}{horizontal drift}
    \acro{LAr}{liquid argon}
    \acro{LArSoft}{Liquid Argon Software Framework}
    \acro{LArTPC}{liquid argon time projection chamber}
    \acro{MARLEY}{Model of Argon Reaction Low Energy Yields}
    \acro{MC}{Monte Carlo}
    \acro{MIP}{minimum ionising particle}
    \acro{ML}{machine learning}
    \acro{NC}{neutral-current}
    \acro{PCB}{printed circuit board}
    \acro{PDE}{photon detection efficiency}
    \acro{PDS}{photon detection system}
    \acro{PE}{photoelectron}
    \acro{PFPs}{particle flow particles}
    \acro{RMS}{root mean square}
    \acro{SE}{Selected Energy}
    \acro{SiPM}{silicon photomultiplier}
    \acro{SN}{supernova}
    \acro{SURF}{Sanford Underground Research Laboratory}
    \acro{SNB}{supernova neutrino burst}
    \acro{PMT}{photomultiplier tube}
    \acro{PD}{photodetector}
    \acro{TPC}{time projection chamber}
    \acro{VD}{vertical drift}
    \acro{XA}{X-ARAPUCA}
\end{acronym}
\clearpage

\bibliographystyle{JHEP}
\bibliography{bibliography}
\clearpage

\acknowledgments
This document was prepared by DUNE collaboration using the resources of the Fermi National Accelerator Laboratory (Fermilab), a U.S. Department of Energy, Office of Science, Office of High Energy Physics HEP User Facility. Fermilab is managed by Fermi Forward Discovery Group, LLC, acting under Contract No. 89243024CSC000002.
\\
This work was supported by
CNPq,
FAPERJ,
FAPEG,
FAPESP and,
Funda\c{c}\~{a}o Arauc\'{a}ria,   Brazil;
CFI,
IPP and
NSERC,                          Canada;
CERN;
ANID-FONDECYT,                  Chile;
M\v{S}MT,                       Czech Republic;
ERDF, FSE+,
Horizon Europe,
MSCA and NextGenerationEU,      European Union;
CNRS/IN2P3 and
CEA,                            France;
PRISMA+,                        Germany;
INFN,                           Italy;
FCT,                            Portugal;
CERN-RO/CDI,                        Romania;
NRF,                            South Korea;
Generalitat Valenciana,
Junta de Andaluc\'{\i}a,
MICINN, and
Xunta de Galicia,               Spain;
SERI and
SNSF,                           Switzerland;
T\"UB\.ITAK,                    Turkey;
The Royal Society and
UKRI/STFC,                      United Kingdom;
DOE and
NSF,                            United States of America.

\section*{Data and code availability}
The source of this paper is maintained in the DUNE \texttt{lowe\_reco\_paper} repository, and the plots shown in it are maintained in the DUNE \texttt{lowe\_reco\_paper\_plots} repository (both under \url{https://github.com/DUNE}). Both repositories are available upon request to the corresponding authors.

\section*{Use of AI-assisted tools}
The authors used Claude (Anthropic) via Claude Code as an assistant for \LaTeX{} preparation and checking of the manuscript against the journal's submission guidelines. The scientific content, analysis and results are the authors' own, and the authors reviewed all AI-assisted changes and take full responsibility for the content of this work.
\clearpage
\section*{The DUNE Collaboration}
{\small\raggedright
S.~Abbaslu\textsuperscript{1}, F.~Abd Alrahman\textsuperscript{2}, A.~Abed Abud\textsuperscript{3}, R.~Acciarri\textsuperscript{3}, M.~A.~Acero\textsuperscript{4}, M.~R.~Adames\textsuperscript{5}, G.~Adamov\textsuperscript{6}, M.~Adamowski\textsuperscript{7}, K.~Adhikari\textsuperscript{8}, C.~Adriano\textsuperscript{9}
% ...
}
\bigskip\begingroup\footnotesize\raggedright
\noindent\textsuperscript{1}~Institute for Research in Fundamental Sciences, Tehran, Iran\par
\noindent\textsuperscript{2}~University of Houston, Houston, TX 77204, USA\par
\noindent\textsuperscript{3}~CERN, The European Organization for Nuclear Research, 1211 Meyrin, Switzerland\par
\noindent\textsuperscript{4}~Universidad del Atl{\'a}ntico, Barranquilla, Atl{\'a}ntico, Colombia\par
\noindent\textsuperscript{5}~Universidade Tecnol{\'o}gica Federal do Paran{\'a}, Curitiba, Brazil\par
\noindent\textsuperscript{6}~Georgian Technical University, Tbilisi, Georgia\par
\noindent\textsuperscript{7}~Fermi National Accelerator Laboratory, Batavia, IL 60510, USA\par
\noindent\textsuperscript{8}~Lancaster University, Lancaster LA1 4YB, United Kingdom\par
\noindent\textsuperscript{9}~Universidade Estadual de Campinas, Campinas - SP, 13083-970, Brazil\par
\noindent\textsuperscript{10}~Universidad Cat{\'o}lica del Norte, Antofagasta, Chile\par
\noindent\textsuperscript{11}~University of Rochester, Rochester, NY 14627, USA\par
\noindent\textsuperscript{12}~Istituto Nazionale di Fisica Nucleare Sezione di Lecce, 73100 - Lecce, Italy\par
\noindent\textsuperscript{13}~University of Texas at Arlington, Arlington, TX 76019, USA\par
\noindent\textsuperscript{14}~Indiana University, Bloomington, IN 47405, USA\par
\noindent\textsuperscript{15}~Tufts University, Medford, MA 02155, USA\par
\noindent\textsuperscript{16}~Augustana University, Sioux Falls, SD 57197, USA\par
\noindent\textsuperscript{17}~CIEMAT, Centro de Investigaciones Energ{\'e}ticas, Medioambientales y Tecnol{\'o}gicas, E-28040 Madrid, Spain\par
\noindent\textsuperscript{18}~Imperial College of Science Technology and Medicine, London SW7 2BZ, United Kingdom\par
\noindent\textsuperscript{19}~Florida State University, Tallahassee, FL, 32306, USA\par
\noindent\textsuperscript{20}~Instituto de F{\'\i}sica Corpuscular, CSIC and Universitat de Val{\`e}ncia, 46980 Paterna, Valencia, Spain\par
\noindent\textsuperscript{21}~University of Toronto, Toronto, Ontario M5S 1A1, Canada\par
\noindent\textsuperscript{22}~Instituto Galego de F{\'\i}sica de Altas Enerx{\'\i}as, University of Santiago de Compostela, Santiago de Compostela, 15782, Spain\par
\noindent\textsuperscript{23}~Universidade do Estado de Santa Catarina , Santa Catarina, 89219-710, Brazil\par
\noindent\textsuperscript{24}~Northern Illinois University, DeKalb, IL 60115, USA\par
\noindent\textsuperscript{25}~Los Alamos National Laboratory, Los Alamos, NM 87545, USA\par
\noindent\textsuperscript{26}~University of Liverpool, L69 7ZE, Liverpool, United Kingdom\par
\noindent\textsuperscript{27}~Istituto Nazionale di Fisica Nucleare Sezione di Ferrara, I-44122 Ferrara, Italy\par
\noindent\textsuperscript{28}~University of Ferrara, Ferrara, Italy\par
\noindent\textsuperscript{29}~University of Kansas, Lawrence, KS 66045, USA\par
\noindent\textsuperscript{30}~University of Antananarivo, Antananarivo 101, Madagascar\par
\noindent\textsuperscript{31}~Laborat{\'o}rio de Instrumenta{\c{c}}{\~a}o e F{\'\i}sica Experimental de Part{\'\i}culas, 1649-003 Lisboa, 3004-516 Coimbra, and 4710-057 Braga, Portugal\par
\noindent\textsuperscript{32}~University of Bristol, Bristol BS8 1TL, United Kingdom\par
\noindent\textsuperscript{33}~University of California Santa Barbara, Santa Barbara, CA, 93106, USA\par
\noindent\textsuperscript{34}~University of Manchester, Manchester M13 9PL, United Kingdom\par
\noindent\textsuperscript{35}~Universidad del Magdalena, Santa Marta, Colombia\par
\noindent\textsuperscript{36}~Universt{\`a} degli Studi di Padova, I-35131 Padova, Italy\par
\noindent\textsuperscript{37}~Istituto Nazionale di Fisica Nucleare Sezione di Padova, 35131 Padova, Italy\par
\noindent\textsuperscript{38}~Louisiana State University, Baton Rouge, LA 70803, USA\par
\noindent\textsuperscript{39}~Iowa State University, Ames, Iowa 50011, USA\par
\noindent\textsuperscript{40}~Tel Aviv University, Tel Aviv-Yafo, Israel\par
\noindent\textsuperscript{41}~University of Sussex, Brighton, BN1 9RH, United Kingdom\par
\noindent\textsuperscript{42}~Aligarh Muslim University, Aligarh-202002, India\par
\noindent\textsuperscript{43}~University of Cincinnati, Cincinnati, OH 45221, USA\par
\noindent\textsuperscript{44}~Taras Shevchenko National University of Kyiv, 01601 Kyiv, Ukraine\par
\noindent\textsuperscript{45}~Institut de Physique des 2 Infinis de Lyon, 69622 Villeurbanne, France\par
\noindent\textsuperscript{46}~Illinois Institute of Technology, Chicago, IL 60616, USA\par
\noindent\textsuperscript{47}~University of Oxford, Oxford, OX1 3RH, United Kingdom\par
\noindent\textsuperscript{48}~University of Warwick, Coventry CV4 7AL, United Kingdom\par
\noindent\textsuperscript{49}~University of Minnesota Twin Cities, Minneapolis, MN 55455, USA\par
\noindent\textsuperscript{50}~University of Iowa, Iowa City, IA 52242, USA\par
\noindent\textsuperscript{51}~Institute of Nuclear Physics at Almaty, Almaty 050032, Kazakhstan\par
\noindent\textsuperscript{52}~University of California Irvine, Irvine, CA 92697, USA\par
\noindent\textsuperscript{53}~University of Vigo, E- 36310, Vigo, Spain\par
\noindent\textsuperscript{54}~University of Hyderabad, Gachibowli, Hyderabad - 500 046, India\par
\noindent\textsuperscript{55}~Instituto Superior T{\'e}cnico da Universidade de Lisboa, Universidade de Lisboa, 1049-001 Lisboa, Portugal\par
\noindent\textsuperscript{56}~Massachusetts Institute of Technology, Cambridge, MA 02139, USA\par
\noindent\textsuperscript{57}~University of Bucharest, Bucharest, Romania\par
\noindent\textsuperscript{58}~University of North Dakota, Grand Forks, ND 58202-8357, USA\par
\noindent\textsuperscript{59}~Virginia Tech, Blacksburg, VA 24060, USA\par
\noindent\textsuperscript{60}~Indian Institute of Technology Guwahati, Guwahati, 781 039, India\par
\noindent\textsuperscript{61}~University College London, London, WC1E 6BT, United Kingdom\par
\noindent\textsuperscript{62}~Brookhaven National Laboratory, Upton, NY 11973, USA\par
\noindent\textsuperscript{63}~Istituto Nazionale di Fisica Nucleare Sezione di Milano, 20133 Milano, Italy\par
\noindent\textsuperscript{64}~Wellesley College, Wellesley, MA 02481, USA\par
\noindent\textsuperscript{65}~Istituto Nazionale di Fisica Nucleare Sezione di Bologna, 40127 Bologna BO, Italy\par
\noindent\textsuperscript{66}~Antalya Bilim University, 07190 D{\"o}{\c{s}}emealt{\i}/Antalya, Turkey\par
\noindent\textsuperscript{67}~Pontificia Universidad Cat{\'o}lica del Per{\'u}, Lima, Per{\'u}\par
\noindent\textsuperscript{68}~Ohio State University, Columbus, OH 43210, USA\par
\noindent\textsuperscript{69}~University of Sheffield, Sheffield S3 7RH, United Kingdom\par
\noindent\textsuperscript{70}~Indian Institute of Science, Bengaluru, CV Raman Road, Bengaluru, Karnataka, 560012, India\par
\noindent\textsuperscript{71}~Drexel University, Philadelphia, PA 19104, USA\par
\noindent\textsuperscript{72}~Daresbury Laboratory, Cheshire WA4 4AD, United Kingdom\par
\noindent\textsuperscript{73}~Istituto Nazionale di Fisica Nucleare Laboratori Nazionali di Pisa, Pisa PI, Italy\par
\noindent\textsuperscript{74}~Universit{\`a} di Pisa, I-56127 Pisa, Italy\par
\noindent\textsuperscript{75}~Istituto Nazionale di Fisica Nucleare Sezione di Catania, I-95123 Catania, Italy\par
\noindent\textsuperscript{76}~Universit{\`a} di Catania, 2 - 95131 Catania, Italy\par
\noindent\textsuperscript{77}~Universidad Nacional de Asunci{\'o}n, San Lorenzo, Paraguay\par
\noindent\textsuperscript{78}~Drew University, Madison, NJ 07940, USA\par
\noindent\textsuperscript{79}~Colorado State University, Fort Collins, CO 80523, USA\par
\noindent\textsuperscript{80}~Michigan State University, East Lansing, MI 48824, USA\par
\noindent\textsuperscript{81}~Universit{\`a} del Salento, 73100 Lecce, Italy\par
\noindent\textsuperscript{82}~Istituto Nazionale di Fisica Nucleare Sezione di Genova, 16146 Genova GE, Italy\par
\noindent\textsuperscript{83}~Istituto Nazionale di Fisica Nucleare Sezione di Milano Bicocca, 3 - I-20126 Milano, Italy\par
\noindent\textsuperscript{84}~Universit{\`a} di Milano Bicocca , 20126 Milano, Italy\par
\noindent\textsuperscript{85}~Universit{\`a} di Bologna, 40127 Bologna, Italy\par
\noindent\textsuperscript{86}~Universidad EIA, Envigado, Antioquia, Colombia\par
\noindent\textsuperscript{87}~University of California Davis, Davis, CA 95616, USA\par
\noindent\textsuperscript{88}~Universidade Federal de Alfenas, Po{\c{c}}os de Caldas - MG, 37715-400, Brazil\par
\noindent\textsuperscript{89}~University of Chicago, Chicago, IL 60637, USA\par
\noindent\textsuperscript{90}~Panjab University, Chandigarh, 160014, India\par
\noindent\textsuperscript{91}~Istituto Nazionale di Fisica Nucleare Laboratori Nazionali del Sud, 95123 Catania, Italy\par
\noindent\textsuperscript{92}~Beykent University, Istanbul, Turkey\par
\noindent\textsuperscript{93}~Istituto Nazionale di Fisica Nucleare, Sezione di Torino, Turin, Italy\par
\noindent\textsuperscript{94}~University of Michigan, Ann Arbor, MI 48109, USA\par
\noindent\textsuperscript{95}~Kansas State University, Manhattan, KS 66506, USA\par
\noindent\textsuperscript{96}~University of Insubria, Via Ravasi, 2, 21100 Varese VA, Italy\par
\noindent\textsuperscript{97}~Laboratoire de Physique des Deux Infinis Bordeaux - IN2P3, F-33175 Gradignan, Bordeaux, France,\par
\noindent\textsuperscript{98}~Marmara University, Marmara {\"U}niversitesi G{\"o}ztepe Yerle{\c{s}}kesi 34722 Kad{\i}k{\"o}y - {\.I}stanbul, Turkey\par
\noindent\textsuperscript{99}~Istituto Nazionale di Fisica Nucleare Sezione di Napoli, I-80126 Napoli, Italy\par
\noindent\textsuperscript{100}~Universit{\`a} degli Studi di Genova, Genova, Italy\par
\noindent\textsuperscript{101}~Indian Institute of Technology Hyderabad, Hyderabad, 502285, India\par
\noindent\textsuperscript{102}~University of Bern, CH-3012 Bern, Switzerland\par
\noindent\textsuperscript{103}~Wichita State University, Wichita, KS 67260, USA\par
\noindent\textsuperscript{104}~Oregon State University, Corvallis, OR 97331, USA\par
\noindent\textsuperscript{105}~University Grenoble Alpes, CNRS, Grenoble INP, LPSC-IN2P3, 38000 Grenoble, France\par
\noindent\textsuperscript{106}~Universidade Federal de Goias, Goiania, GO 74690-900, Brazil\par
\noindent\textsuperscript{107}~University of Pittsburgh, Pittsburgh, PA 15260, USA\par
\noindent\textsuperscript{108}~Johannes Gutenberg-Universit{\"a}t Mainz, 55122 Mainz, Germany\par
\noindent\textsuperscript{109}~Royal Holloway College London, London, TW20 0EX, United Kingdom\par
\noindent\textsuperscript{110}~Universidad Antonio Nari{\~n}o, Bogot{\'a}, Colombia\par
\noindent\textsuperscript{111}~University of Antioquia, Medell{\'\i}n, Colombia\par
\noindent\textsuperscript{112}~Universidad Nacional de Ingenier{\'\i}a, Lima 25, Per{\'u}\par
\noindent\textsuperscript{113}~William and Mary, Williamsburg, VA 23187, USA\par
\noindent\textsuperscript{114}~Universit{\'e} Paris-Saclay, CNRS/IN2P3, IJCLab, 91405 Orsay, France\par
\noindent\textsuperscript{115}~Particle Physics and Cosmology International Research Laboratory	, CNRS - Universit{\'e} Paris Cit{\'e} - The University of Chicago, Chicago IL,  60637, USA\par
\noindent\textsuperscript{116}~Lawrence Berkeley National Laboratory, Berkeley, CA 94720, USA\par
\noindent\textsuperscript{117}~Physical Research Laboratory, Ahmedabad 380 009, India\par
\noindent\textsuperscript{118}~University of Notre Dame, Notre Dame, IN 46556, USA\par
\noindent\textsuperscript{119}~SLAC National Accelerator Laboratory, Menlo Park, CA 94025, USA\par
\noindent\textsuperscript{120}~Queen Mary University of London, London E1 4NS, United Kingdom\par
\noindent\textsuperscript{121}~Korea Institute of Science and Technology Information, Daejeon, 34141, South Korea\par
\noindent\textsuperscript{122}~Texas A\&M University, College Station, TX 77840, USA\par
\noindent\textsuperscript{123}~Argonne National Laboratory, Argonne, IL 60439, USA\par
\noindent\textsuperscript{124}~Pacific Northwest National Laboratory, Richland, WA 99352, USA\par
\noindent\textsuperscript{125}~University of Edinburgh, Edinburgh EH8 9YL, United Kingdom\par
\noindent\textsuperscript{126}~Columbia University, New York, NY 10027, USA\par
\noindent\textsuperscript{127}~Laboratori Nazionali del Gran Sasso, L'Aquila AQ, Italy\par
\noindent\textsuperscript{128}~Istituto Nazionale di Fisica Nucleare Roma Tor Vergata , 00133 Roma RM, Italy\par
\noindent\textsuperscript{129}~Istituto Nazionale di Fisica Nucleare Sezione di Pavia,  I-27100 Pavia, Italy\par
\noindent\textsuperscript{130}~University of Parma,  43121 Parma PR, Italy\par
\noindent\textsuperscript{131}~University of Colorado Boulder, Boulder, CO 80309, USA\par
\noindent\textsuperscript{132}~University of California Riverside, Riverside CA 92521, USA\par
\noindent\textsuperscript{133}~Istituto Nazionale di Fisica Nucleare Laboratori Nazionali di Frascati, Frascati, Roma, Italy\par
\noindent\textsuperscript{134}~Centro Brasileiro de Pesquisas F\'isicas, Rio de Janeiro, RJ 22290-180, Brazil\par
\noindent\textsuperscript{135}~University of Mississippi, University, MS 38677, USA\par
\noindent\textsuperscript{136}~University of Pennsylvania, Philadelphia, PA 19104, USA\par
\noindent\textsuperscript{137}~Universit{\'e} Paris Cit{\'e}, CNRS, Astroparticule et Cosmologie, Paris, France\par
\noindent\textsuperscript{138}~Nikhef National Institute of Subatomic Physics, 1098 XG Amsterdam, Netherlands\par
\noindent\textsuperscript{139}~University of Amsterdam, NL-1098 XG Amsterdam, The Netherlands\par
\noindent\textsuperscript{140}~Northwestern University, Evanston, Il 60208, USA\par
\noindent\textsuperscript{141}~Laboratoire d{\textquoteright}Annecy de Physique des Particules, Universit{\'e} Savoie Mont Blanc, CNRS, LAPP-IN2P3, 74000 Annecy, France\par
\noindent\textsuperscript{142}~IRFU, CEA, Universit{\'e} Paris-Saclay, F-91191 Gif-sur-Yvette, France\par
\noindent\textsuperscript{143}~Universidade Federal do Rio de Janeiro,  Rio de Janeiro - RJ, 21941-901, Brazil\par
\noindent\textsuperscript{144}~Valley City State University, Valley City, ND 58072, USA\par
\noindent\textsuperscript{145}~University of Cambridge, Cambridge CB3 0HE, United Kingdom\par
\noindent\textsuperscript{146}~STFC Rutherford Appleton Laboratory, Didcot OX11 0QX, United Kingdom\par
\noindent\textsuperscript{147}~University of Hawaii, Honolulu, HI 96822, USA\par
\noindent\textsuperscript{148}~Universidade Federal de S{\~a}o Paulo, 09913-030, S{\~a}o Paulo, Brazil\par
\noindent\textsuperscript{149}~California Institute of Technology, Pasadena, CA 91125, USA\par
\noindent\textsuperscript{150}~Universit{\`a} degli Studi di Napoli Federico II , 80138 Napoli NA, Italy\par
\noindent\textsuperscript{151}~Istituto Nazionale di Fisica Nucleare Sezione di Roma, 00185 Roma RM, Italy\par
\noindent\textsuperscript{152}~Sapienza University of Rome, 00185 Roma RM, Italy\par
\noindent\textsuperscript{153}~Rutgers University, Piscataway, NJ, 08854, USA\par
\noindent\textsuperscript{154}~Universidad de Guanajuato, Guanajuato, C.P. 37000, Mexico\par
\noindent\textsuperscript{155}~Czech Technical University, 115 19 Prague 1, Czech Republic\par
\noindent\textsuperscript{156}~Institute of Physics, Czech Academy of Sciences, 182 00 Prague 8, Czech Republic\par
\noindent\textsuperscript{157}~Georgia Institute of Technology, North Avenue Atlanta, GA 30332, USA\par
\noindent\textsuperscript{158}~Radboud University, NL-6525 AJ Nijmegen, Netherlands\par
\noindent\textsuperscript{159}~Universidade do Minho, R. da Universidade, 4710-057 Braga, Portugal\par
\noindent\textsuperscript{160}~University of California Berkeley, Berkeley, CA 94720, USA\par
\noindent\textsuperscript{161}~Durham University, Durham DH1 3LE, United Kingdom\par
\noindent\textsuperscript{162}~University of Florida, Gainesville, FL 32611-8440, USA\par
\noindent\textsuperscript{163}~Harish-Chandra Research Institute, Jhunsi, Allahabad 211 019, India\par
\noindent\textsuperscript{164}~University of Granada \& CAFPE, 18002 Granada, Spain\par
\noindent\textsuperscript{165}~South Dakota State University, Brookings, SD 57007, USA\par
\noindent\textsuperscript{166}~Universidad Sergio Arboleda, 11022 Bogot{\'a}, Colombia\par
\noindent\textsuperscript{167}~University of Minnesota Duluth, Duluth, MN 55812, USA\par
\noindent\textsuperscript{168}~Boston University, Boston, MA 02215, USA\par
\noindent\textsuperscript{169}~Fluminense Federal University, 9 Icara{\'\i} Niter{\'o}i - RJ, 24220-900, Brazil\par
\noindent\textsuperscript{170}~University of Warsaw, 02-093 Warsaw, Poland\par
\noindent\textsuperscript{171}~Stony Brook University, SUNY, Stony Brook, NY 11794, USA\par
\noindent\textsuperscript{172}~Indian Institute of Technology Kanpur, Uttar Pradesh 208016, India\par
\noindent\textsuperscript{173}~University of Puerto Rico, Mayaguez 00681, Puerto Rico, USA\par
\noindent\textsuperscript{174}~Chung-Ang University, Seoul 06974, South Korea\par
\noindent\textsuperscript{175}~Duke University, Durham, NC 27708, USA\par
\noindent\textsuperscript{176}~Institute for Theoretical Physics and Modeling, Yerevan 0036, Armenia\par
\noindent\textsuperscript{177}~York University, Toronto M3J 1P3, Canada\par
\noindent\textsuperscript{178}~High Energy Accelerator Research Organization (KEK), Ibaraki, 305-0801, Japan\par
\noindent\textsuperscript{179}~Yale University, New Haven, CT 06520, USA\par
\noindent\textsuperscript{180}~Sanford Underground Research Facility, Lead, SD, 57754, USA\par
\noindent\textsuperscript{181}~Rice University, Houston, TX 77005, USA\par
\noindent\textsuperscript{182}~Dordt University, Sioux Center, IA 51250, USA\par
\noindent\textsuperscript{183}~Iwate University, Morioka, Iwate 020-8551, Japan\par
\noindent\textsuperscript{184}~South Dakota School of Mines and Technology, Rapid City, SD 57701, USA\par
\noindent\textsuperscript{185}~University of Albany, SUNY, Albany, NY 12222, USA\par
\noindent\textsuperscript{186}~Jackson State University, Jackson, MS 39217, USA\par
\noindent\textsuperscript{187}~University of South Carolina, Columbia, SC 29208, USA\par
\noindent\textsuperscript{188}~University of Novi Sad, 21102 Novi Sad, Serbia\par
\noindent\textsuperscript{189}~Erciyes University, Kayseri, Turkey\par
\noindent\textsuperscript{190}~Jawaharlal Nehru University, New Delhi 110067, India\par
\noindent\textsuperscript{191}~University of Texas at Austin, Austin, TX 78712, USA\par
\noindent\textsuperscript{192}~Universit{\`a} degli Studi di Milano, I-20133 Milano, Italy\par
\noindent\textsuperscript{193}~University of Wisconsin Madison, Madison, WI 53706, USA\par
\noindent\textsuperscript{194}~E{\"o}tv{\"o}s Lor{\'a}nd University, 1053 Budapest, Hungary\par
\noindent\textsuperscript{195}~Hong Kong University of Science and Technology, Kowloon, Hong Kong, China\par
\noindent\textsuperscript{196}~Faculdade de Ci{\^e}ncias da Universidade de Lisboa, 1749-016 Lisboa, Portugal\par
\noindent\textsuperscript{197}~National Institute of Science Education and Research, An OCC of Homi Bhabha National Institute, Bhubaneswar, Odisha 752050, India\par
\noindent\textsuperscript{198}~Syracuse University, Syracuse, NY 13244, USA\par
\noindent\textsuperscript{199}~Instituto Tecnol{\'o}gico de Aeron{\'a}utica, Sao Jose dos Campos, Brazil\par
\noindent\textsuperscript{200}~University of Athens, Zografou GR 157 84, Greece\par
\noindent\textsuperscript{201}~Universit{\`a} degli Studi di Pavia, 27100 Pavia PV, Italy\par
\noindent\textsuperscript{202}~Pennsylvania State University, University Park, PA 16802, USA\par
\noindent\textsuperscript{203}~Centro de Investigaci{\'o}n y de Estudios Avanzados del Instituto Polit{\'e}cnico Nacional (Cinvestav), Mexico City, Mexico\par
\noindent\textsuperscript{204}~Universidade Federal do ABC, Santo Andr{\'e} - SP, 09210-580, Brazil\par
\noindent\textsuperscript{205}~University of Lucknow, Uttar Pradesh 226007, India\par
\noindent\textsuperscript{206}~University of Medell{\'\i}n, Medell{\'\i}n, 050026, Colombia\par
\noindent\textsuperscript{207}~Comisi{\'o}n Nacional de Investigaci{\'o}n y Desarrollo Aeroespacial, Lima, Peru\par
\noindent\textsuperscript{208}~National Laboratory for Astrophysics, Rua dos Estados Unidos, 154 Bairro das Na{\c{c}}{\~o}es Itajub{\'a} / MG - 37.504-364, Brasil\par
\noindent\textsuperscript{209}~Centro de Tecnologia da Informa{\c{c}}{\~a}o Renato Archer, Amarais - Campinas, SP - CEP 13069-901, Brazil\par
\noindent\textsuperscript{210}~Gran Sasso Science Institute, L'Aquila, Italy\par
\noindent\textsuperscript{211}~University of Arizona, Tucson, AZ 85721, USA\par
\noindent\textsuperscript{212}~Punjab Agricultural University, Ludhiana 141004, India\par
\noindent\textsuperscript{213}~Jeonbuk National University, Jeonrabuk-do 54896, South Korea\par
\noindent\textsuperscript{214}~Central University of South Bihar, Gaya, 824236, India\par
\noindent\textsuperscript{215}~Universidad Nacional Mayor de San Marcos, Lima, Peru\par
\noindent\textsuperscript{216}~Institute of Particle and Nuclear Physics of the Faculty of Mathematics and Physics of the Charles University, 180 00 Prague 8, Czech Republic\par
\noindent\textsuperscript{217}~Texas A\&M University - Corpus Christi, Corpus Christi, TX 78412, USA\par
\noindent\textsuperscript{218}~Idaho State University, Pocatello, ID 83209, USA\par
\noindent\textsuperscript{219}~Jyv{\"a}skyl{\"a} University, FI-40014 Jyv{\"a}skyl{\"a}, Finland\par
\noindent\textsuperscript{220}~Kavli Institute for the Physics and Mathematics of the Universe, Kashiwa, Chiba 277-8583, Japan\par
\noindent\textsuperscript{221}~Institute of High Energy Physics, Chinese Academy of Sciences, Beijing, China\par
\endgroup

\clearpage

\end{document}